\documentclass[11pt,letterpaper]{article}
\usepackage[margin=1in]{geometry}
\usepackage[OT1]{fontenc}

\usepackage{amsmath,amssymb,amsthm,mathtools,microtype}
\usepackage[hidelinks]{hyperref}
\theoremstyle{plain}
\newtheorem{theorem}{Theorem}
\newtheorem{corollary}[theorem]{Corollary}
\newtheorem{proposition}[theorem]{Proposition}
\newtheorem{lemma}[theorem]{Lemma}
\newcommand{\E}{\mathbb E}
\newcommand{\PP}{\mathbb P}
\newcommand{\ind}{\mathbf 1}
\newcommand{\Exp}{\operatorname{Exp}}
\newcommand{\ceil}[1]{\left\lceil #1\right\rceil}
\newcommand{\floor}[1]{\left\lfloor #1\right\rfloor}
\numberwithin{equation}{section}
\title{Exact Asymmetric TSP in Polynomial Expected Time}
\author{Ian D'Ambrosio\\Nth Research Collective}
\date{December 19, 2026}

\begin{document}
\maketitle
\begin{abstract}
In 1971 Bellmore and Malone~\cite{BM} studied the expected running time of two
subtour-elimination algorithms for the asymmetric traveling salesman problem.
We answer the existence question with a different deterministic exact algorithm.
It runs in polynomial expected time for independent uniform arc costs on $[0,1]$.
To our knowledge, whether either of their algorithms meets this bound under the same law remains open.
Our search fixes one arc at a time before switching to enumeration. To account
for dependent tests, we trace search paths backwards and count completions of
one common permutation of the city labels. The earlier high-probability search
has exponential expected work on the same distribution.
\end{abstract}

\section{The question}

How much work does it take, on average, to find a cheapest tour?
Bellmore and Malone~\cite{BM} studied this question for searches that
eliminate subtours. We answer the existence question for independent
uniform arc costs. Our algorithm differs from theirs.

For the earlier literature on exact random ATSP the closest established
bound is $\exp(n^{1/2+o(1)})$ with high probability, due to Frieze
and Sorkin~\cite{FS}. Bell and Frieze~\cite{BF} claimed a quasi-polynomial
bound with high probability. Their arXiv update of 14 December 2026 says:
``Equation (15) is not true. We have not been able to find a replacement
argument''. We do not use that claim.

\begin{theorem}\label{thm:main}
There are a deterministic algorithm and an absolute constant $C$ with
the following properties. On every complete directed graph on $n\ge2$
cities with real arc costs, the algorithm returns a minimum-cost
Hamiltonian cycle. If the $n(n-1)$ nonloop costs are independent
$U[0,1]$ variables, its time $T$ on an additive real RAM satisfies
\[
                         \E T\le n^C .
\]
This includes all failed searches and the work after the last failure.
\end{theorem}

\begin{corollary}
With the same $C$, for every $n\ge2$ and every $a>0$,
$\PP(T>n^{C+a})\le n^{-a}$.
\end{corollary}
\begin{proof}
Apply Markov's inequality to $T$ at $n^{C+a}$.
\end{proof}

Polynomial time with probability $1-o(1)$ alone does not imply
polynomial expected time. Proposition~\ref{prop:old} demonstrates the
distinction for the two-round search of~\cite{prior}.
That search takes polynomial time with high probability. Yet it can
enumerate exponentially many assignments cheaper than every tour, often
enough to give exponential mean time. We prove this for that particular
search, not for subtour elimination in general.

\paragraph{Why the same labels matter.}
An assignment gives one outgoing and one incoming arc at each city.
It is a tour if it consists of one cycle. Imagine first seeing the cost
matrix with its column labels hidden. Its cheapest assignment is already
determined. A uniform permutation of the labels turns this assignment
into a uniform permutation of the cities. The same labels determine the
cycles of \emph{every other} assignment in the matrix.

Suppose a test accepts one of two equally likely completions of the
labels. Given acceptance, this completion has probability one. Counting
it with its original mass gives $1/2$. The distinction matters each
time we change the assignment to join cycles. We count completions
consistent with the whole history, including what a failed change
revealed. We never renew the labels when we change the assignment.

\paragraph{Why one arc at a time.}
Choose a proper cycle in the cheapest assignment. Every tour leaves it.
In each child fix one possible exit and contract it. In reverse, insert
one row and one column. The length of the chosen cycle determines how
to restore the labels. The increase in the lower bound determines the
missing cost. Thus a sum over search paths becomes an integral over
increases, with a fresh matrix at the \emph{end} of the path. This
identity does not assert a fresh distribution at a node chosen by the
search.

\paragraph{Why stop a search.}
A stage with parameter $r$ has a budget of $2^r$ extractions from a
minimum queue. We bound the probability of exhausting the budget or
reaching a depth limit by $2^{-r}e^{-\epsilon r}$. The strict gain
$e^{-\epsilon r}$ pays for a slightly larger stage on the very same
input. Stages begin at a logarithmic value of $r$. They end well before
$r=n$, so we need a separate bound on the work that follows. A moment
of order slightly larger than one suffices.

\newpage
\paragraph{Related work.}
Lenstra and Rinnooy Kan~\cite{LRK} identified a gap in the expected
performance argument of Bellmore and Malone. Success probabilities
at a search node depend on earlier outcomes. We bound the joint event
of reaching a node and paying for it.

Karp~\cite{Karp} patches an optimal assignment into a tour. Under
independent uniform costs the approximation ratio tends to one in
probability. Theorem~\ref{thm:main} instead requires optimality on
every input.

Karp and Steele~\cite{KS} refine the analysis of patching. We use
changes to assignments to bound the search, not to certify that a
patched tour is optimal.

Dyer and Frieze~\cite{DF90} modified the patching heuristic to improve
the bound on its expected error under independent uniform arc costs.
This bound does not count assignments cheaper than an optimal tour.

Zhang~\cite{Zhang} studied the complexity of the asymmetric traveling
salesman problem in 1997. Here we count all the work of an exact search,
including the work on inputs that exhaust its early search budgets.

Dyer and Frieze~\cite{DF89} give polynomial expected times for other
random problems, including graph colouring. Here the randomness is in
the independent directed costs on a complete graph.

Krivelevich and Vu~\cite{KV} study expected polynomial time for
approximating two graph parameters. In our model even the rare final
search must return an exact tour.

Frieze and Sorkin~\cite{FS} give an exact search bound exponential in
$\sqrt n$ up to logarithmic factors in the exponent, with high
probability. Our bound concerns the unconditional mean. For example,
work $2^n$ with probability $1/n$ and one otherwise is small with high
probability but has exponential mean.

We use the subset recursion of Held and Karp~\cite{HK} and the
assignment ranking principle of Murty~\cite{Murty}. The tree counts
and concentration estimates below use the matrix-tree theorem
\cite{Chaiken} and bounded differences~\cite{McD}.

\section{The search}\label{sec:search}

Write $Z$ for the cost of a cheapest tour and $L=\ceil{\log_2 n}$.
Unmarked logarithms are natural. We use real addition, subtraction and
comparison. Signed differences can also be stored as pairs of sums.
We charge for operations on bits of indices and counters. No step reads
an arbitrary digit of a real at unit cost.

\begingroup
\newcommand{\whereis}[1]{\S\ref{sec:#1}}
\newcommand{\rulehead}[1]{\par\medskip\noindent\textbf{#1}\enspace}
\rulehead{Parameters and conventions for Algorithm~1.}
Every run uses the original costs $C_{ij}$ for $i\ne j$. A pin fixes an
arc. Initially each city forms a path. Rows are path ends and columns
are path starts. The wiring $q$ sends each start to its end.

\medskip
\noindent\begin{tabular*}{\linewidth}{@{}l@{\extracolsep{\fill}}ll@{}}
\hline
\rule{0pt}{2.6ex}Runs & $L=\lceil\log_2 n\rceil$, $C_0=1,\ldots,L$, $R_0=L^{10^{23}}$, $R=\lfloor n^{21/25}\rfloor$ & \whereis{restart}\\[3pt]
Stage $r$ & $J=\lceil\log_2 r\rceil$, $H=\sqrt{n/r}$, $K=\lfloor r^{.008}\rfloor$ & \whereis{stage}\\[3pt]
Lengths & $h'=\lfloor\sqrt n/r^{500}\rfloor$, $\ell=\lfloor H/r^{.001}\rfloor$, $h=4\lceil H\rceil J^{40}$ & \whereis{stage}\\[3pt]
Depth limits & Initial: $r$ if $r<R_0$. Main: $d_1=\lceil 10^9r/J\rceil$. & \whereis{stage}\\[3pt]
Switch & $|\operatorname{supp}\sigma|\le H/r^{.045}$, at most $J^2$ chords, & \whereis{stage}\\
 & $\operatorname{cost}(P\sigma)-A\le T_r=2^{\lceil\log_2(r^{.06}/(nH))\rceil}$ & \\[3pt]
Last search & $\kappa_{\rm l}=\lceil n^{8/11}\rceil$, $p_{\rm l}=L^3/\kappa_{\rm l}$, $g=\lceil n^{3/11}\rceil$ & \whereis{lastrule}\\[2pt]
 & $w=\lfloor n^{5/11}/L^2\rfloor$, $u=\lfloor n/4\rfloor$, $z=\lfloor n/100\rfloor$ & \\[3pt]
\hline
\end{tabular*}

\rulehead{Auxiliary data (\whereis{data}, \whereis{lastmoment}).}
Take $b=n^3$ leading bits from the cyclically next entry of each row,
using terminating expansions. In row 1 take another $b$ bits per priority,
in fixed order. Use each row's residual fraction as its diagonal.
Ignore supplied loops. If a nonloop cost lies outside $[0,1)$, use fixed data instead. Resolve all
unspecified choices by fixed orders.

\rulehead{Priorities (\whereis{stage}, \whereis{lastrule}).}
Use the least priority. Index by the least original row of the cycle and
the following data. For shortest cycles use birth depth, separately for
each phase. Preserve the birth priority while the same cycle survives.
For main rule 3 use a third priority table at current depth. Reuse tables across
branches and starts. For the last search regenerate the data with one
priority table indexed by epoch number along the branch, length and least row.

\rulehead{Catalogue (\whereis{stage}).}
Remove the least row. Let $d_j$ be the least matching cost leaving $j$
free, minus the least such cost over all columns. Restore the row.
The arrow $i\to P^{-1}(j)$ is tight if $j$ minimizes $C_{ij}+d_j$.
Other arrows are chords. Require unique optima for the square, each hole
and the choice of cheapest hole. Require only matched tight cells plus
one alternative per nonrestored row, forming a tree to the restored row.
For $r<R_0$ keep only chords with forced minimum at most $A+T_r$ and
require at most $r^3$ survivors. Split on a shortest cycle if a check fails.
Otherwise enumerate cyclic
lists of one to $J^2$ chords. Join them by the forced tight paths.
Keep each simple cycle of at least two rows satisfying the switch bounds once.

\rulehead{Expansion (\whereis{lastrule}).}
From one vertex grow $S$ to $\min(2|S|,z)$ using only old parents.
Repeat to size $z$. Use arrows $x\to y$ with $C_{x,P(y)}\le p_{\rm l}$,
reversed for backward growth. Keep one path per vertex. Use fixed orders
and only the indicators. On failure take $S$ before the failed step.
Peel rows $S$ forward or columns $P(S)$ backward, using the tested $P$.

\rulehead{Table (\whereis{restart}).}
On the original input minimize path cost from 1 by visited set and last
city. Start at $\{1\}$ with cost zero. Append each unused city in turn.
Close full paths to 1 and return a cheapest tour by backtracking.

\newpage
\newcounter{searchline}
\newcommand{\stepat}[3]{\stepcounter{searchline}%
  \hbox to \linewidth{\makebox[1.7em][r]{\scriptsize\arabic{searchline}}%
  \hskip .8em\hskip #1em\relax #3\hfil\quad{\footnotesize\whereis{#2}}}}
\newcommand{\blockspace}{\vskip 5pt}
\noindent\begin{minipage}{\linewidth}
\hrule height .8pt\vskip 5pt
\textbf{Algorithm 1.} Minimum directed tour on $n\ge2$ cities\hfill\textit{Definition}\par
\vskip 4pt\hrule\vskip 6pt
\fontsize{9.5}{12.2}\selectfont
\stepat{0}{restart}{\textbf{Interleave} runs $C_0=1,\dots,L$ one step each in separate memories. Return the first answer.}
\stepat{1}{restart}{Set $r\gets C_0L$. If $n<4$, $r>R_0$ or $R_0>R$, use the table.}
\stepat{1}{data}{Generate the stage diagonals and priorities from the input.}
\stepat{1}{restart}{\textbf{Repeat.} If the applicable depth limits sum to at least $n/2$, use the table.}
\stepat{2}{stage}{Run stage $r$ from the root. Return its tour on success.}
\stepat{2}{restart}{On failure at $r=R$, run the last search on the original input and return its answer.}
\stepat{2}{restart}{Otherwise set $r_{\rm end}\gets R_0$ if $r<R_0$, else $R$. Set $r\gets\min(r_{\rm end},\lceil(1+10^{-9})r\rceil)$.}
\blockspace
\stepat{0}{branch}{\textbf{Queue.} Start each search with only the unpinned root. Solve every node on insertion.}
\stepat{1}{branch}{Keep feasible nodes by minimum assignment cost $A$ plus pin costs. Break ties by insertion.}
\stepat{1}{branch}{\textbf{Extract} the least key. If $\lambda=qP$ for its minimizer $P$ is one cycle, expand and return the tour.}
\stepat{1}{branch}{\textbf{Split}$(S)$: branch on every pin $(i,j)$ with $i\in S$, $q(j)\notin S$. Insert all children.}
\stepat{2}{branch}{For each pin delete row $i$ and column $j$. Replace label $i$ by the old $q(j)$.}
\stepat{1}{branch}{\textbf{Rank}: keep pins and restrictions. Branch on the first differing row in increasing order.}
\stepat{2}{branch}{Fix earlier entries of $P$. Forbid its entry in the chosen row. Rank permanently in each part.}
\blockspace
\stepat{0}{stage}{\textbf{Stage} $r$: start at depth zero, in the initial phase if $r<R_0$, otherwise in the main phase.}
\stepat{1}{stage}{\textbf{Repeat}: extract and test. On extraction $2^r$ fail the stage if the test fails.}
\stepat{1}{branch}{If already ranking, rank and continue. Each branch action ends this extraction.}
\stepat{1}{stage}{Fail at the phase limit in pins. Otherwise let $s_*$ be the shortest cycle length in $\lambda$.}
\stepat{1}{stage}{\textbf{Initial}: if $s_*\le h'$, split on a shortest cycle.}
\stepat{2}{stage}{Otherwise enter main here at depth zero with new priorities for this subtree.}
\stepat{1}{stage}{\textbf{Main}: call cycles of length $\le h$ short. Use the first applicable rule.}
\stepat{2}{stage}{1. If $s_*\le\ell$, split on a shortest cycle.}
\stepat{2}{stage}{2. If $s_*>h$, rank.}
\stepat{2}{stage}{3. If at least $K$ cycles are short, split on the least-priority short cycle at this depth.}
\stepat{2}{stage}{4. Otherwise run correction on a copy of $\lambda$. Keep the original key and pins.}
\stepat{3}{stage}{Build the catalogue switch list. Visit original short cycles $S$ by least row.}
\stepat{4}{stage}{Take the lexicographically first listed switch $\sigma$ passing all four tests:}
\stepat{5}{stage}{(1) Meet $S$. (2) Avoid other pending short cycles. (3) Avoid earlier switches.}
\stepat{5}{stage}{(4) On cycles of the current copy $P$ touched by $\sigma$, all $P\sigma$ cycles have length $>h$.}
\stepat{4}{stage}{If none exists, split on $S$. Otherwise compose the copy on the right by this switch.}
\stepat{3}{stage}{If all succeed, rank the original minimum without another extraction.}
\blockspace
\stepat{0}{lastrule}{\textbf{Last search}: use the table if $n<1000$, $2p_{\rm l}\ge1$ or $w<1$.}
\stepat{1}{lastmoment}{Regenerate the last search data.}
\stepat{1}{lastrule}{Start a fresh queue. \textbf{Repeat}: extract and test. At $u$ pins or extraction $2^n$ use the table.}
\stepat{1}{lastrule}{If ranking, rank. If peeling, process the next line. Each branch ends this extraction.}
\stepat{1}{lastrule}{Without a guide, take $P_0$ as the true minimum. Expand both ways from every vertex.}
\stepat{2}{lastrule}{On failure peel outside the epoch. Require a $p_{\rm l}$-arrow from each forward set to each}
\stepat{2}{lastrule}{backward set or use the table. On success start the epoch with unmarked $G\gets P_0$.}
\stepat{1}{lastrule}{If $qG$ has girth below $g$, split on a shortest guide cycle. Else set $B\gets G$ and repair $B$.}
\stepat{2}{lastrule}{For each remaining marked row $a$ in fixed order, expand forward from $a$.}
\stepat{2}{lastrule}{For each reached $x\ne a$, expand backward from $a$. Exclude vertices at cycle distance $<g$}
\stepat{2}{lastrule}{from the path to the parent in either search and from the forward path to $x$ on reversal.}
\stepat{2}{lastrule}{On expansion failure freeze rows $S$ or columns $B(S)$, discard $B$ and peel with $G$.}
\stepat{2}{lastrule}{Find such an $x$ and backward $y\ne a$ with $C_{x,B(y)}\le 2p_{\rm l}$ or use the table.}
\stepat{2}{lastrule}{Along the closed path give each row its successor's old column. Clear those marks.}
\stepat{1}{lastrule}{After all repairs rank the true minimum, even if the guide already had one cycle.}
\stepat{0}{lastrule}{\textbf{Peel}: in fixed line order branch on all matches except proper closures, one pin per extraction.}
\stepat{1}{lastrule}{Carry pending lines until done, before any guide test or new epoch.}
\stepat{0}{lastrule}{\textbf{At each epoch pin} $(i,j)$ restrict $G$ if $G(i)=j$. Otherwise give $G^{-1}(j)$ column $G(i)$.}
\stepat{1}{lastrule}{Mark the new entry. Preserve old marks only on unchanged entries. Forget the guide at $w$ pins.}
\vskip 6pt\hrule height .8pt
\end{minipage}\par
\endgroup
\newpage

\subsection{Lower bounds and two ways to branch}\label{sec:branch}

The fixed arcs, called \emph{pins}, form disjoint directed paths covering
the cities. Initially every path is a singleton. The remaining square has
one row for each path end and one column for each path start. The
\emph{wiring} $q$ sends a column to the end of its path. A bijection $P$
from rows to columns gives the permutation $qP$ of the rows. We compose
from right to left. The shortest cycle length of this permutation is
its girth.

Include auxiliary diagonal costs, specified below. Put the root in a
minimum queue. At an ordinary node find a minimum assignment $P$ of the
remaining square, of cost $A$. The key is $A$ plus the sum of the pins.
On every extraction first test whether the minimizing permutation is a
single cycle. If so, expand the paths and return the tour. Otherwise the
search can branch in either of two ways.

\begin{description}
\item[Split.] Take the rows $S$ of the proper cycle that the current rule
selects in its guide permutation. Create a child for each
cell $(i,j)$ with $i\in S$ and $q(j)\notin S$. Pin that cell alone.
Delete its row and column, and replace label $i$ by $q(j)$ on the
remaining column that carried $i$. Solve each child and insert it.
\item[Rank.] Keep the pins. Partition the other assignments by the first
row where they differ from $P$, in increasing row order. In each part
require the earlier entries of $P$ and forbid its entry at that row.
Keep all previous restrictions. Insert each feasible part at its exact
minimum plus the pins. Continue by ranking at every descendant.
\end{description}

Both operations use the same queue. Ranking starts with the nontour just
tested, without extracting it again. Ties use fixed orders, with insertion
order for equal keys. The priorities below choose cycles, not queue entries.

\subsection{One stage}\label{sec:stage}

Set $R_0=L^{10^{23}}$ and $R=\floor{n^{21/25}}$. Each stage starts
at the root. It fails on the $2^r$-th extraction if it has not returned
a tour. For the integral parameter $r$ put
\[
 \begin{aligned}
 J&=\ceil{\log_2 r},& H&=\sqrt{n/r},& K&=\floor{r^{.008}},\\
 h'&=\floor{\sqrt n/r^{500}},& \ell&=\floor{H/r^{.001}},&
 h&=4\ceil H J^{40}.
 \end{aligned}
\]
Depth counts pins within the current phase. At an ordinary nontour at
its depth limit, fail the whole stage before any further decision.

\paragraph{Initial phase, only for $r<R_0$.}
Split on a shortest cycle while the girth is at most $h'$. The depth
limit is $r$. When the girth exceeds $h'$, enter the main phase at this
node, with depth zero and new priorities. This change requires no new
extraction. It applies throughout this subtree.

\paragraph{Main phase.}
For $r\ge R_0$ start here. Use the depth limit
$d_1=\ceil{10^9 r/J}$. Call a cycle short if its length is at most $h$.
Let $s_*$ denote the girth of $\lambda=qP$.
\begin{enumerate}
\item If $s_*\le\ell$, split on a shortest cycle.
\item If $s_*>h$, rank.
\item Otherwise, if at least $K$ cycles are short, split on the short
cycle of least priority for the current depth.
\item With fewer short cycles, try the correction below. Rank on success.
On failure split on the cycle where the correction failed.
\end{enumerate}

For shortest choices, use the least priority assigned at birth. A cycle
retains this priority as long as it survives as the same cyclic permutation
of the same active rows, even across other types of split. Index by
birth depth and least original row in the cycle. Use distinct priority tables for
the two phases. A third table uses current depth and least original row
for step 3. Reuse all three tables on different branches and at different
starts. The analysis first takes their entries independent uniform on
$[0,1]$, independent of a full independent uniform square. The actual
entries are deterministic functions of the input.

\paragraph{Correction.}
We ask whether disjoint changes of small cost remove all short cycles.
The test only chooses between ranking and splitting. It never changes a
pin or a key.

Delete the least remaining row. Let $d_j$ be the minimum cost of matching
the other rows while leaving column $j$ unused, less the minimum over all
such choices. For every row $i$, including the restored row, put
\[
             u_i=\min_j(C_{ij}+d_j).
\]
Call $(i,j)$ tight if $C_{ij}+d_j=u_i$. View this cell as the arrow
$i\to P^{-1}(j)$. Apart from the matched cells, the tight arrows lead
along a tree to the restored row, as proved below. Call the other
arrows chords. Check uniqueness of the square minimum, the rectangular
optimum for each hole and the cheapest hole. Test each optimum by
forbidding its entries one at a time. Check that the restored row has
one tight column. Every other row must have exactly its matched column
and one alternative. The alternatives must form a tree directed to the
restored row. If any check fails, split on a shortest cycle. Two tight
columns in a nonrestored row are required, not grounds for rejection.

A \emph{switch} is a permutation with exactly one nontrivial cycle,
acting on the right of the current assignment. A \emph{catalogue switch}
at a node is a switch satisfying the three displayed bounds relative
to that node's original minimum and tight tree. Only catalogue switches
participate in the algorithmic correction test. List those $\sigma$ with
\[
 \begin{aligned}
 |\operatorname{supp}\sigma|&\le H/r^{.045},&
 \#\{\text{chords of }\sigma\}&\le J^2,\\
 \operatorname{cost}(P\sigma)-A&\le T_r,&
 T_r&=2^{\ceil{\log_2(r^{.06}/(nH))}}.
 \end{aligned}
\]
Below $R_0$ first force each chord in
turn and retain it only if the minimum then costs at most $A+T_r$.
If more than $r^3$ chords remain, split on a shortest cycle instead.
Otherwise this filter preserves the list since $P\sigma$ certifies each
of its chords. List ordered chords in cyclic order. Between consecutive
chords the path of tight arrows is forced, and no switch consists entirely
of tight arrows. Check all three bounds and keep one copy per catalogue switch.

Start a temporary permutation $P$ at $\lambda$. Process its original
short cycles $S$ by least row. Take the lexicographically first listed
switch $\sigma$ that satisfies all four conditions:
\begin{enumerate}
\item Its support meets $S$.
\item It avoids every other unprocessed short cycle.
\item It is disjoint from every previously accepted switch.
\item Let $U$ be the union of the cycles of the current $P$ that meet
the support. Every cycle of $P\sigma$ on $U$ has length greater than $h$.
\end{enumerate}
Test condition 4 before accepting. It does not apply to cycles outside
$U$. On acceptance replace $P$ by $P\sigma$. If no switch passes all
four tests, split on $S$ in $\lambda$. Condition 2 preserved that cycle.
If all tests succeed, rank from the original assignment.

\subsection{Restarts and exactness}\label{sec:restart}

Fix a positive integer $C_0$ for now. Begin at $r=C_0 L$. After failure
increase $r$ to
\[
   \min\{r_{\rm end},\ceil{(1+10^{-9})r}\},\qquad
   r_{\rm end}=\begin{cases}R_0&r<R_0,\\ R&r\ge R_0.\end{cases}
\]
After failure at $R$ run the auxiliary exact search of
Section~\ref{sec:fallback} on the original instance. Use the subset table
below directly if $n<4$, $C_0L>R_0$, $R_0>R$, or the applicable depth
limits sum to at least $n/2$ at a stage. For fixed $C_0$ these exceptions
concern only bounded sizes. Finally, interleave the runs for
$C_0=1,\ldots,L$ one step at a time in separate memories. Return the
first answer. This removes any need to compute a sufficiently large
absolute constant.

\begin{lemma}[Coverage]\label{lem:coverage}
Until a stage fails or returns, each tour is covered by a queued node
or the node being processed, at a key no greater than its cost.
In particular every extracted key is at most $Z$. For coverage alone,
the split can use any nonempty proper subset of the active rows.
\end{lemma}
\begin{proof}
This holds at the root. A tour contracts to one cycle of active rows.
It has an arrow from $S$ to its complement, regardless of the guide.
Thus the split children cover the tours, possibly with
overlap. Ranking discards only the tested nontour and partitions the rest.
Minimizing over assignments gives the asserted lower bounds. A pin joins
distinct paths. An original loop can occur only on a singleton path and
then makes a separate cycle. Hence a returned assignment expands to a
tour of the input, at its key. The minimum-key rule proves optimality,
including for ties.
\end{proof}

The last resort in every run is a subset table on the original cities.
Let $F(U,v)$ minimize the cost of a path from 1 visiting exactly $U$
once, ending at $v$. For $1,v\in U$, set $F(\{1\},1)=0$, and set the
other entries ending at 1 to infinity. For $v\ne1$ use
\[
 F(U,v)=\min_{w\in U\setminus\{v\}}
       \bigl(F(U\setminus\{v\},w)+C_{wv}\bigr).
\]
Deleting the last arc proves the recurrence by induction. Close each
full path to 1, take the minimum and trace predecessors. This takes
$O(n^2 2^n)$ arithmetic operations. The auxiliary search also preserves
coverage and invokes this table at its limits. Every run therefore
terminates with an exact answer.

\section{Paying for every failure}\label{sec:mean}

\begin{center}\small
\begin{tabular}{ll}
\multicolumn{2}{l}{\textbf{Search and probability notation}}\\
$K$ & short cycle threshold for the main phase\\
$p_{\rm H}$ & exponent in H\"older's inequality\\
$p_{\rm B}$ & lower bound in a Bernoulli comparison\\
$p_{\rm list}$ & integer moment of the assignment count\\
\end{tabular}
\end{center}

We separate two probability bounds from their use. Failure at a stage
means failure \emph{if run}, with no condition on earlier stages.

\begin{proposition}[Stage bound]\label{prop:stage}
In the independent square with independent priorities, for every fixed
sufficiently large $C_0$ and all sufficiently large $n$, uniformly for
$C_0L\le r\le R$,
\[
          \PP(\text{stage }r\text{ fails})
             \le 2^{-r}\exp(-10^{-8}r).
\]
\end{proposition}

\begin{proposition}[Last search]\label{prop:last}
The deterministic auxiliary search has time $T_*$ on the original input
such that, for $\gamma=1/250$,
\[
 \log\E T_*^{1+\gamma}=O\bigl(n^{9/11+2\gamma}(\log n)^2\bigr).
\]
The time includes the full table whenever invoked.
\end{proposition}

\subsection{Cost of an extraction}

All assignment calls take polynomial time. To see this, omit forbidden
cells and restrict fixed rows to their required columns. Reject inconsistent
requirements. Process rows successively. Maintain potentials $y_i,z_j$
with $y_i+z_j\le C_{ij}$ on allowed cells, $z_j\le0$, and $z_j=0$ on
free columns. Match the processed rows at equality. Initially $z=0$.
Give a new row the potential $\min_j(C_{ij}-z_j)$, failing if empty.

Direct allowed edges from rows to columns with lengths $C_{ij}-y_i-z_j$.
Add zero reverse edges for matched pairs. Compute distances $d$ from
the new row, settling the least tentative distance first. Use only the
rows already matched and the new row. Keep predecessors on strict
improvements, so predecessor edges lead back to earlier settlements.
A shorter path
would reach its first unsettled vertex with no greater tentative distance,
by nonnegativity. If no free column is reachable, the reached rows
outnumber all their neighbors: each reached column has its matched row,
and the new row is extra. No assignment exists.

Otherwise let $D$ be the first free-column distance. Put
$a_v=(D-d_v)_+$, zero on unsettled vertices. Add $a_i$ to row potentials
and subtract $a_j$ from column potentials. Feasibility follows from
$a_i-a_j\le C_{ij}-y_i-z_j$ for the old potentials. Matched endpoints
have equal adjustments by the zero edges in both directions. A shortest
augmenting path now has equality throughout. Flip it. Free columns retain
zero potential. At completion the matching attains the sum of potentials,
a lower bound on every assignment. Dense distance search takes $O(n^2)$
steps per row.

Each extraction generates at most $n^2$ children. A binary heap needs
polynomial work per insertion or removal: exchange a new key upwards,
or move the last key to the root and exchange downwards with the smaller
child until ordered. Each exchange restores the order on the side left
behind. Heap sizes are at most $1+n^2 2^n$ under the caps. A position
uses its binary path from the root. Table addresses likewise use subset
bits and a vertex index. Following or updating a path costs polynomial
work, even with bitwise counters. No exponentially large integer operation
is charged as a single step.

All length and price cutoffs use fixed rational powers. Integer power
comparisons determine the length tests and dyadic exponents. Compare a
sum with a dyadic threshold by doubling. The only larger list per
extraction enumerates catalogue switches, with at most $J^2$ ordered
chords per record. The proof also uses unrestricted switches that the
algorithm need not enumerate. Thus the
overheads in the two ranges are at most
\[
 \begin{cases}
 n^{O(1)}\exp(O(\log^3 r)),&r<R_0,\\
 n^{O(1+\log^2 r)},&r\ge R_0.
 \end{cases}
\]
Both are $n^{O(1)}e^{o(r)}$ uniformly: in the second range
$(\log n)\log^2 r=o(r)$.

\subsection{Obtaining the auxiliary data without random bits}\label{sec:data}

Ignore any supplied diagonal before testing the range of the input.
Use the entry in the cyclically next column of each row. For inputs in
$[0,1)$ take $b=n^3$ leading bits of each selected entry by repeated
doubling and subtraction of 1 when the result reaches 1. Use the remaining
fraction as the diagonal entry in that row, with one exception. In row 1
first take a further $b$ bits for each entry in the three priority tables.
Use the final fraction for the diagonal. Take terminating expansions at
dyadic boundaries and break priority ties in a fixed order. If any input
is outside $[0,1)$, use fixed auxiliary data. The original nonloop costs
remain unchanged in every solve.

For comparison, resample each selected entry independently within its
first $b$-bit interval. Complete the priorities with independent uniform
tails. Uniform binary strings give independent blocks and an independent
uniform remainder. Thus the comparison square and priorities have the
law of Proposition~\ref{prop:stage}. Each cost changes by at most $2^{-b}$.

To preserve the search it suffices to preserve comparisons of matching
sums, the tight incidences, forced-cell and switch cost tests, and the
priority orders. This includes comparisons among partial matchings for
the deleted-row calculation. Comparing $C_{ij}+d_j$ across a row cancels
the common rectangular minimum. Queue keys include the pins. Here we
compare only stage decisions. Section~\ref{sec:lastmoment} also treats
the two thresholds of the last search. Each stage price test compares
a linear form with integer coefficients in
$[-8,8]$ to zero or a dyadic catalogue threshold. This bound allows even
differences of differences of matching costs. The internal decisions of
the assignment solver need not agree. Constant forms do not change.

In the comparison square, each nonconstant form has density at most one
by conditioning on all cells except one with a nonzero coefficient.
Its change is at most $8n^2 2^{-b}$. Union bound over $17^{n^2}$ vectors
and polynomially many thresholds. Priority prefix ties add $O(n^4)2^{-b}$
by pairs. The total error $\exp(O(n^2))2^{-b}$ leaves the stage bound
valid for the deterministic implementation with $10^{-8}$ replaced by
$9\cdot10^{-9}$. This argument uses one coupling for the whole search.

\begin{proof}[Proof of Theorem~\ref{thm:main} from the two propositions]
Fix a sufficient $C_0$. For any work $W$ incurred only after an event
$D$, the charge is at most
\[
                 \E[\ind_D W]\le \PP(D)^{1-1/p_{\rm H}}\|W\|_{p_{\rm H}}
                 \qquad(1<p_{\rm H}\le\infty),
\]
by H\"older, where $W$ can be the cost if run on the input. First use
$p_{\rm H}=\infty$. The first stage costs $n^{O(1)}$ since $r=C_0L$. Each later
stage with predecessor $r_-$ costs at most $n^{O(1)}2^r e^{o(r)}$.
It requires failure at $r_-$, and $r-r_-\le10^{-9}r_-+1$. Its charge
is at most
\[
 n^{O(1)}\exp\bigl(-(9-\log 2)10^{-9}r_-+o(r_-)\bigr).
\]
There are at most $n$ stages for all large $n$.

For the last search use $p_{\rm H}=1+\gamma$. Its log moment is $o(n^{.83})$
since $9/11+2/250<.83$. Failure at $R$ has probability at most
$\exp(-\Omega(n^{.84}))$. Thus the last charge is $o(1)$, even if the
two searches are slow on the same inputs. Eventually the interleaving
includes this $C_0$ and costs at most polynomial overhead relative to
its run. The finite caps and table bound the time uniformly at each
remaining size. Increasing $C$ absorbs these sizes.
\end{proof}

\subsection{Constants and the size threshold}\label{sec:constants}
All asymptotic assertions take $n\to\infty$, uniformly in the indicated
stage ranges. A fresh dimension between $n/2$ and $n$ grows with $n$.
First fix the error rates and cost tolerances needed by the stage and
last-search bounds. Choose the comparison exponents large enough to
pay for the changes of law. Fix the absolute construction constants,
then the group multiplier $B$ large enough for the required error rates.
Choose the cycle and attempt caps for those rates. Finally choose one
integer $k$ at least as large as all the required lower bounds on $C_0$.
The interleaving does not need to know $k$.

For each uniform estimate used in the proof, let $N_i$ be the least
threshold from which it holds with these fixed constants. Include the
thresholds for $L\ge k$, $kL\le R_0\le R$, and
$(10^9+1)n^{21/25}+1<n/2$. Put $n_0=\max(4,\max_i N_i)$.
There are finitely many estimates, not one threshold per stage.
Let $P_*n^{c_*}$ bound the mean above this threshold, including
interleaving. Let $M_*$ be the maximum of one and the worst-case
operation bounds for $2\le n<n_0$. The caps make $M_*$ finite. We can take
\[
 C=\ceil{\max\{c_*+\log_2\max(1,P_*),\ \log_2 M_*\}}.
\]
These are existence bounds, not numerical evaluations of $n_0$ and $C$.

The sizes are extreme. For $t=\log_2 n$, the guard $R_0\le R$ requires
$.84t\ge10^{23}\log_2\ceil t$. The large crossing without the ceiling
lies between $9.88\cdot10^{24}$ and $9.89\cdot10^{24}$ by substitution.
Below that crossing the algorithm uses the subset table, not the staged
search. For another scale, the counting estimate with $\xi=10^{-13}$
in Section~\ref{sec:maincount} uses $100eJ\le r^\xi$. A sufficient
condition is $\log r\ge4\cdot10^{14}$: at that endpoint
$1+\log(100(1+\log_2 r))<40$, and its derivative in $\log r$ is
then less than $\xi$. The theorem gives no practical size guarantee.

\section{Counting the search backwards}\label{sec:count}

We now work in the independent square. Randomly permute its columns,
keeping their city labels. Equivalently, sample independent costs and
a uniform independent wiring. Keep the original row names. A fresh
square means this product law with the indicated dimensions and names.
Almost surely no two distinct matching sums in any fixed submatrix tie:
condition on all but one cell in their symmetric difference and take a
finite union. In particular the minimizing assignments depend on the
costs without the wiring.

\subsection{One identity for both phases}

Start with $N\le n$ rows. Count paths of $d$ splits, ignoring queue order.
At step $i$ write $m_i=N-i+1$, let $s_i$ be the selected cycle length,
and let $\delta_i$ be the increase in key. It is positive almost surely
because the pinned exit was absent from the unique minimizer. The
\emph{profile} $b_i$ is the least power of two at least the largest
\emph{girth} seen at split parents through step $i$. This distinction
matters when a selected cycle is not shortest. Write $y_i=nb_i\delta_i$.
For a fixed profile choose integer proposal bounds $B_i\ge1$ and count
only $s_i\le B_i$. The bounds can depend on a prescribed word of split
types. Test that word and the actual profile on the reconstructed path.

\begin{lemma}[Reverse count]\label{lem:reverse}
Fix these data. For any nonnegative measurable weight $f$ on the history,
the expected sum of $f$ over the paths with $y\in U\subseteq[0,\infty)^d$
is
\begin{equation}\label{eq:reverse}
       \left(\prod_{i=1}^d\frac{m_i B_i}{n b_i}\right)
       \int_U \E_y\bigl[f\ind_{\rm valid}\bigr] \,dy .
\end{equation}
Here $U$ is measurable. The experiment at fixed $y$ starts with a fresh
$(N-d)$-square and inserts rows and columns as follows. Sample positions
uniformly, so that the surviving names are the complement of the inserted
names. Use independent uniforms for all new noncorner cells and independent
$s_i$ uniform on $\{1,\ldots,B_i\}$. Sample priorities once, with their
specified sharing.
\end{lemma}

\begin{proof}
Work backwards. Insert row $x$ and column $j$ at step $i$. Let $A'$ be
the child minimum and let $\phi$ of cost $a$ minimize in the parent
avoiding $(x,j)$. The corner must equal
\[
                         a-A'+y_i/(nb_i).
\]
Reject costs outside $[0,1]$. For positive $y_i$ the new minimum is
$a$, since the cheapest assignment through the corner costs $a+\delta_i$.
The zero boundary has measure zero.

To restore labels, set $k=\phi^{-1}(j)$ and splice $\phi$ to a child
bijection $\phi^*$ by giving $k$ the column $\phi(x)$ and deleting $x$.
For child wiring $q'$ put $\sigma=q'\phi^*$. In the parent the pin
joins the cycle of $x$ to the cycle of $k$. Indeed, contracting the exit
exchanges the successors of $x,k$ and then bypasses $x$. Thus $s_i$
cannot exceed the length of the $\sigma$-cycle of $k$. For admissible
length the only possible label of $j$ is $v=\sigma^{s_i}(k)$. Give
$q'^{-1}(v)$ label $x$ and keep the other labels. This cuts out precisely
\[
                  (x,\sigma(k),\ldots,\sigma^{s_i-1}(k)),
\]
interpreted as $(x)$ for $s_i=1$. The remaining part contains $k$.
Placing $x$ in another cycle would make the pin internal. Reject illegal
paths, including all failed choice and stopping tests, inside the integral.

There are $m_i^2$ positions for the inserted pair. Each legal length
and child wiring give one parent wiring, with mass ratio
$(m_i-1)!/m_i!=1/m_i$. The corner transformation is triangular: at
each insertion $a$ and $A'$ use only the previous square and the new
noncorner entries. Successive one-dimensional substitutions give factors
$1/(nb_i)$. Undoing uniform length sampling gives $B_i$. Multiplication
proves~\eqref{eq:reverse}, with no division by a probability of acceptance.
\end{proof}

Two consequences will be useful. On a simplex $\sum y_i\le V$ the integral
equals $V^d/d!$ times the expectation with a uniform simplex point, by
successive integration. Alternatively fix all costs and an unlabelled
sequence of pins. The minimizing bijections then follow without the
wiring. Counting lengths and final wirings gives total wiring probability
at most $\prod_i B_i/m_i$. One can sum this last bound over candidate
sequences chosen using costs and previous unlabelled pins alone.

\subsection{What must hold on a fresh square}\label{sec:interfaces}

For $r<R_0$ call an initial prefix legal if it obeys the initial rule
through at most $r$ pins and its last key is at most $Z$. Include a pin
that first reaches a tour or exceeds the girth cutoff, but do not extend
past that stop. Give each exit rank $k_i$ starting at one in increasing
order of child key, breaking ties by fixed cell order. Even exits with
the same minimizing assignment receive distinct ranks. Define its path price by
\[
                    X_d=d+\sum_{i\le d}\log(1+y_i).
\]

\begin{lemma}[Initial phase]\label{lem:initial}
For every sufficiently small fixed $c>0$, then every sufficiently large
fixed $C_0$, uniformly for $C_0L\le r<R_0$ and all large $n$,
\begin{align*}
 \PP(\exists\text{ legal prefix with } X_d>cr)&\le e^{-2r},\\
 \PP\left(\exists\text{ legal prefix with } X_d\le cr,\quad
               \sum_{i\le d}\log(1+k_i)>.30r\right)&\le e^{-2r}.
\end{align*}
\end{lemma}

For the main phase retain the original $n$ in every parameter. Set
\[
 d_0=\ceil{.01r/J},\qquad V=r^{1+10^{-13}},\qquad
                 E_d=\sum_{i\le d}y_i.
\]
Start at $N=n$ for $r\ge R_0$. Below $R_0$ allow $n-r\le N\le n$ but
count jointly with starting girth greater than $h'$. In particular set
all counts and error indicators to zero on excluded starts.

\begin{lemma}[Main phase]\label{lem:mainphase}
Use a fresh starting square and independent main priorities. There is
an exceptional event $B$ of probability at most $2e^{-100r}$ and there
are nonnegative counts $M_j$, $d_0\le j\le d_1$, with
\[
                         \E M_j\le r^{-.000005j}.
\]
Outside $B$, on an included start, consider any exploration by the main
rule extracting only at keys at most the starting tour minimum, measured
without earlier pins. Each extracted ordinary prefix has $E_j\le V$,
has depth below $d_1$, and has at most $r^7$ extracted ordinary children.
At depth $j\ge d_0$ their total number of prefixes is at most $M_j$.
Each ordinary prefix accounts for at most $1+e^{10^{-10}r}$ extractions,
including its permanent ranking. The bounds are uniform as in
Proposition~\ref{prop:stage}, for all allowed dimensions and row names.
\end{lemma}

\subsection{From the two counts to the stage bound}

\begin{proof}[Proof of Proposition~\ref{prop:stage}]
Use Lemma~\ref{lem:initial}. Choose $c$ small and then $C_0$ large enough that
\[
                  (2+\log 2)c+(\log 2)/C_0<\tfrac12\,10^{-10}.
\]
Below $R_0$ discard the two initial exceptions. Coverage makes every
extracted initial prefix legal. Its depth is at most $cr<r$. Give the
root mass one and give child $k$ the fraction $1/(k(k+1))$ of its
parent's mass. These fractions telescope to at most one. Every extracted
prefix has mass at least $e^{-.60r}$ by the rank bound. There are at
most $(r+1)e^{.60r}$ such prefixes, including starts of the main phase.

For a nonnegative test on a main start we need a much smaller multiplier
than this deterministic count. First bound actual starts by the sum over
all potential initial split paths with $X_d\le cr$. An extraction elsewhere
in the queue can depend on the main priorities. Apply Lemma~\ref{lem:reverse}
with the price constraint retained. Drop the queue, legality and stopping
indicators before integrating the test on the fresh starting square. Here
$B_i=\min(b_i,h')$ so every prefactor is at most one. On the price region,
\[
              1\le e^{2cr}\prod_i(1+y_i)^{-2},\qquad
              \int_0^\infty (1+y)^{-2}\,dy=1 .
\]
There are at most $\binom{L+d}{d}$ nondecreasing profiles, since the
powers range from $1$ to $2^L$. Fix positions first and use the supremum
of the fresh test expectations over the surviving dimensions and names.
The remaining initial data do not read the main priority tables. Including $d=0$,
the multiplier of this supremum is at most
\begin{equation}\label{eq:rankmult}
                 (r+1)2^{L+cr}e^{2cr}\le e^{10^{-10}r}.
\end{equation}
For $r\ge R_0$ use a single root, with multiplier one. In either case
a tour at a start expands with the old pins to a root tour. Hence the
starting tour minimum plus those pins is at least $Z$, as required for
Lemma~\ref{lem:mainphase}.

Apply the multiplier first to $\ind_B$. Outside the discarded events
neither depth limit is reached. Shallow work per start is at most
\[
            (1+e^{10^{-10}r})\sum_{j<d_0}r^{7j}<e^{.06r},
\]
since $7\cdot .01\log 2<.05$. With the initial work the total is at
most $(r+1)e^{.60r}(1+e^{.06r})<2^{r-1}$.

For deeper work use the multiplier on $\sum_{j=d_0}^{d_1}M_j$ instead.
Its fresh expectation is at most $e^{-3\cdot10^{-8}r}$ by a geometric
sum, since $d_0\log r\ge .0068r$ eventually. After both the transfer
and the ranking factor the expected upper bound is at most
$e^{-2\cdot10^{-8}r}$. Markov's inequality at $2^{r-1}$ bounds the
remaining failure probability. In total the bound is
\[
       2e^{-2r}+2e^{-(100-10^{-10})r}+2^{1-r}e^{-2\cdot10^{-8}r}
        \le 2^{-r}e^{-10^{-8}r}.
\]
No estimate conditions on reaching a start or on a previous failure.
\end{proof}

\paragraph{Proof dependencies.}
Proposition~\ref{prop:stage} uses Lemmas~\ref{lem:initial} and
\ref{lem:mainphase}. The first uses Sections~\ref{sec:ranks}--\ref{sec:paid},
the second Section~\ref{sec:maincount}. Both draw on
Sections~\ref{sec:chart}--\ref{sec:splitgap}. Proposition~\ref{prop:last}
uses the list moment in Section~\ref{sec:lists} and the completion
argument in Section~\ref{sec:fallback}. Proposition~\ref{prop:old} is separate.

\section{The assignment tree}\label{sec:chart}

Two assignments can differ on many rows even if very few cells account
for their cost difference. We describe those cells first. The tree below
is the deleted-row representation of~\cite{prior}. We derive its law
because we need to compare probabilities after retaining only some of
the costs.

\subsection{Coordinates}

Work in dimension $m$. Besides a full square we allow a fixed set of
forbidden cells $F=F_0\cup F_1$. Here $F_0$ is a partial matching and
$|F_1|=f\le m-5$. The allowed costs are independent uniforms. The
comparison law, denoted by subscripts $\mathrm e$, has no prohibitions
and uses independent rate-one exponentials. Write $\Exp(a)$ for the
law with survival probability $e^{-ax}$ at $x\ge0$.

Delete a fixed row $\rho$. A full matching exists: complete $F_0$ to a
diagonal and use one of the $m-1$ nonidentity cyclic shifts that misses
$F_1$. In the best matching of the remaining rows, write $v$ for the
unused column. To free another column $w$, move its holder to $v$, or
move it to a third column and move that holder to $v$. At most $2+f$
of the $m-2$ intermediate columns are blocked. Thus all the minima
defining $d_j$ in Section~\ref{sec:stage} exist, and $d_j\le2$ under
the uniform law. Sort by increasing $d_j$, so almost surely
$0=d_1<\cdots<d_m$ and $v$ has rank 1. From now on the subscripts on
column quantities denote ranks unless we specify original names.

From each occupied column $w$ draw an edge to each other allowed
column $j$ for its holder $i$, of length $C_{ij}-C_{iw}$. Every simple
cycle has positive length by uniqueness. Relative to this matching,
one leaving $w$ free decomposes into a path from $w$ to 1 and disjoint
cycles, by comparing in- and out-degrees. Conversely any simple such
path gives a matching. Hence $d_w$ is the shortest distance to 1.
The shortest paths are unique and their first edges form a tree $T$.
Label each edge by the row that moves along it.

For an edge row $i$ the two ends minimize $C_{ij}+d_j$, with value
$u_i$. Another minimizing column gives another shortest walk, necessarily
simple by positivity of cycles. For the restored row $\rho$ there is one
minimizer $\jmath$. Orient the tree toward $\jmath$. Assign each edge
row to its child endpoint and $\rho$ to $\jmath$. This assignment is
optimal: every assignment costs
\begin{equation}\label{eq:slacks}
       \sum_i u_i-\sum_j d_j+\sum_{(i,j)\text{ used}} S_{ij},
       \qquad S_{ij}=C_{ij}+d_j-u_i\ge0,
\end{equation}
and all the chosen cells are tight. Identifying a row with its held
column, its only possible other tight choice is its parent in $T$.
Thus the two tight choices away from the restored row describe the tree
tested in Section~\ref{sec:stage}. They do not indicate tied assignments.

The structure $\mathcal D$ consists of $d,T$, both labellings (columns
and edges), $\jmath$ and the heights $u_i$. Within a fixed combinatorial
choice the tight costs are $u_i-d_j$ at the prescribed incidences. Each
other allowed cost has only its individual lower bound $(u_i-d_j)_+$
and the bounds of its distribution. Indeed, orienting toward any column
in the rectangular problem attains the lower bound for that hole from
the same potentials. This recovers all the $d_j$ and then the minimizing
tree, apart from null ties. The absolute Jacobian is one. Order edges
from root 1 with parents first. At each edge the two costs introduce a
height and the child's potential with determinant $-1$. The last tight
cost introduces $u_\rho$ with derivative one.

\subsection{The exponential law}\label{sec:exponential}

At fixed $d$ put
\[
  F_d(x)=\exp\left(-\sum_l(x-d_l)_+\right),\qquad
  a_j=\int_{d_j}^{\infty} F_d(x)\,dx,\qquad w_{ij}=a_{\max(i,j)}.
\]
For a row of height $x$, the exponential densities of its tight costs
and the survival probabilities of all other costs multiply to $F_d(x)$.
The height must be at least the largest incident tight potential. Thus
integrating a tree row gives weight $w_{ij}$ for edge $ij$. The restored
row gives $a_j$ for winner $j$. Indeed,
\[
 \beta_i=\sum_j w_{ij}= i a_i+\sum_{j>i}a_j=F_d(d_i),
 \qquad \sum_j a_j=\beta_1=1,
\]
by integration of $-F_d'$ above $d_i$. Conditional on $d$, both
labellings are independent uniform, the tree has probability proportional
to its product of edge weights, and the winner independently has law
$(a_j)$. Given these data the heights are independent with densities
proportional to $F_d$ on the stated rays. Conditional on $\mathcal D$,
the nontight costs are independent $(u_i-d_j)_++\Exp(1)$ by exponential
survival. Their slacks are $(d_j-u_i)_++\Exp(1)$ with the same residuals.

\paragraph{Normalizing the tree weights.}
For any positive symmetric edge weights put
\[
  v_{ij}=e_i-e_j,\qquad
  \mathcal L=\sum_{i<j}w_{ij}v_{ij}v_{ij}^{\mathsf T},\qquad
  Q=\sum_T\prod_{ij\in T}w_{ij}.
\]
Each principal cofactor of $\mathcal L$ equals $Q$. To see this, delete
the same coordinate from all $v_{ij}$ and expand the determinant by
multilinearity. Repeated edges give zero. For each set of $m-1$ edges,
summing over orders gives their weight product times the square of the
determinant of their reduced columns. One determinant comes from the
columns, the other from the signed sum of their coordinate products.
Cycles give dependent columns. A forest of this size is a tree, and
expanding successively at a leaf other than the deleted vertex gives
absolute determinant one. Comparing the linear coefficient of
$\det(xI+\mathcal L)$ with the product over eigenvalues now gives
$\det(\mathcal L|_{\mathbf 1^\perp})=mQ$.

For our weights $\mathcal L=\operatorname{diag}(\beta)-(w_{ij})$.
For $2\le j\le m$ the vector with entries 1 before $j$, $-(j-1)$ at
$j$ and zero thereafter has eigenvalue $\beta_j$. Indeed multiplying
by $(w_{il})$ gives $\beta_i-\beta_j$ before $j$ and zero elsewhere.
These vectors form an orthogonal basis of $\mathbf 1^\perp$. With
$\Delta_i=d_{i+1}-d_i$ it follows that
\begin{equation}\label{eq:treeweight}
  Q=\frac1m\prod_{j=2}^m\beta_j
   =\frac1m\exp\left(-\sum_{i<m} i(m-i)\Delta_i\right).
\end{equation}
Each gap separates $i$ lower and $m-i$ higher ranks. The change from
potentials to gaps has determinant one. Multiplying by $m!(m-1)!$ for
the two labellings therefore gives independent gaps
$\Delta_i\sim\Exp(i(m-i))$.

\paragraph{Successors.}
Fix $d$ and root $j$. Give each $i\ne j$ an independent successor $l\ne i$
with probability $w_{il}/D_i$, where $D_i=\beta_i-a_i$. Conditional on
all vertices reaching $j$, the orientations have the required law, since
the denominator is common. The probability $q_j$ of this event satisfies
\begin{equation}\label{eq:treecost}
 q_j=\frac{Q}{\prod_{i\ne j}D_i}\ge\frac{\beta_j}{m}
     \ge \frac{j a_j}{m},\qquad
 \sum_j\frac{a_j}{q_j}\le m(1+\log m).
\end{equation}
Consequently a probability bound uniform in the root before conditioning
can be multiplied by the sum on the right after conditioning and
averaging. This uses the winner law given $d$, before revealing heights.

For later use let $m_-=\floor{m/2}$ and $Y=\sum_{i<m_-}i\Delta_i$.
These summands have rates $m-i$. Their means sum to at most $\log 2$
by integral comparison, and their variances sum to at most $2/m$.
For $\theta=m/32$ the inequality $-\log(1-x)\le x+x^2$ on $[0,1/2]$
gives $\log\E_{\mathrm e}e^{\theta Y}\le\theta\log 2+2\theta^2/m$.
Thus $\PP_{\mathrm e}(Y>1)\le e^{-\Omega(m)}$. Otherwise
$m a_{m_-}\ge\beta_{m_-}=e^{-Y}\ge e^{-1}$, and splitting the sum
in~\eqref{eq:treecost} at $m_-$ bounds it by $em+m\sum_{j>m_-}1/j\le5m$.
Also $a_1\le d_m+1/m$ by integrating beyond $d_m$, and
\begin{equation}\label{eq:potentialtail}
 \PP_{\mathrm e}(d_m>x)\le \exp\bigl(-mx/4+O(\log m)\bigr).
\end{equation}
Indeed the log moment at $m/4$ is at most
$\sum_{i<m}m/(2i(m-i))$ by $-\log(1-x)\le2x$ for $0\le x\le1/2$.

\subsection{Paying only for retained cells}\label{sec:tilt}

\begin{lemma}[Selective comparison]\label{lem:tilt}
Let $H_T$ be the sum of the tight costs. Define
\[
 W=\ind_{\{d_m\le2\}}\exp\left(H_T+\sum_{(i,j)\in F_0}(u_i-d_j)_+\right),
\]
using the column labelling in the last sum. Keep $\mathcal D$ and any
$k$ distinct allowed nontight costs chosen from $\mathcal D$ alone.
Their joint measure under the uniform law is bounded by $e^{3f+k}W$
times their measure under the full exponential law. For all sufficiently
large $m$, $\E_{\mathrm e}W^2\le m^{O(1)}$ uniformly in $F_0$.
\end{lemma}

\begin{proof}
The uniform density vanishes if any tight cell is forbidden or if a
tight or retained cost lies outside $[0,1]$. On its support $u_i\le3$
since each row has a tight cost and $d_m\le2$. The tight density ratio
is $e^{H_T}$ and the other retained costs contribute at most $e^k$.
At lower bound $x=(u_i-d_j)_+$ each integrated allowed cell contributes
$(1-x)_+\le e^{-x}$. Each missing cell contributes one instead of
$e^{-x}$. Those in $F_0$ give the sum in $W$ and the rest cost at most
$e^{3f}$. This compares only the indicated marginals.

For the second moment put $m_+=\ceil{m/2}$ and $z_j=|d_j-d_{m_+}|$.
Condition on the structure except the heights. A height with lower
endpoint $h_i$ is bounded above in a coupling by
$\max(h_i,d_{m_+})+E_i$, with independent $E_i\sim\Exp(m_+)$.
Indeed $F_d(y+x)\le e^{-m_+ x}F_d(y)$ for $y\ge d_{m_+}$ and $x\ge0$.
Integrate over $y\ge\max(h_i,d_{m_+})$ and use independent quantiles.
An edge $vw$ contributes at most $3(z_v+z_w)+2E_i$ to $H_T$ and
the restored row at most $z_\jmath+E_\rho$. For a missing matching cell
use $(u_i-d_j)_+\le(u_i-d_{m_+})_++z_j$. There is at most one per row
and column. Thus
\[
 H_T+\sum_{F_0}(u_i-d_j)_+
 \le 4\sum_v(1+\deg_T v)z_v+3\sum_i E_i .
\]
The exponential moment of $6\sum_i E_i$ is $(1-6/m_+)^{-m}=O(1)$
for $m_+>12$.

Let $B$ be the restriction of $\mathcal L$ to $\mathbf 1^\perp$.
Multiplying each edge weight by $e^{8(z_i+z_j)}$ multiplies $\det B$
by $\E_{\mathrm e}[\exp(8\sum_v\deg_T(v)z_v)\mid d]$. This follows
from the cofactor calculation for arbitrary weights. Conjugating the
new matrix by $B^{-1/2}$ gives the identity plus a positive semidefinite
increment. The log determinant is at most the trace of that increment,
namely
\[
   \sum_{i<j}(e^{8(z_i+z_j)}-1) w_{ij}v_{ij}^{\mathsf T} B^{-1}v_{ij}.
\]
For $i<j$, $v_{ij}$ is orthogonal to all basis vectors indexed above $j$.
The other eigenvalues are at least $\beta_j\ge j a_j$. The factor after
the parentheses is therefore at most $2/j$, with sum $O(\log m)$ over
edges meeting any one vertex. On $d_m\le2$ the parenthesis is at most
an absolute constant times $z_i+z_j$. It remains to integrate
$\exp(C\log m\sum_v z_v)$ for a fixed $C$. But
\[
                 \sum_v z_v=\sum_{i<m}\min(i,m-i)\Delta_i
\]
is a sum of independent exponentials of rates $\max(i,m-i)\ge m/2$.
The moment is at most $(1-2C\log m/m)^{-m}\le m^{4C}$ eventually.
\end{proof}

\section{How many assignments can be cheap?}\label{sec:lists}

Write $N_F(t)$ for the number of allowed assignments within $t$ of the
minimum. A cell outside the minimizer is \emph{eligible} at $t$ if some
such assignment uses it. We need to count both individual assignments
and the union of all their changes. The difference between these counts
will be one factorial.

\subsection{Paths from the target columns}

\begin{lemma}\label{lem:ancestors}
Fix $k\ge1$ column ranks, allowing repetitions. Let $U$ be the union
of their paths to $\jmath$ in $T$, including endpoints. For an absolute
constant $C$, uniformly in the potentials,
\[
 \E_{\mathrm e}(|U|^{2k}\mid d)
       \le m(1+\log m)(C\sqrt{mk})^{2k}.
\]
\end{lemma}

\begin{proof}
Fix the root and work before tree conditioning. Set $a_{m+1}=0$.
From $i$ first choose a prefix size $h\ge\max(i,2)$ with probabilities
$(h-1)(a_h-a_{h+1})/D_i$, then choose uniformly in
$\{1,\ldots,h\}\setminus\{i\}$. The probability of destination $l\ne i$
telescopes to $w_{il}/D_i$, which also proves normalization.

Mark the root. From each unmarked start in turn, mark it and follow
successors, marking new points until arrival at a marked point. We read
each successor at most once. There are at most $k$ arrivals at marked
points. On the tree event, $|U|$ is one plus the number of transitions.
For powers of two $M$ from 2 through $2^{\ceil{\log_2 m}}$, let $N_M$
count transitions with $M/2<h\le M$ and put $V_M=\min(N_M,M)$.
There are at most $M$ distinct destinations in this class. Hence the
total number of transitions is at most $k+\sum_M V_M$.

We give the tail calculation because the prefix sizes depend on the
exploration. We use the following elementary bounds. Sequential indicators
with success probabilities bounded below by $p_{\rm B}$ dominate independent
Bernoulli trials of parameter $p_{\rm B}$, by using the same independent uniforms
for the successive decisions. The reverse holds for upper bounds. For
independent indicators of sum $X$ and mean $\mu$, multiplication gives
$\E e^{vX}\le\exp(\mu(e^v-1))$. Taking $v=-\log 2$ or $v=\log(a/\mu)$
gives
\begin{equation}\label{eq:binomial}
 \PP(X\le\mu/2)\le e^{-\mu/8},\qquad
 \PP(X\ge a)\le e^{-\mu}(e\mu/a)^a\quad(a\ge\mu>0).
\end{equation}

Consider the first $t$ draws of class $M$, for integer
$1024\sqrt{kM}\le t\le M$. If the exploration ends early, complete the
sequence by independent uniform draws on $\{1,\ldots,M\}$. Run until
the next source and prefix in this class are known, or a dummy draw is
needed, before sampling that destination. Its conditional probability
to lie in the first $M/2$ ranks is at least $1/4$, even with one source
excluded. Except with probability $e^{-t/96}$, at least $t/24$ of the
first $\floor{t/2}$ draws do so by~\eqref{eq:binomial}.

If there are already more than $k$ repeats then the $t$ draws cannot
all be real. Otherwise the first half supplies at least $t/24-k$ distinct
targets in the common prefix. Each later draw hits these with probability
at least $t/(64M)$ since $k\le t/1024$ and at most one source is excluded.
The lower binomial comparison has mean at least $t^2/(128M)\ge2k$.
On $V_M\ge t$ all draws are real and there are at most $k$ repeats.
It follows that
\[
        \PP(V_M\ge t)\le e^{-t/96}+e^{-t^2/(1024M)}
                      \le2e^{-t^2/(1024M)} .
\]
Integrating against $2kx^{2k-1}$, using the next integer above $x$ for
the tail and the trivial bound below the cutoff, gives
\[
 \E V_M^{2k}\le(1024\sqrt{kM})^{2k}+2(1024M)^k k! .
\]
Here the second integral uses $y=x^2/(1024M)$ and integration by parts.
For $k\le m$ the triangle inequality in $L^{2k}$ bounds the norm of
$1+k+\sum_M V_M$ by $O(\sqrt{mk})$, since $\sum_M\sqrt M=O(\sqrt m)$.
Apply~\eqref{eq:treecost} to the moment and average over roots. For
$k>m$ use $|U|\le m$.
\end{proof}

\subsection{A box of slacks and a simplex of slacks}

Identify each row with its optimally held column. A changed cycle must
use a chord, since parent arrows are acyclic. Between consecutive chords
it follows parent arrows. For any collection of changed assignments,
every changed row therefore belongs to the ancestor union $U$ of the
targets of the distinct chords used by the collection.

In each application take the complete set of distinct chords of the
assignment or collection being counted. A subset need not account for
all changed rows. Consider unordered sets of $k\ge1$ distinct chords with sources in $U$
and $|U|\ge v>0$. Require the slacks to lie either in $[0,t]^k$ or in
the simplex of nonnegative vectors of sum at most $t$. Use $b=1$ for
the box and $b=2$ for the simplex. For each integer $j\ge0$ the expected
number of these sets is at most
\begin{equation}\label{eq:chordcount}
 m^{C}e^{3f}\frac{(emt)^k}{(k!)^b}
                \bigl(C\sqrt{m(k+j)}\bigr)^{k+j}v^{-j}.
\end{equation}
Indeed there are $m^k$ ordered target lists and at most $|U|^k$ source
lists per target list. Reject invalid choices using the structure alone.
Each set has $k!$ orders. Apply Lemma~\ref{lem:tilt} to these cells only.
Given the structure the reference slacks have independent densities
bounded by one. Their region has volume $t^k/(k!)^{b-1}$. Finally,
\[
 \E_{\mathrm e}[W |U|^k\ind_{\{|U|\ge v\}}]
 \le v^{-j}(\E_{\mathrm e}W^2)^{1/2}
                   (\E_{\mathrm e}|U|^{2(k+j)})^{1/2} .
\]
Repeat one target $j$ more times in Lemma~\ref{lem:ancestors}. This proves
\eqref{eq:chordcount} for sufficiently large dimensions.

\begin{proposition}[List moments]\label{prop:list}
For any fixed positive integer $p_{\rm list}$ there are constants $A_{p_{\rm list}},B_{p_{\rm list}}$ such
that for all $t\ge0$,
\[
                  \E N_F(t)^{p_{\rm list}}\le m^{A_{p_{\rm list}}}\exp(B_{p_{\rm list}} m t^{2/3}+3f).
\]
\end{proposition}
\begin{proof}
Take an ordered $p_{\rm list}$-tuple from the list. Its distinct chords have total
slack at most $p_{\rm list}t$ by~\eqref{eq:slacks}. Mark each chord with the subset
of indices that use it. The marks determine the tuple if it exists.
Indeed, after fixing these cells in one assignment, the remaining tight
bipartite graph is a forest. It is a subdivision of $T$ with row $\rho$
attached as a leaf, followed by vertex deletions. Two different perfect
matchings give an alternating cycle. Thus each set has at most $2^{p_{\rm list}k}$
markings, and the empty set gives only the constant tuple of minima.
Use~\eqref{eq:chordcount} with $b=2$, $p_{\rm list}t$ in place of $t$, $v=1$ and
$j=0$. Since $k!\ge(k/e)^k$ by integrating $\log x$, the result is at most
\[
 1+m^C e^{3f}\sum_{k=1}^{m^2}
       \left(\frac{C_{p_{\rm list}} m^{3/2}t}{k^{3/2}}\right)^k .
\]
For $a>0$ the maximum of $x\log(a/x^{3/2})$ over $x>0$ is
$3a^{2/3}/(2e)$ by differentiation. This gives the bound. At $t=0$
use uniqueness. In bounded dimensions use $N_F(t)\le m!$ directly.
\end{proof}

\begin{proposition}[Eligible cells]\label{prop:eligible}
Fix $D>0$ and $s\ge f+\log m$. Except with probability $e^{-Ds}$ or
less, the following hold simultaneously at every $t\ge0$. Let $K_t$
count eligible chords and $U_t$ count rows containing an eligible cell.
Then
\begin{align*}
 K_t&\le C_D(m^3t^2+s),& U_t&\le C_D(m^2t+\sqrt{ms}).
\end{align*}
There are at most $K_t+U_t$ eligible cells. In every set of $u$ rows
there are at most $C_D(u(1+mt)\log m+s)$ of them. Each individual
assignment within $t$ of the minimum changes at most
$C_D(\sqrt{ms}+mt^{1/3})$ rows.
\end{proposition}
\begin{proof}
For the union of all changes use the box: each eligible chord has slack
at most $t$, but the sum need not be at most $t$. For a single assignment
use the simplex. If there are no chords then no row changes. Otherwise
the respective chord sets satisfy the source restriction
in~\eqref{eq:chordcount}. Set
\[
 a=m^{3/2}t,\qquad z=s+a^{1/(b-1/2)}
  =\begin{cases}s+m^3t^2& b=1,\\s+mt^{2/3}& b=2.\end{cases}
\]
For $k>A z$ take $v=1,j=0$. Apart from $m^C e^{3f}$ the bound is
$(Ca/k^{b-1/2})^k\le2^{-k}$ for sufficiently large $A$. Increasing
$A$ in terms of $D$ absorbs the prefactor in the sum and gives error
at most $e^{-(D+5)s}$.

For $1\le k\le A z$ use $j=\ceil z$ and $v=B\sqrt{mz}$. Summing
\eqref{eq:chordcount} over these $k$ gives at most
\[
 m^C e^{3f}(C_A/B)^j
       \sum_{k\ge0}\frac{(C_A a\sqrt z)^k}{(k!)^b}
 \le m^C e^{3f}(C_A/B)^j\exp\bigl(b(C_A a\sqrt z)^{1/b}\bigr).
\]
For $b=2$ retain the diagonal terms in the square of the exponential
series. Since $a\sqrt z\le z^b$, increasing $B$ gives the same error.
The ancestor union contains every changed row. Each row has at most
one extra tight cell, proving the total cell bound as well.

For the bound in any $u$ rows, choose the rows and specify $k$ distinct
cells to be chords. For these fixed cells test chord status from the
structure. Selective comparison and the box volume bound give probability
at most
\[
      m^{u+C}e^{3f}\binom{um}{k}(et)^k
       \le m^{u+C}e^{3f}(e^2umt/k)^k
\]
after summing over choices. Take $k=\ceil{A_D(u(1+mt)\log m+s)}$.
The base is at most $1/2$ for a sufficiently large constant, and the
sum over $u\le m$ is at most $e^{-(D+5)s}$ on increasing it. Add at
most $u$ tight alternatives.

For simultaneity start at $t=\sqrt{s/m^3}$ for the box, $(s/m)^{3/2}$
for the simplex, and $1/m$ for the row subsets. Double until reaching
one. Round smaller thresholds up to the next tested value. This changes
the bounds only by constant factors, including below the first threshold.
The $O(1+\log m)$ tests fit the stated error. For $t\ge1$ use the
deterministic bounds $m^2,m,um$ for cells, rows and cells in the subset.
If a starting threshold exceeds one its $s$ term already suffices for
the corresponding bound. In bounded dimensions enlarge $C_D$ using the
same deterministic bounds.
\end{proof}

\subsection{Two tests before a split}\label{sec:rectangular}

We return to a full fresh square of size $n/2\le m\le n$ with
$C_0L\le r\le R$. Constants below can depend on an arbitrary fixed
$D>0$. When combining finitely many tests we use a larger $D$ in the
individual bounds. All assertions are uniform for sufficiently large $n$.

\begin{lemma}[A restored row]\label{lem:firstcolumn}
Delete a fixed row. Write $D_c$ for the minimum leaving column $c$ free,
with order statistics $D_{(i)}$. Except with probability at most $e^{-Dr}$,
for every deletion and every $q\le m/4$,
\[
       D_{(2q)}-D_{(q)}\le C_D(\log n+r/q)/n .
\]
For any fixed deleted-row matrix satisfying these inequalities, restore
an independent row with one specified corner forbidden. The probability
that its winning column belongs to any set of at most $\sqrt{nr}\,r^{.02}$
columns specified before the row is drawn is at most $r^{-.06}$.
\end{lemma}
\begin{proof}
Use the matching with cheapest hole. If $b$ has holder $i$, the
shortest-path inequality gives $D_b\le D_c+C_{ic}$ for every $c$.
Thus a violation at threshold $t_q=C_D(\log n+r/q)/n$ forces all entries
above $t_q$ between the first $q$ columns and the holders of ranks above
$2q$. Even allowing every choice of deleted row, columns and remaining
$m-2q$ rows, this has probability at most
$n^{3q+2}e^{-q(m-2q)t_q}$ for $t_q\le1$, and zero otherwise. Summing
over $q$ proves the first assertion.

Put $l=\floor{m/4}$. Double each starting rank $i<l$ until it reaches
or passes $l$. The sum of the logarithmic terms is $O_D(\log^2 n/n)$
per rank and the other terms sum to $O_D(r/(ni))$. Thus for $u$ columns
in a set $S$,
\[
 \sum_{c\in S}(D_{(l)}-D_c)_+
      \le C'_D(u\log^2 n+r\log n)/n .
\]
Among the first $l$ columns excluding the corner, a new price is at most
$100\log n/n$ except with probability at most $n^{-5}$ by independence.
On this event of a low price, a winner $c\in S$ needs price at most
$100\log n/n+(D_{(l)}-D_c)_+$. Union bound on the new prices without
conditioning on their minimum. The probability is at most
\[
 n^{-5}+100u\log n/n+C'_D(u\log^2 n+r\log n)/n\le r^{-.06}.
\]
Indeed after multiplication by $r^{.06}$ the largest term is
$O_D(r^{.58}n^{-1/2}\log^2 n)=o(1)$ since $.58\cdot .84<1/2$.
\end{proof}

\begin{lemma}[Width]\label{lem:width}
Except with probability at most $e^{-Dr}$, every cycle of length $s\le h$
in the fresh optimum has at most $r^6$ exits of key increase at most
$r^{.002}V/(ns)$.
\end{lemma}
\begin{proof}
Forcing an exit gives exactly the child key. Set $t=r^{.002}V/(ns)$.
To avoid a factor $\log n$ when $r$ itself is logarithmic, use the
one-row estimate before summing over thresholds. The probability that
some row contains at least $k$ eligible chords is at most
$m^{1+C}(e^2mt/k)^k$ by the same box calculation. At
$k=\floor{r^2/2}$ this is $e^{-\omega(r)}$, even after summing over
lengths, since $mt\le r^{1.003}$ and $\log n=O(r)$. Add one tight cell.

Apply Proposition~\ref{prop:eligible} with tail parameter $r$ to the
number of eligible rows. Given the costs without labels and the cycle type,
each cycle of length
$s$ occupies a uniform $s$-set before any priority choice. Here one can
order cycles of equal length uniformly for the count. The expected
number of eligible rows in it is at most
\[
           C_D s(m^2t+\sqrt{mr})/m=O_D(r^{1.003}+s/H)
                                      =O_D(r^{1.003}),
\]
on the eligible-row event, since $h/H=O(J^{40})$. The probability of
at least $k=\ceil{r^4}$ such rows is at most $(e\mu/k)^k$ for mean
$\mu$: choose $k$ positions and bound their joint probability by the
$k$-th power of the eligible fraction. Sum over at most $m$ cycles.
Multiplying the two bounds gives the claimed width.
\end{proof}

\section{Joining cycles with overlapping switches}\label{sec:joining}

\begin{center}\small
\begin{tabular}{ll}
\multicolumn{2}{l}{\textbf{Joining and gap notation}}\\
$\kappa_{\rm j}$ & constant in the logarithmic girth requirement\\
$p_{\rm letters}$ & number of unmarked letters\\
$p$ & upper construction scale $\min(r,H)^{1/100}$\\
$X_0,X_1$ & independent price arrays, not search priorities\\
\end{tabular}
\end{center}

The assignment tree supplies cheap switches. Whether they produce a
tour depends on a single permutation shared by all the switches. The
following lemma lets the original permutation have many cycles. Its
\emph{type} is the multiset of their lengths.

\begin{lemma}[Joining]\label{lem:joining}
Fix $\delta,C,h_0>0$. Take $\kappa_{\rm j}$ sufficiently large in terms of $\delta$
and $m\ge m_0(\delta,C,h_0,\kappa_{\rm j})$. Let $Q$ be uniform on a type on $m$
letters of girth at least $\kappa_{\rm j}\log m$. Before drawing $Q$ within its type,
fix $T\ge m^4$ permutations $\sigma_i$, each a single cycle on its
support $S_i$, such that $\operatorname{sgn}(Q\sigma_i)=(-1)^{m-1}$.
Suppose the following hold.
\begin{enumerate}
\item For each ordered pair $i\ne j$, $|S_i\setminus S_j|\ge\delta m$.
\item Outside a set $E$ of at most $m^{.09}$ letters, each trial either
fixes $x$ or sends it to $f(x)\ne x$ for a common partial injection $f$.
Every moved point outside $E$ has a defined image. The number of distinct
pairs $(x,\sigma_i(x))$ with $x\in E$ is at most $m^{.09}$.
\item Each letter has one of $M\ge\log m$ owners, with at most $Cm/M$
letters per owner. For any $h\le h_0\log m$ owners, at least
$2^{-h-1}T$ trials fix all their letters.
\end{enumerate}
Then for some $b>0$ depending only on these constants,
\[
          \PP(\text{no }Q\sigma_i\text{ is one cycle})\le m^{-b}.
\]
\end{lemma}

Put $k=\floor{(\log m)/100}$. Let $X_i$ indicate that $Q\sigma_i$ is
one cycle and $Y_i$ that it has no cycle of length at most $k$. A short
cycle common to two products can prevent both tours. Instead of bounding
the variance of $\sum_i X_i$, we subtract a weighted sum of the $Y_i$.
We first show that many $Y_i$ survive. We then compute the weights by
permuting letters private to each of two trials.

\subsection{Short cycles seen by all trials}

Place the letters uniformly in successor slots of the given type.
A prescription of $a\le2k$ distinct arrows of $Q$ forming disjoint
paths has probability
\begin{equation}\label{eq:slots}
                     (1+O(k^2/m))m^{-a}.
\end{equation}
Indeed $v$ paths occupy $a+v$ slots. Pick their starting slots
independently. A path cannot repeat a slot by girth. Two paths collide
with total probability $O(k^2/m)$ by summing over position pairs.
Divide the number of legal placements by the falling factorial
$(m)_{a+v}=m(m-1)\cdots(m-a-v+1)$. A closed prescription of this size
is impossible.

A \emph{pattern} is a cyclic order of $s\le k$ distinct letters outside
$E$, with each step from $x$ designated straight or switched. Its next
letter must be $Q(x)$ or $Q(f(x))$, respectively. Require a defined
image at each switch, at least one switch, and $V\cap f(V)=\varnothing$
for the vertex set $V$, counting only defined images. A trial matches
the pattern if it makes exactly these choices on $V$. Occurrence of the
pattern prescribes $s$ arrows forming disjoint paths: the switched steps
break the cycle and introduce distinct inputs outside $V$.

\begin{lemma}\label{lem:patterns}
The joint indicators of pattern occurrences differ in total variation
by $O(k^{O(1)}4^k/m)$ from independent Poisson counts of means $m^{-s}$.
Except with probability $O(m^{-1/2})$, every cycle of length at most $k$
in every trial product is a matched pattern.
\end{lemma}
\begin{proof}
Write $I$ for the indicator vector and $p_P$ for the probability of
pattern $P$. Let $B$ be the at most $2k$ labels in its prescribed arrows.
Couple $I$ to a vector $I^P$ conditional on occurrence of $P$. Move $B$
from its original placement on slots $H$ to an independent uniform legal
placement on slots $H'$. Move the displaced labels from $H'\setminus H$
to $H\setminus H'$ by a bijection fixed given the placements. The other
labels are uniform given both placements on either side.

A changed pattern touches $B$ or a displaced label at an arrow endpoint.
On either side the expected number touching $B$ is $O(k^{O(1)}2^k/m)$,
excluding $P$ on the conditioned side. To prove this, start at a vertex
of $B\cup f^{-1}(B)$ and follow a prescribed word of step choices.
Stop if the word violates the pattern conditions. All queried inputs
are distinct. If every query is forced by $P$, all cycle vertices are
targets of $P$. On these vertices the disjointness and injectivity
conditions leave only the choices of $P$, so this cycle is $P$.
Otherwise the last fresh answer must be the starting letter or a
possible source of the next forced step. The latter lies among forced
inputs or their $f$-preimages. At any proposed last query these are
$O(k)$ labels, each of conditional probability at most $2/m$ by the
ratio in~\eqref{eq:slots}. Sum over starting points, words and last
query positions.

Patterns not touching $B$ have expected total $O(2^k)$ on either side,
by~\eqref{eq:slots} applied also to the combined prescriptions.
Given the old labelling, each slot belongs to $H'$ with probability
$O(k/m)$ by the path placement count. The new labelling is independent
of the old placement of $B$, so on the new side each slot belongs to
$H$ with probability $|B|/m$. Summing over pattern endpoints bounds the
additional contribution of displaced labels. With $e_P$ a coordinate
vector we obtain
\[
                \E\|I-(I^P-e_P)\|_1=O(k^{O(1)}2^k/m).
\]

For completeness take any indicator test of the count vector. Retain
each occurrence independently with probability $t$ and add independent
Poisson counts of means $(1-t)p_P$. Differentiate the expectation of
the test from $t=0$ to 1. Differentiating the retention probabilities
gives a sum over $P$ of $p_P$ times the expected forward difference in
coordinate $P$, evaluated on the thinned $I^P-e_P$ plus the added counts.
Indeed differentiation fixes the choice at $P$ first to present and
then to absent, with all other choices unchanged. Differentiating the
Poisson probabilities subtracts the same expression using $I$ instead:
the derivative with respect to a mean is the difference of the preceding
and current probabilities. The exponential series and its derivative
converge absolutely and uniformly here for fixed $m$. Couple common
retentions and added counts. The absolute derivative is at most
$2\sum_P p_P\E\|I-(I^P-e_P)\|_1$. Since $\sum_P p_P=O(2^k)$, integration
proves the asserted bound with means $p_P$. The cost of changing them to
$m^{-s}$ is at most the sum of absolute changes, by adding independent
Poisson counts of the excess means. Apply~\eqref{eq:slots} again.

It remains to count short cycles omitted by this description. List their
ordered pairs $(x,\sigma_i(x))$, allowing all possible choices at each
position. Lists touching $E$ number at most $(2m+m^{.09})^s-(2m)^s$.
Outside $E$, a collision $f(x)=y$ among the vertices leaves at most
$O(s^2 2^s m^{s-1})$ lists. Each feasible list has distinct inputs since
its targets are distinct. It costs at most $2m^{-s}$ by~\eqref{eq:slots}.
Summing gives $O(m^{-1/2})$. A cycle with no switch is too short for $Q$.
\end{proof}

\subsection{Keeping many trials free of short cycles}

\begin{lemma}\label{lem:survival}
For every sufficiently small fixed $a>0$,
\[
                \PP\left(\sum_i Y_i<m^{-a}T\right)=O(m^{-a/2}).
\]
\end{lemma}
\begin{proof}
Use the independent Poisson experiment of Lemma~\ref{lem:patterns}.
Place each occurrence at an independent uniform time in $[0,1]$. Counts
in disjoint intervals are independent Poisson: for a partition of lengths
$t_i$ the joint probabilities at counts $n_i$ for one mean $\mu$ are
$e^{-\mu}\prod_i\bigl((\mu t_i)^{n_i}/n_i!\bigr)$ by the multinomial formula.
At each occurrence remove every matching trial.

For a set $J$ of owners let $F_J$ be the number of remaining trials
fixing all their letters, divided by the original $T$. Set
\[
 \theta=\frac{a\log m}{20M},\qquad d=\floor{100\theta M},\qquad
 V_J=\frac1{\max(F_J,m^{-a})},\qquad
 V=\sum_{|J|\le d}\theta^{|J|}V_J .
\]
Take $a<\min(h_0/5,1/10)$. Initially $V\le2(1+2\theta)^M$ by the
owner condition. Terms with $F_J\le m^{-a}$ cannot increase. For any
other term consider an arrival removing a fraction $z$ of its subfamily.
If $z\le1/2$, the increase in $V_J$ is at most $2zV_J$. The sum of
rates times $z$ is at most $\sum_{s\le k}1/s$, since each trial specifies
at most one colouring of each cyclic order.

If $z>1/2$, designate the owner $x$ of a switched letter. Then $x\notin J$,
and all trials counted by $F_{J\cup\{x\}}$ survive this arrival. The new
$V_J$ is at most the old $V_{J\cup\{x\}}$. For fixed $x,J$ the total
rate of such arrivals is $O(1/M)$. Indeed bound their indicators by
$4z^2$ and draw two trials independently from the subfamily. Distinct
trials can agree only off both private sets. For length $s$, choosing
a position owned by $x$ cancels the rotation factor $1/s$. The matching
rate is at most $(C/M)(1-2\delta)^{s-1}$, counting with replacement.
Equal trials cost at most $C/M$ per length and occur with probability
at most $m^a/T$. Sum over $s$.

Each enlarged set of size at most $d$ has at most $d$ parents. Thus
these increases inside the sum contribute at most $O(d/(M\theta))V$ per
unit time. At size $d$ use $V_{J\cup\{x\}}\le m^a$ instead. The boundary
contribution is $O(m^a\binom Md\theta^d)=o(1)$ since
$\binom Md\theta^d\le(eM\theta/d)^d\le(e/90)^d$ eventually.
Consequently
\[
          (\E V)'\le O(1+\log k)\E V+o(1).
\]
For fixed $m$ the probability of multiple arrivals in an interval of
length $dt$ is $O(dt^2)$, justifying the derivative. Integrating with
an exponential factor gives $\E V(1)\le m^{a/10+o(1)}$. On failure
$V_\varnothing=m^a$. Markov's inequality and Lemma~\ref{lem:patterns}
prove the claim.
\end{proof}

\subsection{Permuting private letters while fixing markers}\label{sec:anchor}

We will cut the private intervals of one trial from the rest of its
cycle. Each cut keeps a marker at which the interval must reattach.
We give the averaging calculation of~\cite{prior} with the estimates
needed when the other permutation has many cycles.

\begin{lemma}[Marked letters]\label{lem:marked}
Let $d=p_{\rm letters}+r'\asymp m$ letters consist of $p_{\rm letters}$ unmarked letters and $r'$
markers. Permutations $\alpha,\beta$ satisfy the following conditions:
$\alpha$ has at most $m^{.1}$ fixed points, $r'\le m^{.1}$, and $\beta$
has at most $m^{.1}$ cycles and sends every marker to an unmarked letter.
Let $g$ uniformly permute the unmarked letters, fixing all markers.
If $\operatorname{sgn}(\alpha\beta)=(-1)^{d-1}$, then
\[
       d\,\PP(\alpha g\beta g^{-1}\text{ is one cycle})=2+O(m^{-.02}).
\]
\end{lemma}
\begin{proof}
Use permutation matrices sending $e_i$ to $e_{\rho(i)}$. On the space
$E_0=\mathbf 1^\perp$ we have
\[
 d\,\ind_{\{\rho\text{ is one cycle}\}}=\det(I-\rho|_{E_0})
     =\sum_j(-1)^j\operatorname{tr}\bigl(\textstyle\bigwedge^j(\rho|_{E_0})\bigr).
\]
Indeed each cycle of length $l$ contributes $1-z^l$ to $\det(I-z\rho)$.
Divide by $1-z$ for the constant vector and set $z=1$. The entries of
the exterior power are the corresponding minors by multilinearity in
an ordered wedge basis. Its trace therefore sums the principal minors.

Split $E_0=X\oplus Y$ orthogonally. Here $X$ consists of zero-sum vectors
on unmarked letters extended by zero, and $Y$ has dimension $r'$ and is
fixed pointwise by $g$. Every operator on $\bigwedge^j X$ commuting with
all $g$ is scalar. For $j=0$ this is immediate. For $1\le j<p_{\rm letters}$ consider
first the commuting operators on $\bigwedge^j\mathbb R^{p_{\rm letters}}$. Their entries
are indexed by $j$-sets $A,B$. If $|A\setminus B|\ge2$, transposing two
elements of that difference negates the row vector but fixes the column
vector. The entry vanishes. Each remaining intersection size determines
the entries up to signs from one entry by transitivity. Thus the space
has dimension at most two. The identity and the projection onto
$\bigwedge^jX$ are independent members. Extend an operator on the latter
space by zero to obtain the assertion.

No nonzero map $T$ intertwines distinct degrees on $X$. Otherwise
$T^{\mathsf T}T$ and $TT^{\mathsf T}$ are nonzero scalar identities, so
the actions are equivalent. A transposition has a single negative
eigenvalue on $X$, hence normalized trace $1-2j/(p_{\rm letters}-1)$ in degree $j$,
which distinguishes the degrees.

In degree $j+l$ take the diagonal block on
$\bigwedge^jX\otimes\bigwedge^lY$, with $X$ factors first. Write
$A^\rho_{jl}$ for its partial trace over the first factor, summing entries
with the same $X$ index on both sides. Averaging the exterior action of
$g\beta g^{-1}$ gives an operator commuting with all unmarked permutations.
Between different degrees of $X$ its blocks vanish. On a diagonal block
it is the identity on the first factor times
$A^\beta_{jl}/\binom{p_{\rm letters}-1}j$ on the second, since conjugation preserves
each partial trace. Multiplying by the action of $\alpha$ gives
\begin{equation}\label{eq:marked}
 d\,\PP(\alpha g\beta g^{-1}\text{ is one cycle})=
 \sum_{j=0}^{p_{\rm letters}-1}\sum_{l=0}^{r'}(-1)^{j+l}
 \frac{\operatorname{tr}(A^\alpha_{jl}A^\beta_{jl})}{\binom{p_{\rm letters}-1}j}.
\end{equation}

\paragraph{Coefficients.}
Use subscripts $X,Y$ for blocks of $\rho|_{E_0}$. As formal series,
\[
 \sum_j z^j A^\rho_{jl}=\det(I+z\rho_{XX})\,
 \bigwedge^l\!\left(\rho_{YY}-z\rho_{YX}(I+z\rho_{XX})^{-1}\rho_{XY}\right).
\]
For two $l$-sets of $Y$ coordinates take the corresponding minor together
with all $X$ rows and columns of
$\left(\begin{smallmatrix}I+z\rho_{XX}&z\rho_{XY}\\
\rho_{YX}&\rho_{YY}\end{smallmatrix}\right)$.
Expanding on the identity entries leaves the same $X$-set on both sides
with cancelling signs, and a power of $z$ per retained $X$ row. This
gives the left side. Eliminating the lower left block gives the right.

Let $W$ be the unmarked square of $\rho$ and $u$ its unit constant vector.
The cofactor formula in a basis ending with $u$ gives
\[
    \det(I+z\rho_{XX})=\det(I+zW)\,u^{\mathsf T}(I+zW)^{-1}u.
\]
Each cycle entirely unmarked contributes $1-(-z)^s$ for its length $s$.
The remaining paths give triangular blocks with unit diagonal in $I+zW$.
Every coefficient of the second factor has absolute value at most one
by the geometric series and $\|W\|\le1$. Thus coefficients through degree
$j$ of the product are bounded by $D_j^\rho$, the number of subsets of
intact cycles of total length at most $j$.

All coefficients in the exterior power's argument have norm at most one
as products of contractions. For $\beta$ its constant coefficient has
norm at most $3r'/p_{\rm letters}$. Indeed a unit vector of $Y$ has constant unmarked
coordinate of magnitude at most $\sqrt{r'}/p_{\rm letters}$ by its zero sum. Pair two
such vectors under $\beta$. The marked-to-marked term vanishes, each
cross term costs at most $\sqrt{r'}\sqrt{r'}/p_{\rm letters}$, and the unmarked term
costs at most $p_{\rm letters}(\sqrt{r'}/p_{\rm letters})^2$.

Embed wedges isometrically as signed sums of ordered tensors divided by
$\sqrt{l!}$. Applying the same matrix to every factor restricts to its
exterior action. There are $\binom{j+l}j$ allocations of degree at most
$j$ among $l$ tensor factors, leaving the rest to the determinant. At
least $(l-j)_+$ factors have degree zero. Multiplication of tensor norms
and the triangle inequality give
\[
 \|A^\rho_{jl}\|\le D_j^\rho\binom{j+l}j a_\rho^{(l-j)_+},
       \qquad a_\alpha=1,\qquad a_\beta=3r'/p_{\rm letters},
\]
with a zeroth power interpreted as one.

\paragraph{Summation.}
Complementary blocks $(j,l)$ and $(p_{\rm letters}-1-j,r'-l)$ have equal absolute
contributions. Indeed signed complementation $*$ of an orthonormal wedge
basis satisfies $v\wedge *w=\langle v,w\rangle$ times the unit volume
element in equal degrees. An orthogonal map $U$ preserves inner products
and multiplies volume by $\det U$, so in degree $s$,
$*\bigwedge^s U=(\det U)(\bigwedge^{d-1-s}U)*$. Apply this to the whole
product on $E_0$ before averaging. In particular degree zero and the top
degree together contribute two by parity.

For $j=0$, $l>0$ the sum of absolute values is at most
$(1+3r'/p_{\rm letters})^{r'}-1$. For $1\le j\le(p_{\rm letters}-1)/2$ put $x=\sqrt{j/(p_{\rm letters}-j)}$ and
$H(t)=-t\log t-(1-t)\log(1-t)$. Then
\begin{align*}
 D_j^\beta&\le\min\{2^{m^{.1}},(1+m^{.1})^j\},\\
 D_j^\alpha&\le x^{-j}(1+x)^{m^{.1}}(1+x^2)^{p_{\rm letters}/2}
        \le\exp\bigl(m^{.1}x+p_{\rm letters}H(j/p_{\rm letters})/2\bigr).
\end{align*}
For the first bound encode a subset by its ordered indices padded with
zeros. For the second weight subsets by $x$ to their total length.
Each nontrivial cycle contributes at most $1+x^2$ and there are at most
$p_{\rm letters}/2$ of them on unmarked letters.

For $j\le\sqrt{p_{\rm letters}}$, $D_j^\alpha\le2(e{p_{\rm letters}}/j)^{j/2}$ by
$H(t)\le t\log(e/t)$. Bound the trace in~\eqref{eq:marked} by dimension
$\binom{r'}l$ times the two norms. Using
$\binom{j+l}j^2\le16^j4^{(l-j)_+}$ and
$\binom{r'}l\le(1+r')^{\max(j,l)}$, the absolute sum over $l$ is at most
\[
 \frac{D_j^\alpha D_j^\beta}{\binom{p_{\rm letters}-1}j}[16(1+r')]^j
       \left(j+1+\sum_{v\ge1}(12r'(1+r')/p_{\rm letters})^v\right).
\]
The denominator is at least $((p_{\rm letters}-1)/j)^j$ by the product formula. This
leaves $O(j+1)(O(m^{-.05}))^j$ since $m^{.2}\sqrt{j/p_{\rm letters}}=O(m^{-.05})$.
For larger $j$ the numerator summed over $l$ is at most
$D_j^\alpha 2^{m^{.1}+r'}d^{2r'}$. The denominator is at least
$e^{p_{\rm letters}H(j/p_{\rm letters})}/(2(p_{\rm letters}+1))$: at parameter $j/p_{\rm letters}$ the binomial probability
at $j$ is maximal by consecutive ratios, and $(p_{\rm letters}-j)/p_{\rm letters}\ge1/2$.
Since $p_{\rm letters}H(j/p_{\rm letters})\ge j\log 2$, the remaining terms decay exponentially
in $j$. Summing both halves proves the error in the lemma.
\end{proof}

\subsection{A second moment with the short cycles removed}

\begin{proof}[Proof of Lemma~\ref{lem:joining}]
Fix two distinct trials $i,j$. Write $D_i=S_i\setminus S_j$, and
similarly for $D_j$. Denote the fractions of letters in the two private
sets, the intersection and neither support by $a_i,a_j,c,u$ respectively.
Put $d_i=a_i+c$ and $d_j=a_j+c$.

\paragraph{Private intervals.}
Along $\sigma_i$ the letters of $D_i$ form at most $2|E|+1$ intervals.
In fact a private letter outside $E$ going to a common letter forces
that letter's predecessor in $\sigma_j$ to be exceptional by injectivity
of $f$. Different exits give different predecessors. There are also
at most $|E|$ exceptional exits, or the entire cycle is private.

Add each proper interval's predecessor as a marker to $D_i$, obtaining
$H_i$. Close each interval with its marker to form a cycle, retaining a
whole private cycle if present. Let $\beta_i$ be the resulting permutation
on $H_i$, extended by the identity. Then $\xi_i=\sigma_i\beta_i^{-1}$
fixes $D_i$ pointwise, since the preimages of private letters agree.
Each marker maps to a private letter under $\beta_i$.

Independently permute the two private sets by uniform $g_i,g_j$.
Replacing $\sigma_i$ by $\xi_i g_i\beta_i g_i^{-1}$ and likewise for
$j$ simultaneously conjugates the two trials by $g_i g_j$. This preserves
the joint average by conjugation invariance of $Q$. For $\E X_iY_j$
use only $g_i$, which commutes with $\sigma_j$. With $Q$ fixed, the
randomized tour tests use independent private permutations.

If any cycle of $Q\xi_i$ misses $H_i$, it survives the change and
prevents a tour. Otherwise erase the other letters from its cycles to
obtain the first-return permutation $\alpha_i$ on $H_i$. The new
first-return permutation is $\alpha_i g_i\beta_i g_i^{-1}$, since only
departures from $H_i$ change. Erasing $m-|H_i|$ letters without losing
a cycle multiplies the sign by $(-1)^{m-|H_i|}$, so parity is correct.
The number of markers and of cycles of $\beta_i$ on $H_i$ are each at
most $2|E|+1\le m^{.1}$ eventually. We control the fixed points of
$\alpha_i$ next.

\paragraph{Cycles with at most one visit.}
Take any fixed permutation $\xi$ and set $H$ of size at least $\delta m$.
For $z\le\eta m$ distinct prescribed arrows of $Q$ forming a partial
bijection with $v$ paths and possibly some closed components, the slot
count gives
\[
 \PP(\text{prescription})\le\frac{m^{v+z/(\kappa_{\rm j}\log m)}}{(m)_{z+v}}
                  \le m^{-z}\exp(z/\kappa_{\rm j}+8\eta z).
\]
Each closed component requires at least $\kappa_{\rm j}\log m$ arrows and has at
most $m$ choices of initial slot. Use $v\le z$, $\eta<1/4$ and
$-\log(1-t)\le2t$ for $t\le1/2$ in the denominator. A cycle of $Q\xi$
of length $z$ visiting $H$ at most once has at most
$m^z(1-\delta)^{z-1}$ descriptions, starting at the possible visit.
Apply $\xi$ to the tails to prescribe $z$ arrows. Choose $\eta$ small,
then $\kappa_{\rm j}$ large, for geometric decay in $z$.

For $z>\eta m$ compare to an unrestricted uniform permutation. If the
type has $b'$ cycles, its probability is at least $m^{-b'}/b'!$ by
ordering the cycles, dividing by their lengths for rotations and forgetting
orders among equals. Since $b'\le m/(\kappa_{\rm j}\log m)$ we pay at most $e^{2m/\kappa_{\rm j}}$.
Unrestricted multiplication preserves uniformity. The mean cycle count
at length $z$ is $1/z$ by counting ordered distinct letters modulo
rotation. Designating the possible visit in $z$ ways and sampling the
other positions without replacement bounds the mean with at most one
visit by $(1-\delta)^{z-1}$. Increasing $\kappa_{\rm j}$ absorbs the comparison cost.

Thus a cycle with at most one visit and length above $k$ occurs with
probability $O(m^{-\gamma})$ for some $\gamma>0$. Above $C_1\log m$
the bound is $O(m^{-12})$ for sufficiently large $C_1$. The number of
shorter cycles with exactly one visit has bounded factorial moment of
order 120. Indeed sum over ordered disjoint cycles, applying the first
slot bound to their combined $O(\log m)$ arrows. The resulting product
of 120 geometric sums is bounded. More than $m^{.1}$ visits of this
kind in distinct cycles cost $O(m^{-11})$ by the factorial moment and
the longer-cycle bound. Each fixed point of the first return corresponds
to one such cycle. Hence, apart from probability $O(m^{-11})$, the
conditional tour probability when no cycle misses $H_i$ is
$(2+O(m^{-.02}))/(ma_i)$ by Lemma~\ref{lem:marked}. Replacing $|H_i|$
by $ma_i$ here costs relative error $O(m^{-.91})$.

\paragraph{Cancellation.}
Put $w_i=2/(md_i)$ and define
\[
 B_i=\sum_{s\le k}\frac{1-(1-d_i)^s}{s},\qquad
 B_{ij}=\sum_{s\le k}\frac{(u+c)^s-u^s}{s},\qquad
 U_i=w_i e^{B_i}Y_i .
\]
In the Poisson experiment the intensity matched by $i$ is
$B_i+O(m^{-1/2})$. The intensity matched by both trials is
$B_{ij}+O(m^{-1/2})$: each letter must be common or untouched, with
at least one common. To see the counts, sample ordered letters with
replacement and divide by $s$ for rotation. Repetitions, exceptional
letters, markers and pairs $f(x)=y$ together affect at most
$O(k^{O(1)}m^{-.9})$ of the summed intensities by fixing one or two
positions. The colour at a position is fixed by the trial.

The intensity for $i$ missing $H_i$ is therefore, to the same accuracy,
\[
     \sum_{s\le k}\frac{(1-a_i)^s-(1-a_i-c)^s}{s}
        =\log(d_i/a_i)+O(m^{-\gamma}).
\]
Here and below decrease $\gamma>0$ if needed. The identity uses the
series for $-\log(1-x)$, with a geometric tail since $a_i\ge\delta$.
The common intensity is still $B_{ij}$ up to the error when requiring
one or both private sets with their markers to be missed. In fact common
matches already avoid the private sets. Also
$B_{ij}=\log((a_i+a_j+c)/(a_i+a_j))+O((1-2\delta)^k)$.

Cycles missing $H_i$ coincide for $Q\xi_i$ and $Q\sigma_i$ because
the multipliers agree off $H_i$. Longer missed cycles have probability
$O(m^{-\gamma})$ by the visit estimate. For the short ones apply
Lemma~\ref{lem:patterns}. The probability of no Poisson occurrence in a
union is the exponential of minus the sum of intensities plus their
intersection intensity. For no missed cycle the individual factor is
$a_i/d_i$, and for $Y_i$ it is $e^{-B_i}$, up to the stated errors.
Multiplication by the conditional tour factor $2/(ma_i)$ or the weight
$w_i e^{B_i}$ thus gives $w_i$ in either case. In particular
\[
    \frac{\E X_iX_j}{w_iw_j},\qquad
    \frac{\E X_iU_j}{w_iw_j},\qquad
    \frac{\E U_iU_j}{w_iw_j}
    \quad\text{all equal}\quad e^{B_{ij}}+O(m^{-\gamma}).
\]
The fixed-point exceptions cost $O(m^2m^{-11})$ after normalization.
The other probability errors incur at most logarithmic powers since
$e^{B_i}\le ek$ and $a_i\ge\delta$. These losses fit a smaller $\gamma$.

Subtracting cancels the common term for each distinct pair. The diagonal
costs $O(T)$, so for $0<\gamma<1$ sufficiently small and $T\ge m^4$,
\[
                \E\left(\sum_i(X_i-U_i)\right)^2
                      =O(T^2m^{-2-\gamma}).
\]
On survival of $m^{-a}T$ trials we have $\sum_i U_i\ge2Tm^{-1-a}$.
Choose $a<\gamma/4$ small enough for Lemma~\ref{lem:survival}. If no
tour occurs, Markov's inequality on the square bounds the probability
of this survival by $O(m^{2a-\gamma})$. Adding the probability of fewer
survivors and decreasing the exponent proves the lemma.
\end{proof}

\section{Preparing cheap switches before seeing the labels}\label{sec:prepare}

We now bound the gap between a minimum assignment and a tour. First
consider a minimum assignment with no short cycle. The aim is a gap
small enough to bound the number of subsequent ranked extractions.
Throughout the gap argument $n$ denotes the dimension of the fresh
square itself. We return to the original stage parameters at the point
of application.

\begin{proposition}[Terminal gap]\label{prop:terminalgap}
Fix $D,\epsilon>0$. Suppose that the square has independent uniform
costs, either full or with the diagonal forbidden. Let $\lambda$ be its
minimizing assignment in city coordinates. Write
\[
  H=\sqrt{n/r},\qquad \nu=\log r,\qquad t=\frac r{nH},\qquad
  g=H\nu^{40}.
\]
Then for $C_0$ sufficiently large and all sufficiently large $n$,
\begin{equation}\label{eq:terminalgap}
 \PP\bigl(\operatorname{girth}(\lambda)\ge g,\ Z-A>\epsilon t\bigr)
       \le e^{-Dr},\qquad C_0\log n\le r\le n/(\log n)^{100000}.
\end{equation}
\end{proposition}

We first prepare disjoint sets of switches using only ranks and costs.
Then we expose city labels to raise the girth in stages and finally to
join the long cycles. The price of preparing a group of joining trials
determines which construction we use. We give both on overlapping ranges:
\begin{align*}
 \text{lower range:}\quad&C_0\log n\le r\le(2\log n)^{10^{23}},\\
 \text{upper range:}\quad&(\log n)^{10}\le r\le n/(\log n)^{100000}.
\end{align*}
The lower range permits any fixed power in place of $10^{23}$.

\subsection{Costs and labels}

Use the full exponential law of Section~\ref{sec:exponential}. Identify
rows by their optimally held column ranks. The original column labelling
makes $\lambda$ a uniform permutation independent of all data in these
coordinates. Indeed each assignment of the names to the ranks has the
same probability, also given the row labelling. A switch $\sigma$ gives
$\lambda\sigma$ and costs the sum of its slacks. Use independent arrays
$X_0,X_1$ of rate-$1/2$ exponentials on ordered rank pairs, also on tight
cells. On each nontight cell write the slack as
\[
           (d_j-u_i)_++\min\{X_0(i,j),X_1(i,j)\}.
\]
The survivals multiply to $e^{-x}$. For later use every slack, including
zero on tight cells, is at most $(d_j-d_i)_++X_1(i,j)$ since $u_i\ge d_i$.

It suffices to obtain error $e^{-D' r}$ in this experiment for arbitrarily
large fixed $D'$, counting failure jointly with the girth condition.
Indeed, on a valid uniform structure, an allowed nontight cost above its
lower bound has independent uniform remainder on an interval starting
at zero of length at most one. Its survival at $x\ge0$ is at most
$e^{-x}$. Use common quantiles to place each remainder below the
exponential one. For a missing diagonal supply fictitious residuals.
A tour uses none of those cells. Thus an exponential witness gives a
uniform witness on every valid structure. Apply Lemma~\ref{lem:tilt}
with $k=f=0$ to the structure alone. For a forbidden diagonal take
$F_0$ to be that diagonal and $F_1=\varnothing$. The exponential
weight $W$ in the lemma includes the full $F_0$ term. Thus $f=0$
does not discard the cost of excluding loops. Cauchy--Schwarz bounds the uniform
error by $n^{O(1)}e^{-D'r/2}$. This covers the polynomial loss since
$r\ge\log n$.

\subsection{Paths with many entrances and exits}\label{sec:reservoirs}

Fix potentials with $\sum_{i<\floor{n/2}}i\Delta_i\le1$ and $d_n\le1/20$.
By Section~\ref{sec:exponential} the omitted probability is $e^{-\Omega(n)}$.
Fix a root and work with independent successors before conditioning on
the tree. A low rank is at most $\floor{n/4}$, and a middle rank is
above that cutoff and at most $\floor{n/2}$.

\begin{lemma}[Reservoirs]\label{lem:reservoirs}
Let $R_*\to\infty$ and $h_*\ge2000$ be integers with
\[
             10^{-7}\le R_* h_*^2/n\le 2\cdot10^{-6}.
\]
Exclude a fixed set $F$ of at most $R_*h_*/10$ vertices. Allow arbitrary
data internal to $F$ and leave exterior successors and prices fresh.
With error $e^{-\Omega(R_*)}$ there are $\floor{cR_*}$ reservoirs outside
$F$, for an absolute $c>0$. Each has a successor path of $4h_*$ vertices
called its spine, with positions starting at zero. It has $\Omega(n/R_*)$
low entries and $\Omega(h_*)$ middle exits of each parity. Every path
from an entry to an exit follows successors, contains spine positions
$h_*,\ldots,2h_*-1$, and has between $h_*$ and $4h_*$ vertices with
the parity of the exit. Paths in different reservoirs are disjoint.

No price array is used. From exits of either parity in one reservoir
to entries of another there are $\Omega(h_* n/R_*)$ cells, disjoint
over ordered pairs and parities. They are nontight with zero shift
whenever the tree condition holds.
\end{lemma}
\begin{proof}
For this proof write $h=h_*$ and $R=R_*$. Use the transition matrix
$P_{ij}=w_{ij}/D_i$ off the diagonal, zero on it, also at the root for
an auxiliary walk. For $i\le\floor{n/2}$,
$D_i\ge e^{-1}-1/20-1/n\ge1/4$. All $D_i\le1$. For any target
$j\le\floor{n/2}$ different from the source, $P_{ij}\ge1/(3n)$.
Indeed when $i\le\floor{n/2}$ use $na_{\floor{n/2}}\ge e^{-1}$,
and otherwise use $D_i\le n a_i$. In particular a step visits a middle
rank with probability at least $1/20$.

Symmetry of $w$ gives detailed balance for $\pi_i=D_i/\sum_jD_j$.
Then $\max_i\pi_i\le10/n$ and a uniform low start is bounded entrywise
by $20\pi$. This bound persists, so each marginal is at most $200/n$.
For $s\ge2$, $\operatorname{tr}(P^s)\le\operatorname{tr}(P^2)\le100$.
Indeed conjugation by $\operatorname{diag}(\sqrt\pi)$ gives a symmetric
matrix and all eigenvalues have modulus at most one by the maximum
coordinate bound. Pairs with larger rank $j\le\floor{n/2}$ contribute
at most $32\sum_j j a_j^2\le32$ to the second trace, as $ja_j\le1$.
For larger $j$ both denominators are at least $(j-1)a_j$. Each transition
is then at most $4/n$, contributing at most 16 in all.

Make $10R$ tests of $4h$ positions, then $R$ entrance tests of at most
$h$ steps. Start each uniformly among low ranks. Mark all visited vertices,
even in failed tests. Stop on $F$, the root, a previous mark or a repeat.
At most $50Rh$ vertices are excluded, counting $F$ and the root. Until
the first collision the path has the law of the unrestricted walk since
every queried successor is fresh. A return at lag $s$ costs at most
$(200/n)\operatorname{tr}(P^s)$, zero for $s=1$. Hence the collision
probability per test is at most
\[
       4h(200/n)50Rh+8h^2(200/n)100\le200000Rh^2/n\le .4 .
\]
Keep the first $R$ simple spines with at least $10^{-3}h$ middle ranks
in each of three sets: the first $h$ positions and the positions of each
parity in $[2h,3h)$. Each set has at least $h/3$ opportunities for a
transition into a middle rank. In the unrestricted walk the additional
loss is at most $3e^{-h/500}\le3e^{-4}<.1$ by~\eqref{eq:binomial}.
Each test succeeds with conditional probability at least $1/2$. The probability
of too few spines is $e^{-\Omega(R)}$.

Credit a previously uncredited spine when an entrance test first collides
by stepping into its first $h$ positions. Until half the spines have
credit, at least $10^{-3}Rh/2$ middle ranks qualify. Each step reaches
its tail without collision with probability at least $1/2$. From there
the probability of any particular qualifying target is at least $1/(3n)$.
Summing disjoint first hits gives success probability at least
$10^{-3}Rh^2/(12n)$ per test. By~\eqref{eq:binomial}, except with error
$e^{-\Omega(R)}$, at least $\delta R$ spines have credit, for instance
with $\delta=10^{-13}$.

For each spine take the low starts outside all spines reaching its first
$h$ positions within $h$ steps, avoiding $F$, the root and all spines
until that hit. These sets are disjoint. Given the whole successor field
and the initial spine tests, the $R$ entrance starts are independent.
Sets of size below $\delta n/(100R)$ together have probability at most
$\delta/20$ per start. The chance they supply $\delta R/2$ starts is
$e^{-\Omega(R)}$ by~\eqref{eq:binomial}. Each credit uses such a start
in its own set, so $\Omega(R)$ spines have sets above the cutoff.

In each large set retain the more frequent parity of distance to spine
position $2h$. These starts are the entries. Use the middle ranks in
$[2h,3h)$ as exits, classified by the parity of the vertex count through
the exit. This gives both parity counts and the common middle segment.
Unique successors prevent paths in distinct reservoirs from meeting.
Each exit's successor stays on its spine, so a cell to a different
reservoir's entry is nontight. Its shift vanishes since the entry rank
is lower than the exit rank. Multiplying the counts proves the claim.
\end{proof}

\subsection{Correction switches at several prices}\label{sec:corrections}

We will double the girth target from $g$ to $g_1$, truncating the final
doubling. With a large absolute constant $C_1$ put
\[
 p=\min(r,H)^{1/100},\qquad
 g_1=\begin{cases}
   C_1 r H &\text{in the lower construction},\\
   C_1 r H\nu^4/p &\text{in the upper construction}.
 \end{cases}
\]
There are at most $3\nu$ doublings eventually. In the upper range
$H\ge(\log n)^{50000}$, $p/\nu^{100}\to\infty$ and $g_1/r\to\infty$.
In the lower range $H=n^{1/2+o(1)}$. For each doubling prepare one set
of corrections at every power of two $1\le x\le\min(r,H)/\nu^9$.
Use parameters
\begin{equation}\label{eq:batch}
 \begin{aligned}
 R_x&=\ceil{r\nu^8x^2},& h_x&=\floor{10^{-3}H/(x\nu^4)},\\
 N_x&=\ceil{r\nu x^2},& a_x&=C_2 x\nu^4/(nH).
 \end{aligned}
\end{equation}
Here $C_2$ is a large absolute constant. We have $h_x\ge10^{-4}\nu^5$
and $R_x h_x^2/n$ lies in the interval of Lemma~\ref{lem:reservoirs},
also at $x=p$ in the upper range.

\paragraph{One batch with a fixed exclusion.}
The calculation below needs only the reservoir inequalities,
$\log R_x=O(\nu)$, $N_x\nu=o(R_x)$ and $h_x n a_x=\Omega(C_2)$.
It does not use the particular upper cutoff on $x$.
First exclude a fixed $F$ as in that lemma. On $b=\floor{cR_x}$
reservoirs insert an arc for a chord with $X_0\le a_x$, keeping one
witness per arc. Call a directed graph on $b$ vertices satisfactory
if every ordered pair of disjoint $z$-sets has an arc from the first
to the second, where $z=\floor{b/100}$. Distinct ordered pairs of
reservoirs use disjoint cells. Thus the error is at most
\[
           4^b\exp\bigl(-\Omega(z^2 h_x n a_x/R_x)\bigr)
                              \le e^{-\Omega(R_x)},
\]
since $h_x n a_x=\Omega(C_2)$.

After deleting at most $b/4$ vertices in a satisfactory graph, repeatedly
prune any set of at most $z$ vertices with fewer external out-neighbors
or in-neighbors than its size. Classify each deletion by one failing
direction. If one class first reached $z$ vertices, its union would have
size at most $2z$ and fewer than $2z$ neighbors of that direction still
present. This leaves $z$ non-neighbors, a contradiction. Thus fewer than
$2z$ vertices are pruned. In the remaining graph forward and backward
balls double until exceeding $z$. Two such balls meet or have an arc in
the required direction. A shortest path back from an out-neighbor gives
a simple cycle of length $O(\log b)=O(\nu)$.

Keep the cycle, restore all temporary prunings and repeat after deleting
only the cycles kept. This gives $N_x$ cycles since $N_x O(\nu)=o(R_x)$.
In each reservoir follow successors from the incoming entry to the
outgoing exit. Lifting the cycles in this way gives disjoint switches of
length $l$ and excess satisfying
\begin{equation}\label{eq:correctionprice}
          h_x\le l\le C_3\nu h_x,\qquad
          \text{excess}\le C_3\nu a_x
\end{equation}
for an absolute $C_3$.

\subsection{Groups of joining trials}\label{sec:groups}

The joining switches use two colours of arcs to obtain both signs.
We describe how to construct the graph on $M$ owners in each range,
then give a common choice of trials. Put $d=10^7$. The desired graph
has the rectangle property of a satisfactory graph in each colour with
$z=\floor{M/100}$, even if we discard up to $M/100$ owners and keep the
same $z$. The owners will be chains in the lower range and single base
reservoirs with auxiliary paths in the upper range.

\paragraph{Lower range: chains.}
Fix a large absolute $C$ and then a large $B\ge1$ depending on the
desired error and $\epsilon$. Take
\[
 R_* =\ceil{Br},\qquad h_*=\floor{10^{-3}\sqrt{n/R_*}},\qquad
 u=4\ceil{B^{4/5}},\qquad M=\ceil{C\log n}.
\]
Use Lemma~\ref{lem:reservoirs} first, with $F=\varnothing$. On
$b=\floor{cR_*}$ reservoirs allow even links at
$X_0\le a_0=\epsilon t/(4uM)$. As above, the probability of failing
the rectangle test is $e^{-\Omega(R_*)}$ with an absolute constant,
since $h_* n a_0=\Omega(\epsilon r/(\sqrt B uM))$ can be made as large
as necessary by increasing $C_0$ after $B,C$.

A depth-first search in a satisfactory graph gives a path of at least
$b-2\floor{b/100}$ vertices. Push an unseen out-neighbor onto a stack,
pop only when none remains and restart at an unseen vertex if empty.
When $\floor{b/100}$ vertices have been popped, fewer than this many
can remain unseen since no arc goes from popped to unseen. The stack
is the required path. Cut it into
\[
                 G=\floor{b/(3uM)}
\]
groups of $M$ chains of $u$ reservoirs, discarding unused vertices.
Keep one chord per internal link. Increase $C_0$ so the floor loses at
most a factor two. Thus $MG\ge c_4 B^{1/5}r$ with absolute $c_4>0$.

Conditional on these choices use $X_1$ for the links between chains.
For each ordered pair of distinct chains and each colour test chords
from the last quarter of the first chain to the first quarter of the
second at threshold $a_1=\epsilon t/(4M)$. The independent success
probabilities are at least
\[
  1-\exp(-c_5 u^2h_* n a_1/R_*)
        \ge1-\exp(-c_6\epsilon B^{1/10}/M),
\]
with absolute positive constants. Choose $B$ so this exceeds $d/M$
eventually. Retain each success independently with probability $d/M$
divided by its success probability. Keep one witness per retained link.
Given the entries and exits, these decisions use only fresh prices and
independent auxiliary draws.

In each colour the probability of more than $2dM$ edges is at most
$e^{-dM/3}$ by~\eqref{eq:binomial}, and the rectangle error is at most
$4^M e^{-dz^2/M}$. Groups are independent given the chains. Except with
probability $2^G e^{-\Omega(MG)}=e^{-\Omega(B^{1/5}r)}$, at least half
the groups satisfy both tests in both colours. In each such group discard
owners of total incident degree greater than $10^4d$. At most $M/100$
are discarded since the sum of degrees is at most $8dM$. All constants
in these error exponents are absolute.

\paragraph{Upper range: bridges.}
Use the reservoirs at scale $x=p$ of~\eqref{eq:batch}, with a fixed
excluded set as before. Put
\[
               M=\ceil{Cp^2\log n},\qquad G=\floor{r\nu^2/\log n}.
\]
Choose $G$ groups of $M$ base reservoirs. In each colour prescribe $d$
permutations on the bases in a group, omitting loops. Loops cannot join
disjoint sets. For independent uniform permutations the probability that
the rectangle property fails in either colour is at most
$2\cdot4^M\exp(-dz^2/M)<1$.
Indeed the probability of avoiding a specified $z$-set with $z$ images
is at most $(1-z/M)^z$. Fix such layers.

Route each requested arc through a separate bridge reservoir. Require
the requested parity on leaving the base and even parity on leaving the
bridge. Reserve a disjoint pool of $2GM$ bridges for each layer in each
colour. This is possible since $GM=O(r\nu^2p^2)=o(R_p)$ and the number
of layers is fixed. For a single link of the required colour the chance
of finding $X_0\le a_*=\epsilon t/(4M)$ is at least
\[
        1-\exp(-\Omega(h_p n a_*/R_p))
                          \ge c_\epsilon/(p^3\nu^{12}M).
\]
Test available bridges until success and remove only a chosen bridge.
At least $GM$ candidates are available per request. Sources and targets
within a layer are distinct and its pool is private. Even failed tests
therefore use cells disjoint from those of all later requests. The
conditional probability of missing a request is at most
\[
           \exp\left(-\frac{c'_\epsilon r}{p^8\nu^{22}(\log n)^2}\right).
\]
The magnitude of this exponent divided by $\nu^8\log n$ tends to infinity
since $p^8\le r^{.08}$ and $\log n\le r^{.1}$. To lose half the groups
requires at least $\ceil{G/2}$ misses among at most $2dGM$ requests.
Union bound over their indices costs $\exp(O(G\log n))$. The resulting
error is $e^{-\omega(R_p)}$ since
\[
       \frac{G r}{p^8\nu^{22}(\log n)^2R_p}
              \asymp\frac{r}{p^{10}\nu^{28}(\log n)^3}\longrightarrow\infty .
\]
Retain the intact groups. Only $X_0$ has been used in this construction.

\paragraph{One choice of trials for both graphs.}
In a retained group take $T=\ceil{n^5}$ independent subsets of the $M$
owners, including each with probability $1/2$, then omitting discarded
owners. If at least $M/3$ remain, the stack argument in the even graph
gives a path on at least $M/3-2z$ owners. From its last $z$ to its first
$z$ there is a closing edge of either prescribed colour. Keep a simple
cycle of at least $M/4$ owners for each colour, using a fixed order.

In the lower construction enter each chain in its first quarter and
leave in its last quarter. Internal links are even. In the upper
construction use the bridge for each requested edge. At every reservoir
follow successors from the designated entry through the designated exit.
The result is a single cycle of rows. Its vertex count has the parity
of the closing colour, so either sign is available. Its excess is at most
$uMa_0+Ma_1=\epsilon t/2$ for chains and $2Ma_*=\epsilon t/2$ for bridges.

The probability that one subset is too small is $e^{-\Omega(M)}$ by
the binomial exponential moment. Given a first valid subset and its
cycle of either sign, a second omits fewer than $M/16$ of those owners
with probability $e^{-\Omega(M)}$ by~\eqref{eq:binomial}. The sum over
signs and ordered pairs is $O(n^{10})e^{-\Omega(M)}=o(1)$ for large
enough absolute $C$. For any $j\le\log n$ specified owners, at least
$2^{-j-1}T$ subsets avoid them except with probability $e^{-n^4/8}$,
since $T2^{-j}\ge n^4$. Sum over at most $2^M$ choices, with $M=o(n)$.
Thus we can fix qualifying subsets before seeing the labels.

Let $W$ be the union of the trial supports of both signs in the group,
and put $m=|W|$. For chains give each owner its own vertices. Each used
chain contributes at least $uh_*/2$ vertices from its middle half. Each
incoming chord or internal link contributes at most $4h_*$ vertices,
even over all possible exits, since paths follow successors. Therefore
\[
              Mu h_*/8\le m\le4M h_*(u+10^4d).
\]
For bridges each base owns its outgoing bridges as well. A used base
contributes at least $h_p$ vertices and owns at most $O(dh_p)$ in total.
Thus $m\asymp M h_p\asymp Hp\log n/\nu^4$. For chains require $u\ge10^4d=10^{11}$.
In either case each owner has $O(m/M)$ vertices with an absolute constant. Every ordered
difference of supports within a sign contains at least $M/16$ owners'
contributions from the first trial, an absolute fraction of $m$.

For chains there are $O(Mu)$ chords, for bridges $O(M)$, and at most
as many tight path starts. Tight edges have outdegree at most one.
Only starts can have indegree zero. Summing degrees bounds the total
indegree excess over one by the number of starts. Delete one incoming
edge per excess and except its tail, also excepting all chord tails.
The remaining common successor is injective. The exceptional pairs also
number $O(Mu)$ or $O(M)$ respectively: an exceptional point can be fixed,
follow its successor or use a counted chord. These bounds are $o(m^{.09})$.
For chains $u$ is fixed and $m=n^{1/2+o(1)}$. For bridges use
$p\le H^{.01}$ and $\log n\le H^{1/50000}$. Also $M\ge\log m$ and
$T\ge m^4$. Thus Lemma~\ref{lem:joining} applies with absolute constants
$\kappa_{\rm j},b>0$ whenever the projected permutation is uniform within a type of
girth at least $\kappa_{\rm j}\log m$. We still have to justify this law at use.

\subsection{Why the preparations can be disjoint}\label{sec:disjoint}

An entry search can inspect vertices far outside the paths that it
keeps. We count possible retained paths instead of conditioning on
the search that found them.

\begin{lemma}[Preparation]\label{lem:preparation}
Use the independent successor law of Section~\ref{sec:reservoirs} in
dimension $d$, with its potential restrictions and any fixed root.
Fix an excluded set $F$ and internal data leaving the exterior law
unchanged. Put $H_d=\sqrt{d/\rho}$, with $\rho\to\infty$. Let $v$ be
a log parameter tending to infinity. At each scale $x$ put
\[
 R=\ceil{\rho v^8x^2},\quad h=\floor{10^{-3}H_d/(xv^4)},\quad
 N=\ceil{\rho v x^2},\quad a=C_2 xv^4/(dH_d).
\]
Assume $h\ge2000$, $10^{-7}\le Rh^2/d\le2\cdot10^{-6}$,
$R\to\infty$, $\log R=O(v)$ and $Nv=o(R)$. Use uniform constants
over the requested batches. A correction batch supplies $N$ disjoint
switches of lengths in $[h,C_3vh]$ and excess at most $C_3va$ on the
tree event. We can interleave other batches with fixed-exclusion error
$e^{-\Omega(R)}$ and the same exclusion allowance $Rh/10$.

For each batch let $E$ be the union retained earlier. Require
$|F\cup E|\le Rh/10$. Assume one of these two bounds, with $k_0$
an upper bound on the number of paths or chords, respectively:
\begin{enumerate}
\item $E$ is a union of successor paths and $(1+k_0)\log d=o(R)$.
\item $E$ consists of the paths between retained chords in the
reservoirs. In each used reservoir these paths cross a common spine
segment before any exit and have length at most $4H_d$. Every distinct
chord has a distinct cell and a price at most $q$ in one of $X_0,X_1$.
Require
\[
 (1+k_0)\bigl[\log(2+k_0)+\log(1+4dH_d q)\bigr]=o(R).
\]
\end{enumerate}
Except with probability at most $\sum_{\rm batches}e^{-\Omega(R)}$,
each such history admits the requested next batch outside $F\cup E$.
This statement uses the product law, before tree conditioning. A first
batch with a different fixed-set error adds that error separately.
\end{lemma}
\begin{proof}
For a fixed exclusion apply Lemma~\ref{lem:reservoirs} in dimension $d$.
The graph proof in Section~\ref{sec:corrections} applies since
$hda\ge C_2(10^{-3}-xv^4/H_d)$ and $h\ge2000$.
The pruning gives cycles of length $O(\log R)=O(v)$ and deletes only
$O(Nv)=o(R)$ reservoirs. This proves the asserted supply with
fixed-set error $e^{-\Omega(R)}$.

Under 1 record the number of paths, their starts and their lengths.
Paths here are simple. There are at most $(1+k_0)d^{2k_0}$ descriptions.
Trace each path without querying the successor of its last vertex.

Under 2 label the $k\le k_0$ chords. Record each head, the source and
destination reservoirs among at most $k$ used reservoirs, and the price
array. Designate one incoming chord per reservoir and one outgoing
chord with last exit on its spine. Record the number of vertices from
that entry through this exit. Record the position of each other outgoing
tail on this path. Thus each chord uses one head and one integer at
most $4H_d$, even with unequal numbers of entrances and exits. From
each other incoming head follow successors only to the first hit of
the designated path. Reject walks longer than $4H_d$ or missing it.
All approaches reach the common segment. The retained union covers
the spine from first arrival through last exit. Hence decoding gives
exactly the union, even for repeated heads or tails.

For either description reject malformed paths, intersections with $F$
and oversized unions. On any successful trace all successor queries
were inside $E$. Given their answers, the exterior still has its product
law. Under 2 also test the distinct chord cells in the recorded arrays.
The endpoints are now fixed. Independence bounds this internal price
test by $q^k$. We never test why the search chose these paths. For this
description the joint probability of passing and failing to extend is
at most $q^k e^{-\Omega(R)}$, after summing over the traces. Under 1
omit the price factor. Under 2 the weighted count is at most
\[
    1+\sum_{k=1}^{k_0}(4dH_d q)^k(2k+2)^{O(k)}=\exp(o(R)).
\]
Under 1 the unweighted count is also $\exp(o(R))$. Sum first over
descriptions, then over batches. The estimate holds simultaneously
for all retained histories for the given $F$, not for all external $F$.
\end{proof}

\paragraph{Parameter choices for the seven applications.}
In Table~\ref{tab:gapchoices}, $d$ denotes the fresh dimension and
$\rho$ the probability parameter. Put $H_d=\sqrt{d/\rho}$ and
$X=\min(\rho,H_d)/v^9$. The log parameter $v$ need not equal $\log\rho$.
The first three rows use every dyadic correction scale starting at one
through the indicated upper bound. The price cap $q$ is for counting
earlier chords, not for admitting the next switch. A dash means no cap.
\begin{table}[ht]
\centering\small
\caption{Inputs to the switch constructions. The statement in each row
gives the range of the stage parameter $r$.}\label{tab:gapchoices}
\setlength{\tabcolsep}{4pt}
\begin{tabular}{@{}lllll@{}}
\hline
Use & $(d,\rho,v)$ & Scales & $q$ & Exclusion rule\\
\hline
Terminal \ref{prop:terminalgap} & $n,r,\log r$ & $x\le X$ & $r/(nH)$ & None\\
Large \ref{prop:largegap} & $n,r,\log n$ & $x\le H/v^9$ & -- & None\\
Middle \ref{prop:midgap} & $m,r,\log r$ & $x\le r^{510}$ & $r^{520}/(mH_d)$ & None\\
Short \ref{prop:tinygap} & $n,r,\log r$ & Probes & -- & Identity start\\
Catalogue \ref{lem:catalogue} & $m,r,\log r$ & $x_* $, then terminal & See below & Decoded list\\
Survival \ref{lem:survive} & $m,r,\log r$ & $z\ge r^{100}/\sqrt n$ & -- & After selection\\
Prescribed \ref{lem:prescribed} & $m,r^9,\log(r^9)$ & Probes & -- & Before selection\\
\hline
\end{tabular}
\end{table}

The catalogue needs two separate conclusions. For supply use only the
first dyadic $x_*\ge r^{.05}$, without a price cap. For ranking use
the terminal scales and $q=r/(mH_d)$ outside the same decoded support.
The two conclusions do not require disjoint preparations from each other.
The survival row gives requested prices $z$, not correction scales.
It bounds losses even if the exclusion depends on the chosen walks.
In contrast, Lemma~\ref{lem:probe} starts from a single decoded
description. For both probe rows it uses layers down to the first
$z\le v^{80}/H_d$. Only after the probability estimate do we sum over
descriptions in Lemma~\ref{lem:prescribed}.

\paragraph{Application to the terminal gap.}
Use $d=n$, $\rho=r$, $v=\nu$, $F=\varnothing$ and bound 2 with $q=t$.
Construct the lower joining groups first in the lower range. Prepare
corrections by increasing scale, including the upper joining construction
at $x=p$ in the upper range. Here $R_x$ is polynomial in $r$ and
$N_x\nu/R_x=O(\nu^{-6})$. Count each shared chord once. Chain colours
use distinct exits. Internal and external links use different ordered
pairs, and bridge chords use separate bridges. The price thresholds
are at most $t$: for corrections $a_x/t=C_2x\nu^4/r\le C_2/\nu^5$.

For a new preparation at $x$ the previous chord count $k$ and union
$E$ satisfy
\begin{equation}\label{eq:earlier}
 k\le k_{\max}=O_B(r+r\nu^3x^2),\qquad
 |E|=O_B(rH+rHx/\nu)=o(R_xh_x).
\end{equation}
The lower joining groups contribute $O(GMu)=O_B(r)$ chords with paths
of length at most $4h_*$. Earlier upper groups contribute $O(GM)=
O(r\nu^2p^2)$ with lengths at most $4h_p$ and $p\le x$. At each
dyadic $y\le x$ there are at most $3\nu$ correction batches of
$O(N_y\nu)$ paths of length at most $4h_y$. Sum $y^2$ for the count
and $y$ for the size. The total support is $o(n)$ since $rH/n=1/H$
and $x\le H/\nu^9$. Since $nHt=r$ and $k_{\max}$ is polynomial in $r$,
the log of the weighted count is $O_B((1+k_{\max})\nu)=o(R_x)$.
Lemma~\ref{lem:preparation} gives error $e^{-\omega(r)}$ over
$O(\nu^2)$ batches. In the lower range add the initial joining errors
$e^{-\Omega(Br)}+e^{-\Omega(B^{1/5}r)}$. Condition on the tree and
average over the root at cost at most $5n$ by~\eqref{eq:treecost} and
the potential restriction. The choices can all use fixed orders in
rank coordinates. City labels are still untouched, as is $X_1$ in the
upper construction.

\section{From cheap switches to a tour}\label{sec:promotion}

Fix the preparations of Section~\ref{sec:prepare}. Reveal only the cycle
type of $\lambda$ and place the names uniformly in its slots. A test of
a correction reveals the slots of its support. Acceptance permutes the
outgoing connections of the slots. All decisions use only the current
permutation on slots and revealed positions. Thus the remaining names
are still uniform on unexposed slots after each decision, including a
rejection. Since the supports are disjoint, the next switch of length
$l$ samples a uniform $l$-set of those slots with uniform cyclic order.

\subsection{Raising the minimum length}

Start only if the initial girth is at least $g$. Given the current
minimum requirement $s$, initially $g$, put $s'=\min(2s,g_1)$. Except
for cycles already set aside, all cycles have length at least $s$.
Those of length below $s'$ are the targets. Test the corrections for
this phase by increasing scale. Accept exactly when a switch
\begin{itemize}
\item avoids all cycles set aside and hits at least one target, and
\item leaves every cycle on the touched part of length at least $s'$.
\end{itemize}
Thus every hit target disappears on acceptance and no new target arises.
At phase end set aside the remaining targets and replace $s$ by $s'$.

\paragraph{Two bounds over all choices.}
For a uniform permutation with $q$ cycles, $\E 2^q=n+1$. Indeed, inserting
letter $i$ as a new singleton or after one of the $i-1$ earlier letters
multiplies the mean by $1+1/i$. Every fixed product of prepared corrections
preserves uniformity before the labels are revealed. There are only
$r^{O(1)}$ prepared corrections. We use two unconditional bounds and
never condition a test on their future validity.

First, after every product of at most $r/\nu$ corrections, the number of
cycles is at most $A_0r$, except with probability at most $e^{-2D'r}$.
Indeed the number of such products is $e^{O(r)}$ and each error costs
at most $(n+1)2^{-A_0r}$. Take $A_0$ sufficiently large in terms of $D'$.

Second, after every product of at most $\ceil{3A_0r\nu}$ corrections,
the union of cycles with at least half their names in the entire prepared
support has size below $r\nu^3$, except with probability $e^{-\omega(r)}$.
For a fixed product, condition on its resulting cycle type. A specified
union of size $u$ has probability at most $2^u\alpha^{u/2}$ of having
half its names in the support of density $\alpha=o(1)$. This follows
by specifying positions and sampling without replacement. The expected
number of cycle unions is $n+1$. For $u\ge r\nu^3$ the bound absorbs
this factor and the $\exp(O_{A_0}(r\nu^2))$ possible products.

Abort before a phase if more than $r/\nu$ corrections have been accepted,
if more than $A_0r$ cycles remain or if the cycles set aside contain over
$100r\nu^{15}$ vertices. Until such an abort, at most $A_0r$ targets
start each phase. Thus the second bound covers every intermediate product
in at most $3\nu$ phases. In particular it covers the total size of
cycles with at least half their slots exposed. Call these cycles depleted.

\begin{lemma}[One test]\label{lem:onetest}
Fix the slot permutation on $d$ vertices and the past observations.
Set aside whole cycles of total length $a$. The other cycles shorter
than the goal $t$ are targets of total length $T$. A trial marks $l\ge2$
distinct slots and switches them in uniform cyclic order given their set.
Sample uniformly without replacement from at least $d/2$ slots. Alternatively,
fix one mark on a target and sample the other $l-1$ in this way from a
pool excluding that mark.

Assume $l(t+a)/d=o(1)$ as $d\to\infty$ and either
\begin{enumerate}
\item each cycle outside the set aside has length at least $t/2$, or
\item $T/d=o(1)$.
\end{enumerate}
With probability $1-o(1)$ the switch avoids the set aside and leaves
all touched cycles of length at least $t$. In particular a fixed target
hit gives acceptance with probability at least $1/2$ for large $d$.
Without a fixed mark, let $U$ be any union of targets with at least
half its slots in the pool. For some absolute $c>0$,
\begin{equation}\label{eq:promotehit}
 \Pr(\text{acceptance hitting }U\mid\text{past})\ge c\min(1,l|U|/d).
\end{equation}
Here acceptance requires a target hit and both stated properties.
\end{lemma}

\begin{proof}
The probability of hitting the set aside is $O(la/d)$. A gap follows
the old cycle from a mark to the next mark, possibly itself. Charge each
gap shorter than $t$ between distinct marks. Under condition 2 also
charge each whole target with one mark, except when this is the fixed
mark. When both conditions hold we can use condition 1 alone.

Let $b$ count charged gaps. Each pair of sampled marks has probability
$O(t/d)$ of lying within forward distance $t$. This includes pairs with
the fixed mark, by counting predecessors or successors. Each random
mark lies on a target with probability $O(T/d)$. Therefore
\[
 \E(b/l)=O(lt/d)+\begin{cases}0&\text{under 1},\\
                              O(T/d)&\text{under 2}\end{cases}=o(1).
\]
These estimates still hold with a pool of size $d/2-1$.

Fix the marks avoiding the set aside. Write $P$ for first return to
them and $\sigma$ for their cyclic order. From mark $i$ the new cycle
takes the old gap starting at $\sigma(i)$ and ending at $P\sigma(i)$.
Thus a cycle of $P\sigma$ uses exactly the gaps ending at its vertices.
If their lengths sum to less than $t$, at most one is uncharged.
Under 1 two uncharged gaps already have sum at least $t$. Under 2 only
the whole cycle at the fixed mark can be uncharged among short gaps.
Such a whole cycle cannot occur alone because $P$ fixes its mark but
$\sigma$ moves it. This also holds for any whole cycle under 1.

Consequently $b=0$ rules out failure, even at $l=2$. For $1\le b\le l/4$
a short cycle has $j\le b+1\le l/2$ marks. Specifying it fixes $j$
images of $\sigma$. A closed prescription is impossible. Contracting
the prescribed paths leaves $(l-j-1)!$ cyclic orders out of $(l-1)!$.
Counting cycles with at most one uncharged head gives the bound
\[
 \frac b{l-1}+\sum_{j=2}^{b+1}
     \frac{\bigl[\binom bj+l\binom b{j-1}\bigr](j-1)!}{(l-1)_j}
                =O(b/l).
\]
Indeed $(l-1)_j\ge(l/2)^j$. The summands are bounded by
$(2b/l)^j/j+2(2b/l)^{j-1}$ and $2b/l\le1/2$. For $b>l/4$ use
$1\le4b/l$. Averaging gives loss $o(1)$, also with a fixed hit.

Without a fixed mark the hit probability is at least $1-e^{-l|U|/(2d)}$.
For $l|U|/d\ge1$ subtract the unconditional loss. Otherwise order the
sample randomly before drawing its cyclic order. Sum over positions
and slots in $U$. Each placement costs at most $2/d$ and leaves the
fixed-hit law on the remaining pool. Thus the joint loss is
$o(l|U|/d)$, proving~\eqref{eq:promotehit}.
\end{proof}

Apply Lemma~\ref{lem:onetest} with $d=n$, $t=s'$ and condition 1.
Indeed $s'\le2s$ and all cycles outside the set aside have length at
least $s$. The prepared support has size $o(n)$. Nondepleted targets
have at least half their slots available. Since $l=O(H/\nu^3)$,
$la/n=O(\nu^{12}/H)=o(1)$. The bound on $lg_1/n$ is $O(\nu^{-3})$
in the lower range and $O(\nu/p)$ in the upper range, both $o(1)$.

\paragraph{Number and cost of acceptances.}
At the end of each scale $x$, the total length of nondepleted remaining
targets is at most $W_x=rH\nu^5/x$ except with error $e^{-\omega(r)}$.
Fix the history at scale start and a union of current targets of size at
least $W_x$ in vertices. To remain targets without depletion, all its
members must have that property before every test. By~\eqref{eq:promotehit}
the probability is at most
\[
 \exp\{-c N_x\min(1,h_xW_x/n)\}
       \le\exp\{-\Omega(r\nu x^2\min(1,\nu/x^2))\}
       \le e^{-\Omega(r\nu)}.
\]
Sum over at most $2^{A_0r}$ possible unions. The second unconditional
bound adds at most $r\nu^3$ vertices of depleted cycles.

At scale one put $v=\ceil{r/\nu^{11}}$ and $w=\ceil{4A_0\nu^{11}}$.
If there are at least $2v$ acceptances, at least $v$ targets remain
just before each of the first $v$ of them. At most $r\nu^3/g=o(v)$
are depleted outside the second exceptional event. Whenever possible,
select $\floor{v/2}$ nondepleted targets by a fixed rule before a test.
The conditional probability of hitting at most $w$ of these is at most
\[
    (A_0r+1)^w\exp\left(-\frac{h_1(\floor{v/2}-w)g}{2n}\right)
                      \le e^{-\Omega(\nu^{25})} .
\]
Specify which targets can be hit and avoid all others. Here $h_1$ is
$h_x$ at $x=1$. At least half the first $v$ acceptances must hit at most
$w$ of the selection since each hit target disappears and $vw/2>A_0r$.
Specify $\floor{v/2}$ test indices in the batch. At each require both
availability of the selection and the small hit count. These conditional
bounds multiply without conditioning on acceptance. The union over at
most $2^{N_1}$ choices costs $e^{-\omega(r)}$ since $v\nu^{25}\gg r\nu$.

For $x\ge2$ there are at most $(W_{x/2}+r\nu^3)/g$ acceptances in a
batch. For all phases together the number of acceptances weighted by
their scales is at most
\[
 O\left(\nu v+\nu\sum_{x\ge2}x\,\frac{W_{x/2}+r\nu^3}{g}\right)
         =O\left(\nu v+\frac{r\nu^2}{\nu^{35}}\right),
\]
where the scales are dyadic. Indeed $xW_{x/2}/g=2r/\nu^{35}$ and
$x\le H/\nu^9$. This is less than $r/\nu$ and gives total excess
$o(t)$ on multiplying by $O(\nu^5/(nH))$ from~\eqref{eq:correctionprice}.

The last scale is at least $\min(r,H)/(2\nu^9)$. The length remaining
in each phase is at most $2\max(r,H)\nu^{14}+r\nu^3$. If $H>r$ this
is below $g$, so nothing remains. Otherwise the total set aside is
at most $100r\nu^{15}$ over all phases. The same bounds apply to every
initial sequence of phases. Together with the first unconditional bound
they exclude every abort by induction. There are only $O(\nu^2)$ batches.

\subsection{Exposing the joining groups}\label{sec:exposegroups}

The cycles not set aside now have length at least $g_1$. Call them long.
Expose only the sets of slots occupied by the retained groups $W$, one
group after another. Until any long cycle becomes depleted, the next
group of size $m$ has conditional mean intersection with each long cycle
at least
\[
          \frac{mg_1}{2n}\ge\max(100,2\kappa_{\rm j})\log n .
\]
In the lower range the left side is at least an absolute constant times
$C_1 M u/\sqrt B$ by the chain support bound. In the upper range it is
at least an absolute constant times $C_1\log n$ by the bridge support
bound. Thus $C_1$ can be fixed independently of $B$. Depletion of a
long cycle is already covered by the second unconditional error, since
$g_1>r\nu^3$ in both constructions.

For sampling without replacement the exponential moment of a sum is at
most the one for sampling with replacement. Indeed the mean of products
of distinct positive factors of a given sample size is maximized at equal
factors for fixed sum. Averaging any two factors preserves the terms
using neither or just one in aggregate and increases their product.
On the closed nonnegative simplex a maximizer minimizing the sum of
squares must therefore have equal coordinates. Apply this to factors
$e^{vx}$ for population values $x$. Thus the half-mean bound
in~\eqref{eq:binomial} applies. Summing over at most $n$ cycles gives
conditional probability at most $n^{-10}$ of any intersection below
$\kappa_{\rm j}\log m$ before depletion.

In the lower range nothing was set aside. In the upper range the chance
of meeting any cycle set aside is at most
\[
      O(mr\nu^{15}/n)=O(p(\log n)\nu^{11}/H).
\]
Together with $n^{-10}$ this is at most $m^{-1/2}$ eventually, since
$p\le H^{.01}$, $\log n\le H^{1/50000}$ and $m=O(Hp\log n)$.
Write $m_{\min}$ for the least retained group size. Of at least $G/2$
retained groups, at least $G/4$ have all required intersections and
avoid the cycles set aside, except with additional probability at most
\[
                      2^G m_{\min}^{-\ceil{G/4}/2}.
\]
Indeed specify that many failures before depletion and multiply the
conditional bounds.

Given the slot sets and past disclosures, the bijections within groups
are independent uniform. No conditioning on the two global bounds is
needed. In a qualifying group the first-return permutation is uniform
of the type prescribed by its slot set. It has one cycle per long cycle
and girth at least $\kappa_{\rm j}\log m$. Select the trial family of the sign given
by this type. Lemma~\ref{lem:joining} and independence bound simultaneous
failure by $m_{\min}^{-bG/4}$. Success in one group joins all long cycles
and preserves the others, by first return. Use only one successful switch.
It costs at most $\epsilon t/2$ in addition to the $o(t)$ corrections,
since all their supports are disjoint.

In the upper range both group errors are $e^{-\omega(r)}$. Indeed
$G\log m_{\min}\gg r$: for $r\le\sqrt n$ use $\log m_{\min}=\Omega(\log n)$,
and otherwise use $\nu\ge(\log n)/2$. In the lower range both errors are
$e^{-\Omega(B^{1/5}r)}$ with absolute constants since
$\log m_{\min}\ge(\log n)/3$ eventually and $GM\ge c_4 B^{1/5}r$.

\subsection{Inserting the cycles set aside}\label{sec:insertion}

This step is needed only when $H\le r$, so $\log n\le3\nu$. We have a
permutation $Q$ with one large cycle and $k=O(r/(H\nu^{25}))$ other
cycles, each of length at least $g$ and total length $O(r\nu^{15})$.
Put $j(v)=\lambda^{-1}Q(v)$. At least $n-o(n)$ vertices of the large
cycle still have $j(v)=v$. The array $X_1$ is untouched.

Let $w_i=|d_i-d_{\ceil{n/2}}|$. Except with probability $e^{-\omega(r)}$,
simultaneously for all sets $S$ of $q\ge1$ indices,
\begin{equation}\label{eq:potentialsets}
               \sum_{i\in S}w_i\le C(q\log n+r\nu)/n .
\end{equation}
Indeed the sum is at most $\sum_{i<n}\min(q,i,n-i)\Delta_i$. Each
summand has exponential rate at least $n/2$. Summing the means gives at
most $(4q/n)\sum_{i\le n}1/i$ by splitting at the median. The log moment
at $n/4$ is at most twice that parameter times the sum of means since
$-\log(1-x)\le2x$ on $[0,1/2]$. Exponential Markov and a union over $q$,
not over $S$, give~\eqref{eq:potentialsets}. Applying it to all indices
shows that at least $3n/4$ have $w_i\le C'\nu/n$ for large enough $C'$.

Let $V$ consist of vertices of the initial large cycle with $j(i)=i$
and $w_i\le C'\nu/n$. Then $|V|\ge n/2$. First reveal $X_1$ only on
$V\times V$. Put
\[
      l=1+2\floor{\frac{\log n}{12\log\log n}},\qquad
      b_0=\floor{n/(4l)} .
\]
The odd length $l$ will ensure that an insertion joins two cycles.

\begin{lemma}[Paths through ordered layers]\label{lem:layers}
Fix $l$ disjoint ordered layers of $b_0$ vertices each in $V$. Retain
steps between consecutive layers of $X_1$-cost at most $(\log n)^{10}/n$.
Except with probability $\exp(-\Omega(n/(\log n)^6))$, at least
$c b_0^2$ ordered pairs from first to last layer are connected by paths
taking one vertex per layer, for an absolute $c>0$.
\end{lemma}
\begin{proof}
Write $d=\floor{(b_0/1000)^{1/(l-1)}}$. Then $d=(\log n)^{6+o(1)}$
and $b_0/2000\le d^{l-1}\le b_0/1000$ eventually, since $l/d=o(1)$.
Each row to the next layer has independent Bernoulli targets of total
mean $b_0(1-e^{-(\log n)^{10}/(2n)})\ge(\log n)^8$. Call it defective
if fewer than $d$ occur. This costs at most $e^{-(\log n)^8/8}$ by
\eqref{eq:binomial}. Otherwise choose $d$ distinct available targets
uniformly. For defective rows take dummy uniform distinct targets to
erase later. By symmetry these selections are independent uniform samples
of size $d$, independent of the defect flags.

After $s$ links let $A_i$ be the set of first-layer origins reaching $i$
through the choices kept, initially distinct singletons. Trim the indegree
of every target to $\floor{(1+1/l)d}$ at each step. Then
$|A_i|\le(1+1/l)^s d^s\le e d^s$. Each origin belongs to at most $d^s$
sets by the outdegree bound. Put $T_s=\sum_i|A_i|$, with $T_0=b_0$.

Before trimming or erasing the next choices, let $U$ be the sum over
targets of the sizes of the unions of incoming $A_i$. Conditional on
earlier layers,
\[
                  \E U\ge dT_s-\tfrac12 d^{2s+2}.
\]
For each of $b_0$ origins at most $\binom{d^s}2$ sender pairs can duplicate
it. Each pair has expected overlap $d^2/b_0$. If $N_v$ is the indegree
before erasing, the number of removed arcs is at most
\[
        F=d\,\#\{\text{defective rows}\}
          +\sum_v(N_v-\floor{(1+1/l)d})_+ .
\]
Each $N_v$ has mean $d$ and variance at most $d$ by row independence.
Bounding its mean absolute deviation by its standard deviation gives
\[
             \E F\le b_0(d e^{-(\log n)^8/8}+\sqrt d)=o(b_0d/l).
\]

Changing one row and its flag changes $U$ by at most $2e d^{s+1}$
and $F$ by at most $3d$. For a function of $b_0$ independent rows with
change at most $a$ per row, each one-sided deviation by $x>0$ costs at
most $\exp(-x^2/(2b_0a^2))$. Indeed the successive conditional means
have mean-zero increments of magnitude at most $a$ by averaging over
future rows. Convexity on $[-a,a]$ bounds each conditional exponential
moment at $v$ by $\cosh(va)\le e^{v^2a^2/2}$ by the series. Iterate and
take $v=\pm x/(b_0a^2)$ for the two tails.

Use deviations $b_0d^{s+1}/(25l)$ and $b_0d/(100l)$ respectively.
Except with probability $2e^{-\Omega(b_0/l^2)}$,
\[
 T_{s+1}\ge U-e d^s F\ge dT_s-\tfrac12 d^{2s+2}-b_0d^{s+1}/(10l).
\]
Divide by $b_0d^{s+1}$ and sum for $0\le s<l-1$. Since
$\sum_{i=1}^{l-1} d^i/b_0\le2/1000$, this gives
$T_{l-1}\ge b_0d^{l-1}/2$. All retained paths are genuine. Summing the
errors over the layers proves the lemma.
\end{proof}

\paragraph{Choosing the endpoints.}
For each insertion take the first $lb_0$ unused members of $V$ in the
current large cycle's order, starting from its least label. Partition
them in order into $l$ layers of size $b_0$. They remain available since
$k(l+1)=o(n)$. Conditional on the data before exposing $X_1$, impose
Lemma~\ref{lem:layers} for every possible order after at most $k$
insertions. There are at most $(k+1)n^{(l+1)k}$ histories of the chosen
vertices. Each determines the order without testing any price. This
factor is $\exp(O(k\nu^2))$, leaving error $e^{-\omega(r)}$ because
$r\le n/(\log n)^{100000}$. This use of the lemma reveals no entries
outside $V\times V$.

Process the other cycles in fixed order. On one such cycle $T$ of size
$s$, at least $s/2$ vertices $v$ satisfy
\[
        w_v+w_{j(v)}\le\frac2s\sum_{i\in T}(w_i+w_{j(i)}).
\]
At least $cb_0/2$ first-layer points have at least $cb_0/2$ partners in
the last layer by the pair count. For $x\ge0$ test links at threshold
$a=C''(1+x/s)/b_0$. Seek an $X_1$ link from $v$ to such a first point,
then one from a partner of that point to column $j(v)$. For a given $v$
the miss probability is at most $2e^{-cb_0a/4}$: choose the first point
before testing any return links. Distinct $v$ use disjoint cells. In
fact $j$ fixes $V$, so the columns $j(v)$ are distinct and outside $V$.
Previous insertions have used neither these columns nor the rows of $T$.
Thus even given the large-cycle graph and past insertions the probability
all fail is at most $e^{-s-x}$ for large enough $C''$.

Reveal the eligible endpoint prices for this cycle and use the least
nonnegative parameter $X_T$ giving a successful pair. A minimum exists
by finiteness and the positive pair count. Break ties and select a path
using only the disclosed entries. The conditional tail bound gives
$\E[e^{X_T/2}\mid\text{past}]\le2$ by integrating the tail against
$e^{x/2}/2$. Iterating and applying Markov gives
\[
       \sum_T X_T\le4(k+r\nu)
       \quad\text{except with probability at most }2^k e^{-2(k+r\nu)}.
\]

Let $i_1,\ldots,i_l$ be the chosen path. Multiply the current permutation
on the right by $(v\,i_1\cdots i_l)$. Its old projection is
$(i_1\cdots i_l)$ with $v$ fixed. The product visits $v$, then even
indices in increasing order, then odd indices in increasing order, then
$v$, since $l$ is odd. First return therefore joins exactly the two
cycles. Each selected vertex still had its arrow from $Q$. The chosen
members of $V$ had their arrows from $\lambda$, and the remaining
column was $j(v)$ as required. Mark the selected members of $V$ used.

\begin{proof}[Conclusion of Proposition~\ref{prop:terminalgap}]
Each internal arrow of an insertion has slack at most
$2C'\nu/n+(\log n)^{10}/n$. Each endpoint arrow costs at most
$C'\nu/n+w_v+w_{j(v)}+C''(1+X_T/s)/b_0$. Write $S$ for the union of
the cycles set aside. The sum of added slacks is at most a constant times
\begin{equation}\label{eq:insertcost}
   \frac{k\nu^{11}}n+\frac\nu n\left(k+\frac{\sum_T X_T}{g}\right)
       +\frac1g\sum_{i\in S}(w_i+w_{j(i)}).
\end{equation}
The first two terms are $o(t)$ by $k=O(r/(H\nu^{25}))$ and $g=H\nu^{40}$.
Apply~\eqref{eq:potentialsets} separately to $S$ and $j(S)$ of size
$O(r\nu^{15})$. The last term is $O(t/\nu^{24})$. Removed slacks are
nonnegative. The final excess in either range is therefore at most
$o(t)+\epsilon t/2+o(t)\le\epsilon t$.

Fix $D'$ large enough for the comparison in Section~\ref{sec:prepare}.
Restrict $B$ to values with $u\ge10^{11}$. Choose $C$, the joining constants and $C_1$
uniformly in that range. Then take $B$ large enough for thinning and to bound all
errors $e^{-\Omega(B^{1/5}r)}$ and $e^{-\Omega(Br)}$ by $e^{-(2D'+10)r}$.
Increase $C_0$ for the chain and group sizes and $A_0$ for the cycle
count. The factor $5n$ for tree conditioning of the preparations fits
these bounds. The remaining errors are $e^{-\omega(r)}$ or at most
$e^{-2D'r}$. This gives $e^{-D'r}$ in the comparison experiment for
large $n$, as required.
\end{proof}

\section{The gap at a split}\label{sec:splitgap}

The terminal estimate starts with long cycles. At a split there can
even be a fixed point. The tour budget must now depend on the actual
shortest length $s$. We need a bound on the joint event, not a tail
estimate divided by the probability of the observed length.

\subsection{Large parameters: one preliminary promotion}

\begin{proposition}\label{prop:largegap}
In the setting of Proposition~\ref{prop:terminalgap}, put $\mu=\log n$.
For every fixed $D>0$, uniformly for $\mu^{100000}\le r\le n/\mu^{100000}$
and all sufficiently large $n$,
\[
 \PP\left(Z-A>t+\frac{r\mu^{50}}{ns}\right)\le e^{-Dr},
 \qquad s=\operatorname{girth}(\lambda),\qquad t=\frac r{nH}.
\]
\end{proposition}
\begin{proof}
We use the upper construction of Sections~\ref{sec:prepare}
and~\ref{sec:promotion} with $\mu$ in place of $\nu$, and $\epsilon=1$.
Thus $H=\sqrt{n/r}\ge\mu^{50000}$, $p=\min(r,H)^{1/100}\ge\mu^{500}$,
\[
                 g=H\mu^{40},\qquad g_1=C_1 rH\mu^4/p .
\]
In particular $g/g_1$ and $g_1/n$ tend to zero. First try to promote
every cycle shorter than $g$ directly to length at least $g$. Then use
the doubling phases. There are still at most $3\mu$ phases. At each
phase end set aside the remaining targets. Every acceptance leaves all
touched cycles at least as long as the phase goal. It follows that no
cycle ever has length below the original $s$.

\paragraph{More scales.}
Prepare every dyadic $1\le x\le H/\mu^9$, even when $x>r$. With the
substitution above in~\eqref{eq:batch},
\[
 h_x\ge10^{-4}\mu^5,\qquad 10^{-7}\le R_xh_x^2/n\le2\cdot10^{-6},
 \qquad R_x\le 2n/\mu^{10}.
\]
Use Lemma~\ref{lem:preparation} with $(d,\rho,v)=(n,r,\mu)$, no external
exclusion and bound 1. Here $\log R_x=O(\mu)$ and
$N_x\mu/R_x=O(\mu^{-6})$. Each batch gives $N_x=\ceil{r\mu x^2}$ switches
of lengths between $h_x$ and $C_3\mu h_x$ and excess $O(x\mu^5/(nH))$,
with error $e^{-\Omega(R_x)}$. In particular $\log R_x=O(\mu)$ suffices
for the cycle length in the packing proof.

Prepare the bridges at $x=p$ with $M=\ceil{Cp^2\mu}$ and $G=\floor{r\mu}$.
The magnitude of the miss exponent per request divided by $\mu^9$ is
bounded below by a positive constant times $r/(p^8\mu^{33})$. The same
exponent times $G/R_p$ is at least a positive constant times
$r/(p^{10}\mu^{31})$. Both tend to infinity since $p\le r^{.01}$.
Thus the union over missed requests in Section~\ref{sec:groups} still
leaves at least half the groups intact except with error $e^{-\Omega(R_p)}$,
including exploration. Their sizes $m\asymp Hp/\mu^3$ satisfy
$M=o(m^{.09})$ and $M\ge\log m$. Each trial costs at most $t/2$.

The price test in Section~\ref{sec:disjoint} is no longer needed and its
threshold need not hold. In nondecreasing scale order the earlier union
has size $O(rHx/\mu)$ and consists of at most $k_0=O(r\mu^3x^2)$ tight
paths. Indeed there are $O(\mu)$ batches per dyadic $y\le x$, with
$O(N_y\mu)$ paths of length at most $4h_y$ per batch. The bridges add
$O(GM)$ paths of length at most $4h_p$ if earlier. For the bridge union
one can follow each entrance to its last used exit, since all paths in
one reservoir share the middle segment. Sum the geometric series in
$y^2$ and $y$, respectively. The final support has size $O(n/\mu^{10})$.

Thus $(1+k_0)\log n=O(r\mu^4x^2)=o(R_x)$ and the earlier union
is $o(R_xh_x)$ since $R_xh_x\asymp rHx\mu^4$. Sum over the $O(\mu^2)$
batches and pay $5n$ for tree conditioning. The preparation error
is $e^{-\omega(r)}$. Neither city labels nor $X_1$ enter these choices.

\paragraph{Limits on exposure.}
Except with probability $e^{-\omega(r)}$, the initial cycle count is at
most $r$. After every product of at most $\floor{2r}$ corrections the
cycle count is at most $r\mu^2$ and cycles with half their names or more
in the prepared support have total length at most $r\mu^3$. Indeed for a
uniform permutation with $q$ cycles, successive insertion gives
\[
   \E z^q=\prod_{i=1}^n(1+(z-1)/i),\qquad
   \log\E(\sqrt r)^q\le\sqrt r(1+\mu)=o(r).
\]
Use Markov first at $r$ cycles for the initial permutation alone. For
the second bound use $r\mu^2$ cycles and at most $(n+1)^{\floor{2r}}$
products, since the prepared corrections are disjoint. For the third,
the cycle-union bound of Section~\ref{sec:promotion} gives at most
$(n+1)(2\sqrt\alpha)^{r\mu^3}$ per product for support density
$\alpha=O(\mu^{-10})$. All three bounds are unconditional.

Stop if an observed cycle count exceeds its limit, the accepted count
reaches $\floor{2r}$, or the length set aside exceeds $100r\mu^{19}$.
Before stopping apply Lemma~\ref{lem:onetest} in dimension $n$ to the
fresh support. We have $la/n=O(lr\mu^{19}/n)=o(1)$ and
$lt/n\le lg_1/n=O(\mu/p)=o(1)$. In the preliminary phase $t=g$.
The initial count is at most $r$ and no new target arises, so
$T/n\le rg/n=\mu^{40}/H=o(1)$. This gives condition 2. Each later
phase at most doubles the required length, giving condition 1.

\paragraph{Charging the accepted switches.}
At the end of each completed scale $x\ge\mu^2/2$, the remaining
nondepleted targets have total length at most $W_x=rH\mu^9/x$ except
with probability $e^{-\omega(r)}$. Fix the history at scale start. For
a specified union of length at least $W_x$ to survive without depletion
through all tests, the conditional bound gives probability at most
\[
  \exp\{-cN_x\min(1,h_xW_x/n)\}
       \le\exp\{-\Omega(r\mu\min(x^2,\mu^5))\}
       \le e^{-\Omega(r\mu^5)}.
\]
Indeed $H^2=n/r$ and $H/(x\mu^4)\ge\mu^5$, so uniformly
$h_x W_x/n=(10^{-3}+O(\mu^{-5}))\mu^5/x^2$. Also
$x^2\ge\mu^4/4$. This pays for all $2^{r\mu^2}$ unions and all batches. Depleted targets
add at most $r\mu^3$ outside the global exception. Since the last scale
is at least $H/(2\mu^9)$, each phase sets aside at most
$2r\mu^{18}+r\mu^3$ vertices. With at most $3\mu$ phases the cumulative
length is at most $6r\mu^{19}+3r\mu^4<7r\mu^{19}$ for large $n$.

In the preliminary phase each acceptance removes at least one of the
initial targets. Thus at most $r$ occur. At $x\le\mu^2$ the cost is
$O(r\mu^7/(nH))$, zero for $s\ge g$ and otherwise $O(r\mu^{47}/(ns))$.
At $x>\mu^2$ the preceding scale gives at most $(W_{x/2}+r\mu^3)/s$
acceptances even in an interrupted batch. Since
$x(W_{x/2}+r\mu^3)=O(rH\mu^9)$, these scales cost $O(r\mu^{15}/(ns))$
in total.

In an ordinary phase replace $s$ by $g$ in this last count. Over all
ordinary phases the scales $x>\mu^2$ give at most $O(r/\mu^{29})$
acceptances and cost $O(r\mu^{16}/(ng))=o(t)$. For each smaller scale
put $v=\ceil{r/\mu^{10}}$ and $w=\ceil{4\mu^{12}}$. If there are $2v$
acceptances, at least $v$ targets remain before each of the first $v$.
At most $r\mu^3/g=o(v)$ are depleted. Whenever possible, select
$\floor{v/2}$ nondepleted targets before testing. The conditional
probability of hitting at most $w$ of them is at most
\[
     (r\mu^2+1)^w\exp\left(-\frac{h_x(\floor{v/2}-w)g}{2n}\right)
                            \le e^{-\Omega(\mu^{24})}.
\]
This specifies the allowed hits and avoids the other targets, using
$h_x\ge cH/\mu^6$ and log count $O(\mu^{13})$ for the specifications.
At least half the first $v$ acceptances must give such small hit counts
since $vw/2>r\mu^2$. Specify $\floor{v/2}$ indices and require availability
and the small hit count there, without conditioning on acceptance.
Multiplying the bounds and allowing $2^{N_x}\le\exp(O(r\mu^5))$ index
choices gives error $e^{-\omega(r)}$, also for stopped initial segments.

Thus the smaller ordinary scales give $O(\mu^2 v)$ acceptances and cost
$O(v\mu^9/(nH))=o(t)$. The cumulative count through any test is at most
$r+O(r/\mu^8)<\floor{2r}$ eventually. This excludes the remaining stop
outside the charged exceptions. All corrections together cost at most
$o(t)+O(r\mu^{47}/(ns))$.

\paragraph{Joining and inserting.}
The active cycles now have lengths at least $g_1>r\mu^3$, so depletion
of one is covered by the global bound. In Section~\ref{sec:exposegroups}
the mean intersection before depletion is still at least
$mg_1/(2n)\ge\max(100,2\kappa_{\rm j})\mu$ for large enough $C_1$. Meeting a cycle
set aside costs $O(mr\mu^{19}/n)=O(p\mu^{16}/H)$. Together with the
$n^{-10}$ intersection error this is at most $m^{-1/2}$. Given the slot
sets the independent group bijections have the same uniform law. Thus
the two group errors are $e^{-\omega(r)}$ since $G\log m_{\min}/r\to\infty$.
The joining switch adds at most $t/2$ and leaves $n-o(n)$ unchanged
arrows on the large cycle.

Let $S$ be the remaining vertices and $k$ their cycle count. Then
$|S|\le100r\mu^{19}$ and $k\le |S|/s$. Use the untouched $X_1$ in
Section~\ref{sec:insertion} with $\mu$ in place of $\nu$. The potential
bound~\eqref{eq:potentialsets} uses only the gap law and still holds.
The layer length $l=O(\mu)$ gives $k(l+1)=o(n)$. The log count of
histories is $O(k\mu^2)=O(r\mu^{21})=o(n/\mu^6)$, so the simultaneous
layer error remains $e^{-\omega(r)}$. The two endpoint tests work even
for a singleton. Their parameters sum to at most $4(k+r\mu)$ outside
the same order of error. In~\eqref{eq:insertcost} replace the minimum
length $g$ by $s$ and apply~\eqref{eq:potentialsets} to $S$ and its
image under $j$. The added slacks sum to at most
\[
 O\left(\frac{k\mu^{11}}n+
       \frac\mu n\left(k+\frac{k+r\mu}{s}\right)
       +\frac{|S|\mu+r\mu}{ns}\right)=O\left(\frac{r\mu^{30}}{ns}\right).
\]
Here $k\le |S|/s\le 7r\mu^{19}/s$. The first term is thus
$O(r\mu^{30}/(ns))$ and each other term is $O(r\mu^{20}/(ns))$
since $s\ge1$. The change in excess subtracts the old slacks, which are nonnegative
even on previously changed rows. Thus the total is at most
$t/2+o(t)+O(r\mu^{47}/(ns))\le t+r\mu^{50}/(ns)$. The structural
comparison of Section~\ref{sec:prepare} transfers the joint error
$e^{-\omega(r)}$ without conditioning on $s$.
\end{proof}

\paragraph{Use in a large stage.}
Return to the original $n$ and let $n/2\le m\le n$ be a fresh dimension.
For $R_0\le r\le R$ we have $(\log m)^{100000}\le r\le m/(\log m)^{100000}$
eventually. At $s\le h$ Proposition~\ref{prop:largegap} therefore gives
\begin{equation}\label{eq:largeenergy}
 ns(Z-A)\le ns(r/m)^{3/2}+(n/m)r(\log m)^{50}
           \le rL^{60}
\end{equation}
outside probability $e^{-Dr}$. Here $Z,A$ refer to the fresh dimension.
The first term is $O(rJ^{40})$ since $s\le4\ceil H J^{40}$ with
$H=\sqrt{n/r}$ and $J\le L$.

\subsection{Small parameters: lengths above the initial cutoff}
\label{sec:midgap}

For small stages we need two different precisions. Above $h'$ the
correction count must pay for a whole tree of splits. Below $h'$ we
can allow a larger power of $\log r$, but we must handle a cycle of
length one even when $r$ is only of order $\log n$.

\begin{proposition}\label{prop:midgap}
Let $C_0 L\le r<R_0$, $\nu=\log r$, and let $s$ be the minimizing
assignment's girth on a fresh $m$-square, $n/2\le m\le n$. For every
fixed $D>0$, on increasing $C_0$, uniformly for all large $n$,
\begin{equation}\label{eq:midgap}
        \PP\{h'<s\le h,\ ns(Z-A)>r\nu^{60}\}\le e^{-Dr}.
\end{equation}
Here $h',h$ are the stage cutoffs, with the original $n$.
\end{proposition}
\begin{proof}
Put $H_m=\sqrt{m/r}$ and $g=H_m\nu^{40}$. The lower construction
applies in dimension $m$: use the fixed power $10^{23}+1$ in its upper
endpoint since $r\le(2\log m)^{10^{23}+1}$ eventually. For $s\ge g$
apply Proposition~\ref{prop:terminalgap} with $\epsilon=1$. The cost
$r/(mH_m)$ times $ns$ is $O(r\nu^{40})$ for $s\le h$.

For $h'<s<g$ use the same preliminary phase as in
Proposition~\ref{prop:largegap}, but prepare the lower joining groups
and double after that phase up to $g_1=C_1 r H_m$. In every phase use
all dyadic $x$ through $r^{510}$. Apply Lemma~\ref{lem:preparation} with
$(d,\rho,v)=(m,r,\nu)$, $F=\varnothing$ and bound 2. Uniformly,
$h_x=n^{1/2+o(1)}$, $R_xh_x^2/m=10^{-6}(1+o(1))$,
$\log R_x=O(\nu)$ and $N_x\nu/R_x=O(\nu^{-6})$. At $y\le x$ the
$O(\nu)$ batches use $O(r\nu^3y^2)$ paths of length $O(H_m/(y\nu^4))$.
Summing over dyadic $y$ and adding the lower groups gives
$k_0=O_B(r+r\nu^3x^2)$ and $|E|=O_B(rH_m+rH_m x/\nu)=o(R_xh_x)$.
Total support is $n^{1/2+o(1)}$. Take $q=r^{520}/(mH_m)$ since
$C_2x\nu^4\le r^{520}$ and the lower group thresholds are smaller.
Thus $\log(1+4mH_m q)=O(\nu)$, and the weighted log count is
$O_B((1+k_0)\nu)=o(R_x)$. The extension error summed over
$O(\nu^2)$ batches is $e^{-\omega(r)}$.

Use the following unconditional bounds. The initial cycle count is at
most $A_0 r$ except with probability $e^{-2D'r}$ for large enough $A_0$.
After any product of at most $\floor{2A_0r}$ corrections the cycle count
is at most $r\nu^2$ except with probability $e^{-\omega(r)}$. Indeed
$\E 2^q=m+1$ for the cycle count $q$ of each fixed product applied to
the uniform permutation, and there are $e^{O_{A_0}(r\nu)}$ products.
No cycle of length at least $h'$ after such a product has half its names
in the prepared support, with the same order of error. Use the sampling
bound $2^u\alpha^{u/2}$ at length $u\ge h'=n^{1/2+o(1)}$ and support
density $\alpha=n^{-1/2+o(1)}$, summing over cycles and products.
Stop at the count limits or on observing depletion or an unpromoted
target at phase end. The probability estimates below concern tests
before stopping, not a law conditioned on avoiding the stops.

Use Lemma~\ref{lem:onetest} with $d=m$, $a=0$ and
$lt/m\le lg_1/m=O(\nu^{-3})$. The preliminary goal $t=g$ gives
$T/m\le A_0rg/m=o(1)$, condition 2. Each doubling phase satisfies
condition 1. Before a stop every target is nondepleted.

For each completed scale $x\ge\nu^2/2$ the remaining target mass is at
most $W_x=rH_m\nu^9/x$ outside the charged errors and an additional
error $e^{-\omega(r)}$. The survival exponent for a specified union is
at least $cr\nu x^2\min(1,\nu^5/x^2)=\Omega(r\nu^5)$, enough for all
$2^{r\nu^2}$ choices. The last scale is at least $r^{510}/2$. Hence
\[
 W_x\le 2H_m\nu^9/r^{509}\le
 \frac{\sqrt n}{r^{500}}\frac{2\nu^9}{r^{9.5}}<h'.
\]
Indeed the last factor tends to zero and $\sqrt n/r^{500}$ diverges
uniformly in this range, so taking its floor preserves the inequality.
Every remaining target would have length at least $s>h'$, so no target
remains.

There are at most $A_0 r$ preliminary acceptances. For $x\le\nu^2$
their total cost is $O(r\nu^7/(mH_m))$. For $x>\nu^2$ use at most
$W_{x/2}/s$ acceptances per batch. Summing the price bound
\eqref{eq:correctionprice} costs $O(r\nu^{15}/(ms))$. In each doubling
phase at $x\le\nu^2$ use $v=\ceil{r/\nu^{10}}$, $w=\ceil{4\nu^{12}}$.
The small hit test of Proposition~\ref{prop:largegap} now costs at most
\[
    (r\nu^2+1)^w\exp\left(-\frac{h_x(\floor{v/2}-w)g}{2m}\right)
                       \le e^{-\Omega(\nu^{24})}.
\]
Indeed $h_x\ge cH_m/\nu^6$. Among the first $v$ of $2v$ acceptances at
least half must give such hits since $vw/2>r\nu^2$. Requiring availability
and small hits at specified indices pays for $2^{O(r\nu^5)}$ index sets
and leaves error $e^{-\omega(r)}$. These scales thus give $O(\nu^2v)$
acceptances at cost $O(v\nu^9/(mH_m))$. For larger scales use $W_{x/2}/g$
per batch, giving $O(r/\nu^{29})$ acceptances at cost $O(r\nu^{16}/(mg))$.
These counts apply to stopped initial segments and exclude reaching
$\floor{2A_0r}$ acceptances. The lower joining argument of
Section~\ref{sec:exposegroups} applies since no long cycle is depleted.
Its cost is at most $r/(2mH_m)$. Multiplying the total cost by $ns$ and
using $s<g$ and $n/m\le2$ gives $O(r\nu^{47})$. Choose the error constants
and transfer to the uniform law as in Proposition~\ref{prop:terminalgap}.
\end{proof}

\subsection{Small parameters: arbitrarily short cycles}\label{sec:tinygap}

\begin{proposition}\label{prop:tinygap}
Let $n$ denote the fresh dimension. Allow a full uniform square or one
with forbidden diagonal. Fix $D>0$ and $a>1$. For sufficiently large
$C_0$ and all sufficiently large $n$, uniformly for
$C_0\log n\le r\le(2\log n)^a$, put $H=\sqrt{n/r}$ and $\nu=\log r$.
For the actual minimizing girth $s$,
\begin{equation}\label{eq:tinygap}
   \PP\left(Z-A>\frac r{nH}+\frac{r\nu^{200}}{ns}\right)\le e^{-Dr}.
\end{equation}
\end{proposition}

We first prove a bound that also works when the starting assignment
differs from the optimum. We promote directly to $g_1=C_1 rH$.
At a small target we cannot afford
to wait for one of a short list of disjoint switches to hit it. Instead
sample a name on the target and find a switch through that name. We
allow the candidate switches to overlap but require their used parts
to avoid all earlier disclosures.

\begin{lemma}[Probes from a uniform start]\label{lem:probe}
Use the dimension and parameter range of Proposition~\ref{prop:tinygap}.
For the full exponential experiment fix one rule for decoding a rank
permutation $\sigma$ before seeing the data. Define the rule also on
independent successors before tree conditioning, with the same restrictions
and the option to fail. Write $F$ for its support on success.
On success require $|F|=o(rH)$ uniformly. Given potentials and root,
the rule reads only successors in $F$, no prices or city labels.
We allow the identity with $F=\varnothing$. Write $M$ for the optimal
assignment and $Q=\lambda\sigma$ for the starting permutation. Thus
row $v$ starts with column $M(\sigma(v))$. Given the structure, $Q$
is uniform. Pick an integer $s$ from its cycle type alone, with
$1\le s\le\operatorname{girth}(Q)$ and $s<H\nu^{40}$.

For each fixed $D'>0$ and sufficiently large $C_0$, except for a joint
error of at most $e^{-D'r}$, successful decoding permits a tour from
$Q$ with total new slack at most
\begin{equation}\label{eq:probeincrement}
        O\left(\frac{r\nu^{80}}{nH}+\frac{r\nu^4}{ns}\right).
\end{equation}
Only the final changes from $Q$ are charged. This is a bound for one
description, not a conditional probability given successful decoding.
\end{lemma}
\begin{proof}
Any transcript that decodes successfully leaves the exterior successors
independent before tree conditioning. No choice has used the prices.
Build the joining groups and each walk family outside $F$. Bound each
failure separately given the transcript. The union bound does not
condition one preparation on the outcome of another. For lower joining
the allowed exclusion has size $\Theta_B(rH)$, larger than $|F|$.

Use the comparison of Section~\ref{sec:prepare}, now taking the minimum
of four independent rate-$1/4$ exponentials on each cell. The first two
arrays supply the lower joining groups with $\epsilon=1$. Halving the
rates only halves the exponents in the link tests, absorbed by the
choices of $B,C_0$. The third supplies walks and the fourth supplies
links for the last targets. We measure walk and link prices in units
of $1/n$ until converting them to excess. Use the same good potentials
as before and also require
\begin{equation}\label{eq:middlespread}
                d_{\ceil{n/2}}-d_{\floor{n/4}}=O(1/n).
\end{equation}
Each intervening gap has rate $\Omega(n^2)$. At a sufficiently small
absolute multiple of $n^2$ the moment of the exponential of their sum
is at most $2^n$, giving error $e^{-\Omega(n)}$ by Markov. The upper
endpoint includes the median gap when $n$ is odd.

\paragraph{Walks at several prices.}
Fix $0<z_{\max}\le5\cdot10^{-7}$ sufficiently small. Use $z=z_{\max}2^{-j}$
for $j\ge0$ through the first value at most $\nu^{80}/H$, so
$z\ge\nu^{80}/(2H)$. Put $F_z=\log(nz^2)$. At each $z$ take layers
\[
 w=z,z/2,\ldots,w_0,\qquad z/(2F_z)<w_0\le z/F_z,\qquad
 R_w=\ceil{nw^2},\quad h_w=\floor{10^{-3}/w}.
\]
The long part of each walk will use the cheapest layer $w_0$. This
keeps its cost of order $z$ even with order $F_z$ links.

Use the exploration of Lemma~\ref{lem:reservoirs} outside $F$. Indeed
$z/\log(nz^2)$ increases over this range and the log at its lower
endpoint is $\Theta(\nu)$. Thus $R_wh_w=\Omega(nw)=
\Omega(rH\nu^{79})$, giving $|F|\le R_wh_w/10$ in every layer.
Require also $10^{-3}h_w$ middle ranks among spine positions $[h_w,2h_w)$,
called the central interval. Here $h_w$ need not tend to infinity, but
$h_w\ge2000$. The extra count makes the total count loss at most
$4e^{-h_w/500}\le4e^{-4}<.074$. Moreover
\[
 (10^{-3}-w)^2\le R_wh_w^2/n\le10^{-6}(1+1/(nw^2)).
\]
The minimum $R_w$ is $\Omega(r\nu^{158})$: use
$nw^2\ge nz^2/(4F_z^2)$, monotonicity of $y/\log^2 y$ for $y>e^2$
and $nz^2\asymp r\nu^{160}$ at the smallest $z$. Thus the collision
loss is at most $.4$ and a spine test still succeeds with probability
at least $1/2$. The entrance argument gives $k_w=\floor{cR_w}$
reservoirs with error $e^{-\Omega(R_w)}$. Keep full spines with at
least $h_w$ positions after every exit. They and their entry approaches
are disjoint across reservoirs in the same layer. We impose no such
condition between layers.

Test links in the bottom layer and in both directions between consecutive
layers. From layer $w$ to layer $w'$ use the third array at scaled price
$C\max(w,w')$, omitting bottom self-links. Each reservoir pair has at
least $c'h_wn/R_{w'}$ exit-to-entry cells. Their shifts vanish since
the source is middle and the target low. A tight cell can also pass by
its dummy price. Tests on different ordered pairs within this relation
use disjoint cells. With large enough absolute $C$ the success probability
is at least
\[
  1-\exp\{-c''C h_w\max(w,w')/R_{w'}\}
                \ge 10^8/\min(k_w,k_{w'}),
\]
since $h_w w$ is bounded below and the layer size ratios are bounded.
Thin to the right side independently within this relation as in
Section~\ref{sec:groups}, retaining one witness per link. No independence
between relations is used.

Except with error $e^{-\Omega(\min(k_w,k_{w'}))}$ there are
$O(k_w+k_{w'})$ links, and every ordered rectangle of sides
$\floor{k_w/100},\floor{k_{w'}/100}$ contains a link, requiring disjoint
sides within the bottom. Use~\eqref{eq:binomial} at twice the mean and
the rectangle error bound
\[
  2^{k_w+k_{w'}}\exp\left(-\frac{10^8\floor{k_w/100}\floor{k_{w'}/100}}
                                    {\min(k_w,k_{w'})}\right).
\]
The full spines and approaches used by retained incident links have
total size $O(k_wh_w)$ in each layer. Summing over $O((\log n)^2)$
choices costs $e^{-\omega(r)}$, including the tree conditioning factor
$5n$ after averaging over the root. These constructions and the joining
groups can share successors since each failure bound holds before any
conditioning on the other's success.

\paragraph{Avoiding earlier disclosures.}
Delete arbitrarily up to $k_w/10$ reservoirs in each layer. Pruning the
bottom graph as in Section~\ref{sec:corrections} leaves at least
$.8 k_{w_0}$ vertices of directed diameter $O(\log k_{w_0})=O(F_z)$.
At each higher layer retain the remaining reservoirs with a link in
each direction to the retained layer below, not necessarily to the same
reservoir. At most $2\floor{k_w/100}$ additional reservoirs fail by the
rectangle tests. At least $.8 k_w$ remain per layer.

Any central point in the retained top layer can reach any other.
Follow successors to an exit and descend along a link, entering before
the next central interval. Traverse the bottom graph to the start of a
route back up and stop at the destination. This also gives a positive
closed walk through each such point. Each walk uses $O(F_z)$ links and
as many successor segments, at most $C' F_z^2/z$ vertices since
$h_w=O(F_z/z)$, and scaled cost
\[
                    O(F_z w_0)+O\left(\sum_w w\right)=O(z).
\]
Truncate a closed walk at its first positive return and erase interior
repetitions. No individual arrow is a loop, so the simple cycle has
length at least two. Erasing a repeated segment keeps a subset of the
arrows and does not increase the number of links. Taking the middle
ranks in the retained top central intervals gives at least $c_9 nz$
distinct points with such cycles, since $k_z h_z=\Omega(nz)$.

To exclude a vertex set, delete each reservoir whose retained approaches
or spine through its last possible exit meet that set. A set covered by
$p_{\rm paths}$ successor paths of total length $V$ deletes at most
\begin{equation}\label{eq:walkdelete}
                           p_{\rm paths}+V/h_w
\end{equation}
reservoirs per layer. After a hit the next $h_w$ successor positions
stay within the same reservoir, including its unused trailing spine.
Thus another reservoir cannot be hit sooner unless the path ends.

\paragraph{What a probe reveals.}
Fix the walks and joining groups before labelling. Protect every name
in a retained joining group. These names have a cover by $O_B(r)$
successor paths of total length $O_B(rH)$, following each used entrance
to its furthest used exit. The names in $F$ are known but their slots
are not. They belong to no preparation. A probe revealing one proposes
nothing. Now reveal the type of $Q$. Except with
probability $e^{-2D'r}$ there are at most $A_0r$ cycles by the moment
at 2. Assume $s<H\nu^{40}$. Call every initial cycle shorter than $g_1$
a target. Accept a test only when it hits a remaining target and makes
every cycle on the touched part at least $g_1$ long. The remaining
targets are therefore untouched initial cycles. There are at most $A_0r$
acceptances.

If $s\le r\nu^{10}$, reserve $d=\max(1,\floor{s/8})$ consecutive slots
on each target and reveal their names. Otherwise use no reserves. Discard
from joining every group touched by these revelations but keep protecting
its names. There are $O(r^2\nu^{10})$ reserve revelations, each with
conditional probability $O_B(1/H)$ of a protected name. Specifying the
draws that hit bounds the probability of losing at least $G/8$ groups by
\[
           \bigl(O_B(r^2\nu^{10}/H)\bigr)^{\ceil{G/8}}
                         \le e^{-\Omega(G\log n)}.
\]
Here $G$ is the original number of groups before discards.

For $s$ large enough to require probes, designate $\floor{s/16}$ more
slots on each target, at cyclic distances at least four. Take every
fourth position in the remaining interval, leaving room at the ends.
Probe only a previously unexposed slot. Reveal its name if unprotected,
and otherwise only the fact that it is protected. At scale $z$ delete
reservoirs to exclude all protected names and previously exposed names.
Before probing, fix one simple cycle through each eligible central point
of the current family. If the probe reveals such a point, propose its
cycle and disclose the slots of its other names. Test the acceptance
condition above. Every changed row still carries its original arrow.

The conditional law is uniform over all placements consistent with these
disclosures. Indeed the next choice uses the current slot permutation,
the prepared data and the past answers. For a protected hit the answer
restricts membership but does not specify a name. Permuting the unexposed
slots preserves all answers. Every unexposed unprotected name is in those
slots, and the anonymous protected names are interchangeable. Hence the
proposal probability at an available probe is at least $c_9 z$ while the
deletion bounds hold. Given the designated point, the other positions of
its cycle are a uniform sample without replacement from the remaining
unexposed slots. Given their set the cyclic order is uniform by rotation.

\paragraph{Acceptance, including bounded lengths.}
The same test will also use a designated reserve vertex on an untouched
target, with all other names unprotected and unexposed. In either case
the length $l$ satisfies
\[
               2\le l\le C'F_z^2/z+2=O(H/\nu^{78})
\]
since $F_z^2/z$ decreases for $F_z>4$. While at least half the slots
remain unexposed, use the fixed-hit case of Lemma~\ref{lem:onetest}.
Here $d=n$, $a=0$, $t=g_1$, $lg_1/n=o(1)$ and
$T/n\le A_0rg_1/n=o(1)$. Condition 2 gives acceptance probability
at least $1/2$ given a proposal, even at length two.

\paragraph{Limits on exposures.}
Use nondecreasing $z$. Cap the combined count of proposals and direct
attempts below at $\ceil{A_1r}$ for a large fixed $A_1$. Stop on any
observed failure of the required deletion or sampling bounds. The total
number of slots queried is $O(rH\nu^{40})=o(n)$: there are at most
$A_0r$ targets with $O(s)$ reserves and probes each, and every walk has
length $O(H/\nu^{78})$. These deterministic bounds justify using at least
$n/2$ unexposed slots up to the cap.

Through a test at $z$ the previous walks use $O(A_1 r F_z)$ successor
segments of total length $O(A_1rH/\nu^{78})$, counting singletons as
needed. With the protected names these delete $o(k_w)$ reservoirs in
each layer by~\eqref{eq:walkdelete}. Indeed
\[
       rF_z=o(nw^2),\qquad rHw=o(nw^2),
\]
since $w\ge z/(2F_z)$, $zH\ge\nu^{80}/2$ and $F_z=\nu+2\log(zH)$.
The ratios are at most $4F_z^3/(zH)^2$ and $2F_z/(zH)$ respectively.

Count reserves and probes separately. Each layer retains $O(k_wh_w)$
names. The conditional probability that a reserve draw hits this set
is $O(k_wh_w/n)$. The same bound holds for a probe that hits an
unprotected name there. A protected hit needs no new deletion. Since
$h_w=O(H/\nu^{79})$, the sequential binomial mean bound is
\[
                   O(rH\nu^{40} k_wh_w/n)=o(k_w).
\]
The chance of deleting more than $k_w/20$ additional reservoirs is
$e^{-\Omega(k_w)}$. Sum over all layers.

Incidental samples of
slots in walks other than the designated hits use $O(A_1rH/\nu^{78})$
draws. Each costs $O(rH\nu^{40}/n)$ to hit a designated probe position.
The mean bound is $O(r/\nu^{38})$. Losing more than $r$ probe positions
this way costs $e^{-\omega(r)}$ by~\eqref{eq:binomial}. These estimates
hold through the first violation by filling unused draws with failures
for upper comparisons, not by conditioning on the absence of violations.

\paragraph{Halving the number of targets.}
Start $q$ at the least power of two at least $A_0r$ and halve down to
one. In each phase at most $q$ targets remain. Skip the phase if there
are at most $q/2$. Stop probing if $z'=r\nu^3/(qs)>z_{\max}$. Otherwise
use the smallest prepared $z\ge z'$. This allows the bottom value when
$z'$ is smaller. These scales are nondecreasing. A probe phase requires
$s\ge\nu^3/(2A_0z_{\max})$. Allocate $\floor{s/\nu^2}$ probe positions
per original target for each such phase. They fit disjointly since there
are $O(\nu)$ phases.

While more than $q/2$ targets remain, take an unused available probe
on one of them. Up to $N=\floor{qs/(10\nu^2)}$ probes are available if
needed. Put $u=qs/\nu^2\ge r\nu/z_{\max}$. After $i<N$ probes, the
remaining targets have at least
$(q/2)\floor{s/\nu^2}-r-i\ge u/2-q/2-r-i>0$ available positions
for large $n$, since $q\le2A_0r$. Each probe succeeds with conditional
probability at least $c_9z/2$. The floor gives
$Nz\ge r\nu/10-z\ge r\nu/11$ eventually. Thus failing to halve in $N$
probes before any other stop costs $e^{-\Omega(r\nu)}$. For this lower
comparison fill any unused times with successes. At most $q$ accepted
switches per phase cost, in original units, a total of
\begin{equation}\label{eq:probecost}
 \frac{O(1)}n\sum_q q\left(\frac{\nu^{80}}H+\frac{r\nu^3}{qs}\right)
       =O\left(\frac{r\nu^{80}}{nH}+\frac{r\nu^4}{ns}\right).
\end{equation}

\paragraph{Direct tests for the remaining targets.}
If any remain, their number $k$ is at most $r\nu^3/(s z_{\max})$, so
$s\le r\nu^{10}$ eventually and the reserves exist. For each reserved
vertex $v$ put $f_v=n|d_v-d_{\ceil{n/2}}|$. Except with probability
$e^{-2D'r}$, on the initial cycle count bound, every union $U$ of initial
target reserves satisfies
\begin{equation}\label{eq:reserve}
            \sum_{v\in U}(f_v+f_{\sigma(v)})\le C_4(r+|U|).
\end{equation}
Charge this in the full comparison law before conditioning on any
preparation. Use the identity on malformed descriptions for this estimate.
Given the structure and type, $l$ specified reserve slots sample $l$ ranks
uniformly without replacement. Applying the fixed permutation $\sigma$
gives another uniform sample. Both marginal laws are independent of the
sorted gaps. We do not assume independence between the samples. For
given ranks the coefficient of $\Delta_j$ is $na_j$, where $a_j$ counts
the routes to the median crossing $j$. With the indicated median,
$a_j\le\min(j,n-j)$. Thus at $\theta=1/16$ the log moment is at most
\[
  2\theta\sum_{j<n}\frac{na_j}{j(n-j)}
      \le4\theta\sum_{i\text{ sampled}}
                \left(1+\log\frac n{\min(i,n+1-i)}\right).
\]
Use $-\log(1-x)\le2x$ for $x\le1/2$ and sum the harmonic series on
each route. Exponentiating gives a product of sampled weights with
bounded population mean since $4\theta<1$. The averaging argument of
Section~\ref{sec:exposegroups} bounds its expectation by $C^l$.
Apply exponential Markov to each sample with threshold $C_4(r+l)/2$.
Sum over both tails and at most $2^{A_0r}$ unions. This gives
\eqref{eq:reserve} for large enough $C_4$.

Process the remaining targets in order, skipping those already promoted.
In a target's reserve at least $d/2$ vertices have $f_v+f_{\sigma(v)}$
at most twice the reserve average. Cycle through these as designated vertices $v$.
At $z=z_{\max}$ take the current set of at least $c_9nz_{\max}$ central
middle points. Seek one link from $v$ to a central point's original
column and one from a central point to $M(\sigma(v))$. The two points
need not coincide. The second link returns the current column even
when the entire target lies in $F$.

Use the fourth array. Realize its scaled prices as first arrivals of
independent processes of rate $1/(4n)$, including on tight cells.
Equivalently, for each cell and successive intervals of fixed length
$C_5$ use independent indicators of probability $1-e^{-C_5/(4n)}$.
Draw a truncated exponential within the first successful interval.
Multiplication of survivals gives the required law. On the $j$th use of
$v$ inspect only the indicators in interval $j$. A hit certifies scaled
price at most $j C_5$ even if an earlier interval also had a hit.
The central points exclude $F$ and all reserves, hence also their
images under $\sigma$. The outgoing and incoming cells cannot coincide.
Distinct reserved vertices use disjoint cells by injectivity of $\sigma$.
The fresh conditional miss probability in either
direction is at most $e^{-c_9 z_{\max} C_5/4}$. Choose $C_5$ large so
both links exist with probability at least $3/4$.

Choose witnesses before learning their slots. Walk through the retained
layers from the outgoing link's head to the incoming link's tail, using
no steps if they coincide. Erase internal repetitions. This gives a
simple cycle through $v$, which was excluded from the layers. Every
other participating row still holds its original column. The scaled
cost is $O(1+f_v+f_{\sigma(v)}+j)$ by~\eqref{eq:middlespread} and
$u_i\ge d_i$. Use $d_v$ at departure and $d_{\sigma(v)}$ on return.
The internal walk costs $O(1)$. Test it by the same slot
rule. Until acceptance $v$ remains on an untouched target, even if used
in a failed proposal. Other revealed names are excluded thereafter.

Each proposed probe cycle, counted once the proposal is made, and each
direct attempt has conditional acceptance probability at least $3/8$.
The probe choice does not inspect the other slots of the proposed cycle.
Fill unused times after termination or another stop with successes for
the lower comparison. At most $A_0 r$ acceptances are possible. Thus
choosing $A_1$ large bounds the probability of reaching the cap unfinished
by $e^{-2D'r}$. Only successful switches are paid for. On a target using
$b$ attempts its final interval index is at most $1+2b/d$. Summing the
reserve averages by~\eqref{eq:reserve} and using $d\ge s/16$ gives direct
cost at most
\[
  \frac{O(1)}n\left(k+\frac{r+kd}d+\frac{A_1r}d\right)
                              =O\left(\frac{r\nu^3}{ns}\right).
\]

\paragraph{Joining the long cycles.}
All cycles now have length at least $g_1$. The number of anonymous
protected hits at probes is at most $rH/\nu^2$ except with probability
$e^{-\omega(r)}$. At each probe the chance of such a hit is $O_B(1/H)$
since there are $O_B(rH)$ protected names. The sequential mean bound
over $O(rH\nu^{40})$ probes is $O_B(r\nu^{40})$.

Every current cycle of length $l$ retains at least $l/2$ unexposed slots
even through group exposure. Cut it only at arrows changed since $Q$.
There are at most $1+O(A_1rH/\nu^{78})$ pieces since this bounds one
plus the total number of positions in accepted switches. Each piece is
consecutive in a cycle of $Q$ and has at most a quarter of its length
plus one probe positions. Nonprobe exposures from tests and reserves
number $o(rH)$. The joining groups expose at most $O_B(rH)$ more. Choose
$C_1$ large enough after $B$ that these counts and the number of pieces
sum to at most $g_1/4$. All earlier estimates here allow any fixed $C_1$.

Reveal the groups of the anonymous protected hits, but not their names.
At least $G/2-G/8$ good groups survived the reserve disclosures. Fewer
than $G/16$ have more than half their names already assigned at probes,
since $Gm_{\min}=\Omega_B(rH)$ and the anonymous count is $o(rH)$.
Here $m_{\min}=M u h_*/8$ is the chain support lower bound. For each
remaining group expose its other slots successively. They form a uniform
sample from the unexposed slots: all membership restrictions concern
slots already exposed. The mean new intersection with each cycle is at
least $m g_1/(4n)$ for a group of size $m$. Increase $C_1$ so this is at
least $\max(100,2\kappa_{\rm j})\log n$ as in Section~\ref{sec:exposegroups}.

The conditional probability of a deficient group is at most $n^{-10}$.
Specifying $\ceil{G/8}$ deficiencies costs at most $2^G n^{-10\ceil{G/8}}$.
At least $G/8$ groups then qualify. Given their slot sets, their internal
labellings are independent uniform: no individual name in any surviving
group was revealed. Apply Lemma~\ref{lem:joining} on the first-return
permutations with signs fixed by their types. Simultaneous failure costs
at most $m_{\min}^{-bG/8}$. A successful switch is disjoint from all
earlier accepted switches, including their designated reserve vertices.

Since $G\log n=\Omega(B^{1/5}r)$ and $\log m_{\min}\ge(\log n)/3$
eventually, the last error exponents have absolute implied constants
for each fixed $B$. Allow an exponent larger than $D'$ to absorb
the tree factor $5n$ and the sum of errors. Choose $B$ large
enough to pay these errors and the initial group losses. Choose $C_1$
and $C_0$ as above, and the cycle and attempt caps for this exponent.
Joining costs at most $r/(2nH)$. Adding the direct cost and
\eqref{eq:probecost} proves~\eqref{eq:probeincrement}.
\end{proof}

\begin{proof}[Proof of Proposition~\ref{prop:tinygap}]
Apply Lemma~\ref{lem:probe} to the identity with slot budget
$\min(s,\ceil{H\nu^{40}}-1)$ for every girth $s$. For $s\ge H\nu^{40}$
use Proposition~\ref{prop:terminalgap} with $\epsilon=1$ instead of its
conclusion. Otherwise the budget equals the actual girth.
Then $Q=\lambda$ and~\eqref{eq:probeincrement} is
$O(r\nu^{120}/(ns))\le r\nu^{200}/(ns)$ eventually. Apply the
comparison in Section~\ref{sec:prepare}: a tour avoids the missing
diagonal and each new slack only decreases. Choose the two error
exponents large enough to absorb the polynomial and square root in
the comparison and the sum over the two cases.
\end{proof}

\section{Counting the main phase}\label{sec:maincount}

\begin{center}\small
\begin{tabular}{ll}
\multicolumn{2}{l}{\textbf{Counting notation}}\\
$p_{\rm mod}$ & number of moderate steps\\
$p_{\rm row}$ & power in a row count\\
$r_*$ & probe parameter for prescribed changes\\
$\kappa_{\rm e}$ & exceptional trace cutoff\\
$b_*$ & number of profile levels under consideration\\
$p_P$ & number of names available for slots\\
\end{tabular}
\end{center}

We prove Lemma~\ref{lem:mainphase}. Return to the stage parameters of
Section~\ref{sec:stage}, in particular $H=\sqrt{n/r}$, $J=\ceil{\log_2 r}$
and $K=\floor{r^{.008}}$. Write $\nu=\log r$, $\xi=10^{-13}$ and
$V=r^{1+\xi}$. Throughout, $H\ge r^{2/21}$ and $h\le H r^{10^{-9}}$
eventually. The dimension of a residual square is denoted by $m$, with
$n/2\le m\le n$. We use three ways to count splits. A choice among
many cycles costs a priority comparison. A failed correction requires
short cycles in many proposed changes. For shortest splits we count
either recently changed rows or cycles that have persisted in order.

\subsection{Fresh tests for the catalogue and ranking}

Here and in the prescribed lists and batches below we impose all three
catalogue bounds. In contrast, the existence arguments in
Sections~\ref{sec:prepare}--\ref{sec:splitgap}, \ref{sec:priceprep},
\ref{sec:paid} and \ref{sec:old} use switches in the unrestricted sense.

\begin{lemma}\label{lem:catalogue}
Fix $D,\eta>0$. On a fresh square, outside an event of probability at
most $e^{-Dr}$, the following statements hold for sufficiently large
$C_0$ and $n$.
\begin{enumerate}
\item For $r<R_0$ the forced-cell filter keeps at most $r^3$ chords.
For either range, for each list of at most $K$ disjoint catalogue
switches, there are $N=\floor{r^{1.10}}$ pairwise disjoint catalogue
switches avoiding that list, each of length at least $H/r^{.051}$.
The choices can use costs alone, without city labels.
\item If the main rule begins ranking, there are at most $e^{\eta r}$
assignments of cost at most the best tour cost of this square.
\end{enumerate}
\end{lemma}
\begin{proof}
Write $t=r/(nH)$. Since $T_r\le2r^{.06}/(nH)$, we have
$n^3 T_r^2\le4r^{1.12}$. Apply Proposition~\ref{prop:eligible} with
parameter $r^2$ for the filter. Each switch certifies eligibility of its
chords by its own cost. In the rest of this proof use the full catalogue,
whether or not the algorithm needs to list it.

\paragraph{Avoiding a specified list.}
We will bound the probability of a bad list without assuming that the
algorithm chose it independently of the wiring. A list with $k$ chords
has $k\le KJ^2$. Record the chords in cyclic order within each switch.
For each record its head, the number of vertices in the following tight
run including the head, and whether the switch ends there. There are at
most $(C nH)^k$ descriptions, with the empty list counted once. Follow
successors for the given lengths. This determines the tails and the
switches, or rejects malformed data. It discloses only internal successor
arrows of the support $F$, where
\[
              |F|\le 2KH/r^{.045}=o(rH/\nu^5).
\]
All records can use optimal column ranks before any original labels
are given. For a valid description require $k$ distinct nontight cells.

In the full exponential experiment first fix the good potentials and
root, before tree conditioning. After decoding, exterior successors and
all residual prices retain their product laws. Write $H_m=\sqrt{m/r}$.
At the first dyadic $x\ge r^{.05}$ apply Lemma~\ref{lem:preparation}
with $(d,\rho,v)=(m,r,\nu)$, one batch and $k_0=0$. Use bound 2
with the empty history, so no price test is necessary. Indeed
$x\le\min(r,H_m)/\nu^9$, $|F|\le R_xh_x/10$ and $H_m\ge H/\sqrt2$.
The batch has at least $r\nu x^2\ge N$ switches with error
$e^{-\Omega(R_x)}$. Their lengths lie between $h_x$ and $C_3\nu h_x$,
hence between $H/r^{.051}$ and $H/r^{.045}$ eventually. They have
$O(\nu)\le J^2$ chords each and cost $O(x\nu^5/(mH_m))\le T_r$.
The coupling below preserves these upper bounds. Once existence holds,
choose a batch by a fixed order using the actual costs.

For ranking fix the decoded product $\tau$. We need only the event
that $\lambda\tau$ has girth greater than $h$, since successful
corrections leave no short cycles. This includes $\tau$ empty. Use
the proof of Proposition~\ref{prop:terminalgap} in dimension $m$ with
cost constant $\epsilon/8$, for any fixed $\epsilon>0$. The required
girth $H_m\nu^{40}$ is at most $h$. Below $R_0$ use the lower construction
with the enlarged fixed power of Section~\ref{sec:midgap}. Otherwise
use the upper construction. The upper endpoint $m/(\log m)^{100000}$
exceeds $R$ eventually.

Add $F$ to the excluded set at every preparation. Its size is $o(R_xh_x)$
at every scale and $o(rH)$ even for the first lower joining preparation.
Use bound 2 of Lemma~\ref{lem:preparation} with $q=r/(mH_m)$.
The decoded $F$ is external to the preparation. Thus it adds no
chords to $k_0$. The log price factor is $\log(1+4r)$ and the
counts in~\eqref{eq:earlier} still apply. Tree conditioning and root averaging for a
fixed description cost at most $5m$ on the good potentials. Given the
structural data in rank coordinates, $\lambda\tau$ is uniform before
any test on cities. The promotion and joining proofs thus bound failure
jointly with its required girth. They never test the actual choices that
led to $\tau$.

For upper-range insertion also exclude $F$ from the set of unchanged
large-cycle vertices. This removes $o(m)$ vertices. For a remaining
cycle use the actual current holder $j(v)$ in Section~\ref{sec:insertion}.
The potential sum applies to its image since $j$ is a bijection. Each
new link has at least one endpoint among the unchanged vertices outside
$F$. Thus even if $v$ lies in $F$, the link is not a prescribed chord.
The second array on these cells is still fresh. This proves the bound
on added slacks without using the prices of the prescribed chords.

\paragraph{Paying for the description.}
For one description let $p_F$ denote the reference probability of
successful decoding and failure of the required exterior construction,
including the girth restriction for the tour test. The preceding bounds
make $p_F\le e^{-D'r}$ for arbitrarily large fixed $D'$ on increasing
$C_0$. This includes failures of the potential and preparation estimates.
To pass to uniforms keep the $k$ prescribed cells in Lemma~\ref{lem:tilt}.
Couple the other residuals by quantiles as in Section~\ref{sec:prepare}.
Given the structure, the selected reference slacks have independent
densities bounded by one. The exterior failure test uses none of them.
Every selected slack must be at most $T_r$ for a valid uniform list.
Integrate those slacks first, then use Cauchy--Schwarz on the structure,
wiring and exterior draws. The bound for this description is
\begin{equation}\label{eq:selectedprice}
          (eT_r)^k (\E_{\mathrm e}W^2)^{1/2}\sqrt{p_F} .
\end{equation}
The factor $T_r^k$ is outside the square root. Since $nHT_r\le2r^{.06}$,
the sum over all descriptions apart from the polynomial moment factor
costs $\exp(O((1+KJ^2)\log r))=e^{o(r)}$. This is why a union over
lists is affordable even at $r$ of order $\log n$.

Charge an admissible prescribed product its actual uniform price
$KT_r=o(t)$, not an exponential upper bound on that price. The new
slacks cost at most $(\epsilon/8)(r/m)^{3/2}$ and removed slacks are
nonnegative. Since $(r/m)^{3/2}\le2^{3/2}t$, the excess upon ranking is
at most $\epsilon t$ outside the stated errors. By Proposition~\ref{prop:list}
and Markov, the chance of more than $e^{\eta r}$ assignments within
$\epsilon t$ is at most
\[
               n^{A_q}\exp(B_q\epsilon^{2/3}r-q\eta r).
\]
Take an integer $q$ with $q\eta>D+4$, then $\epsilon$ with
$B_q\epsilon^{2/3}<1$. Increase $D'$ and $C_0$ so that the polynomial
factors in~\eqref{eq:selectedprice} and here each cost at most $e^r$
and the combined error is at most $e^{-Dr}$.
\end{proof}

\subsection{The tree on which to impose the tests}

Use the starting dimensions and joint girth restriction of
Lemma~\ref{lem:mainphase}. Ignore queue order and follow all paths of
ordinary splits through depth $d_1$. End a path at a tour or ranking.
At every node require the following tests on its residual square:
\begin{itemize}
\item the rectangular inequalities of Lemma~\ref{lem:firstcolumn} for
each deleted row, the bounds of Proposition~\ref{prop:eligible} with
parameter $r$, and the width bound of Lemma~\ref{lem:width},
\item Lemma~\ref{lem:catalogue} with $\eta=10^{-10}$,
\item at girth $s_*\le h$, the bound $ns_*(Z-A)\le rL^{60}$ for
$r\ge R_0$, and $ns_*(Z-A)\le r\nu^{60}$ for $r<R_0$ if $s_*>h'$.
\end{itemize}
Here $Z,A$ refer to this residual square. By~\eqref{eq:largeenergy}
and~\eqref{eq:midgap} and the preceding estimates, the total error on
one fresh square is at most $e^{-10^{10}r}$ after increasing the fixed
constants. Null ties can be excluded throughout.

Classify each split as small if $s_*\le\ell$, and moderate otherwise.
Record a word distinguishing the small splits and the two moderate
rules: many short cycles, or failed correction. At a split of index $i$
use the profile $b_i$ and $y_i$ from Lemma~\ref{lem:reverse}. Propose
lengths with bounds
\[
       B_i=\begin{cases}\min(b_i,\ell)&\text{small},\\
                            h&\text{moderate}.
             \end{cases}
\]
At a moderate step $b_i>\ell$, so $B_i/b_i\le r^{.00101}$ eventually.
If the word has $p_{\rm mod}$ moderate steps, the reverse integral on
$E_d=\sum_{i\le d}y_i\le V$ thus has multiplier at most
\begin{equation}\label{eq:massmain}
                      (V^d/d!)r^{.00101p_{\rm mod}}
\end{equation}
when using the uniform simplex law for $y$. The profile has at most
$L+1$ levels. Below $R_0$ the first girth exceeds $h'$, so all $b_i>h'$
and there are only $O(\log r)$ levels up to the first power of two at
least $h$. This holds even if the girth later falls to one.

Apply the reverse integral to the failure indicator of the last fresh
square, dropping the path restrictions after reconstruction. The total
error over all paths of energy at most $V$ is at most
\[
  e^{-10^{10}r}\sum_{d=0}^{d_1}3^d\binom{L+d}d
                 (V^d/d!)r^{.00101d}\le e^{-100r}.
\]
Indeed $d_1=o(r)$, $d_1\log r\le10^9r$ eventually and $L\le r$.
It suffices here to bound the binomial by $2^{L+d}$. For the finer
counts below we impose the tests on parents, not a conditional law on
the remaining wiring.

\subsection{Why failed corrections are rare in the inverse count}

\begin{lemma}\label{lem:failedlist}
In the experiment of Lemma~\ref{lem:reverse} fix the word, profile,
proposed lengths, increments and insertion positions, with $d\le d_1$.
Designate $z$ positions for failed corrections. Let $F^\circ$ require a
history passing the parent tests with those failures, with one relaxation.
At each type-3 split require that the prescribed cycle is eligible but
omit the test that it has least current-depth priority. An ineligible
choice contributes zero. Then $\PP(F^\circ)$ is at most
\[
                         r^{-.012z}+e^{-\omega(r)}.
\]
Only histories with unique relevant minima are counted.
\end{lemma}
\begin{proof}
For fixed insertions the corner formula and restored labels determine
the squares without any type-3 priority. The prescribed pin row identifies
the proposed cycle at each step. Batches for earlier correction lists
depend on costs alone. We sum over lists and certificates of positive
returns, without asking whether a type-3 comparison succeeded. This
bounds the enlarged event even if different lists share priorities.
We expose a table of wiring pairs, keeping even the pairs revealed by
unsuccessful tests. Put
\[
         M=\ceil{r^{.011}},\qquad p_0=\floor{H/r^{.030}},\qquad
         b=2H/r^{.045},\qquad N=\floor{r^{1.10}}.
\]
An ordinary insertion needs at most $h$ queries. Each designated one
will need at most $(1+M)h$. Including changed pairs, the table size is
bounded by
\[
          B=d((1+M)h+2)\le\sqrt{nr}\,r^{.012}=o(n).
\]
Rows already exposed stay exposed. A fresh query has probability at most
$3/n$ of any specified row since the remaining bijection is uniform and
the dimension is at least $n/2$.

To see this law explicitly, use the insertion notation of
Lemma~\ref{lem:reverse}. Start at column $\phi(x)$ and query its image
under $q'$. From each returned row continue at its column under $\phi$.
At the prescribed length $s$ let $v$ be the last answer. Change the
queried column's label to $x$ and give the new column $j$ label $v$.
The planted cycle $S$ contains $x$ and the first $s-1$ answers. This
follows the child permutation from $\phi^{-1}(j)$ exactly as in the
reverse count. Reject unavailable insertions. Rewiring acts only on
exposed pairs. Do not test undisclosed parts of the wiring for legality.

For each possible disjoint list in the parent choose deterministically
one batch of $N$ switches from Lemma~\ref{lem:catalogue}, using costs
alone. Stop if the unlabelled tests needed for this choice fail. The
number of lists is bounded by $P_0=\ceil{\exp(r^{.009})}$. Above $R_0$
there are at most $n^{O(1+KJ^2)}$ ordered chord prescriptions since
tight runs between chords are forced. Here $\log n=O(r^{1/10^{23}})$.
Below $R_0$ use at most $r^3$ eligible chords instead, obtaining
$\exp(O((1+KJ^2)\log r))$ possibilities. Call a batch depleted on
arrival if at least $N/4$ supports meet an already exposed row. First
drop histories at the first such depletion. We bound their mass separately.

\paragraph{The beginning of the planted cycle.}
At a designated step the prescribed length must satisfy $s>\ell$, so
$p_0<s$. Sample the new column before the new row. Given the child
and new column, check the rectangular inequalities with the new row
deleted. The new row minimizing with the corner forbidden then chooses
an exposed first column with probability at most $r^{-.06}$ by
Lemma~\ref{lem:firstcolumn}. The set of exposed columns was fixed
before that row. No test on the row, including the corner price test,
is imposed in taking this bound. In this case finish the insertion and
demand no further witness here.

Otherwise expose the first $p_0$ queries. Before a first collision each
answer is uniform on the unused rows, and $\phi$ is fixed and injective.
The probability of querying an exposed column or reaching $j$ prematurely
in this prefix is at most $3p_0(B+1)/n$. On collision again finish the
insertion without further tests at this step.

Except for an additional mass $e^{-r^{.010}}$, in the collision-free
case every batch now has at least $M$ supports avoiding the old table
and $x$ with exactly one hit in the prefix. Indeed, until $2M$ eligible
supports of a fixed batch have been hit, at least $N/2$ untouched ones
remain by nondepletion and disjointness. At a fresh query they have hit
probability at least $NH/(2nr^{.051})$. Multiplication by $p_0$ gives
at least $r^{.018}$ eventually, since $H^2=n/r$. Thus fewer than $2M$
hits without collision costs $e^{-\Omega(r^{.018})}$ by the sequential
lower comparison, filling unused times after collision or success.
Extra hits on the first $2M$ selected supports have conditional probability
at most $6Mb/n$ per fresh query. Specifying $M$ such times costs at most
$(6p_0Mb/n)^M$. Both bounds absorb the union over $P_0$ lists. Finish
the insertion on this exceptional branch too. None of these bounds
conditions on a clean future prefix.

\paragraph{Positive witnesses of failure.}
In the remaining case branch over the lists of earlier corrections in
this square. For a proposed list of product $\tau$, take the first $M$
qualifying supports from its batch in fixed order. On each support $T$
write $u_T$ for the single hit and mark $T\setminus\{u_T\}$. All marks
are unexposed. A support is spoiled once any of its marks is exposed.
Finish the insertion, allowing arbitrary collisions and counting spoils.
Only fresh draws can spoil a support since the rewiring adds no new row
other than $x$.

For an actual failed list $S$ survives in $Q=\lambda\tau$. If $T$ is
intact, $S\cap T=\{u_T\}$. Let $\sigma$ be its switch. Some marked row
must lie on a short cycle of $Q$ or $Q\sigma$. In fact, meeting another
unprocessed short cycle gives the first case. Otherwise failure of this
candidate requires a short cycle on the touched part after switching.
Such a cycle meets $T$, since outgoing arrows outside $T$ are unchanged.
It cannot meet $T$ at $u_T$ alone. It would then leave along the old
arrow of $\sigma(u_T)\notin S$ and follow unchanged arrows back to $u_T$,
placing $\sigma(u_T)$ in $S$ already in $Q$.

Take the first intact support. Branch over these two permutations, a
marked starting row $v$ and a first return time at most $h$. Trace the
orbit for that long. The final query must be fresh and land at $v$:
it was unexposed before the trace, and any earlier visit contradicts
first return. At this query force $v$, charging $3/n$ and rejecting a
nonfresh query or an invalid return. The remaining unexposed bijection
is uniform. Remove the traced support, discard any others spoiled during
the trace and continue. Each true failure admits a sequence of these
certificates. We only count positive disclosures, not a condition on
the absence of other possible switches.

If $j$ supports were traced, at least $M-j$ others were spoiled by
ordinary fresh draws since the prefix. A forced return hits only its own
support. There are at most $(M+1)h$ draw times, with spoil probability
at most $3Mb/n$ at each ordinary draw. To sum over branches, pad the
trace descriptions to $2\ceil b h$ choices, adding null choices. Draw
uniformly among them and multiply by their number times $3/n$, at most
$9bh/n$ eventually. This preserves the conditional bound for ordinary
draws. Specifying the necessary spoil times bounds the mass for one list
by
\[
 \sum_{j=0}^M (9bh/n)^j\bigl(3(M+1)hMb/n\bigr)^{M-j}
                         \le (M+1)r^{-M},
\]
since $hb/n\le2r^{-1.04499}$ eventually. Hence the total mass per
designated insertion before depletion is at most
\[
 r^{-.06}+3p_0(B+1)/n+e^{-r^{.010}}+P_0(M+1)r^{-M}\le r^{-.012}.
\]
Every other insertion costs at most one. These bounds multiply by
successive integration. The state carries only the prices so far and
the exposed pairs. The next noncorner prices are independent of this
history. No step assumes nondepletion at a later insertion.

\paragraph{Depletion across different squares.}
For this calculation alone fix the entire unlabelled price experiment.
Keep the row names and column positions of Lemma~\ref{lem:reverse}.
Splicing $(c,v)$ into $(c,x),(j,v)$ changes the wiring, not the
name of any old row or the position of any old price. The inserted
row and column positions are fixed. The corner formula uses only
prices and the prescribed increment. Thus by induction all the
unlabelled squares are fixed. Enumerate every candidate list and its
batch in these coordinates before reading the wiring. Do not condition
on the list selected or on the success of any insertion. Let $U$
be the union of any one future batch, with $|U|\le Nb$. At most
$d(M+1)=o(N)$ earlier exposed rows came from deterministic insertions
or forced returns. Each ordinary fresh draw has conditional probability
at most $3Nb/n$ of hitting $U$, even if only part of $U$ is present.
Depletion requires at least $N/5$ ordinary hits by disjointness. The
probability in the padded experiment is at most
\[
      \binom B{\ceil{N/5}}(3Nb/n)^{\ceil{N/5}}
       \le (15eBb/n)^{\ceil{N/5}}=e^{-\Omega(N\log r)},
\]
using $Bb/n\le2r^{-.033}$. The trace multipliers are at most one. Pad
also the list choices, paying $P_0$ per designated step. There are at
most $dP_0$ future batches to test. The log loss is $O(r^{1.009})=o(N)$,
so the entire dropped mass is $e^{-\omega(r)}$. This estimate is uniform
in the fixed prices and hence holds after averaging. Combining it with
the preceding product proves the lemma.
\end{proof}

\subsection{Shortest splits and the return of earlier choices}

For $d_0\le d\le d_1$ let $M_d$ count the ordinary depth-$d$ prefixes
with the stipulated start restriction, energy at most $V$ and all parent
tests passed. Include every path following the prescribed rule, without
requiring extraction. Fix a word and profile, first assuming fewer than
$.001d$ moderate positions. Put $w=\floor{r^{.00002}}$. Divide the word
into consecutive intervals of at most $w$ positions, also cutting at each
change of profile. If $P$ is the number of available levels there are
at most $d/w+P+1$ intervals. We have $P=o(d/w)$: above $R_0$ use
$P\le L+1$ and $L\le r^{1/10^{23}}$, and below it use $P=O(\log r)$.
Discard for the classification every interval with some $y_i>r^{.0001}$.
They contain at most $wV/r^{.0001}=o(d)$ positions in total.

At step $j$ use the notation of Lemma~\ref{lem:reverse}. If $P'$ is the
child minimizer, put
\[
          H_j=\{k\}\cup\{z:\phi^*(z)\ne P'(z)\}.
\]
A child cycle avoiding $H_j$ persists backwards. It is unchanged under
the splice and avoids the cycle of $k$ that splits on insertion. Also
$H_j$ is contained in the rows where the parent optimum differs from
the child optimum extended through the pin. This includes $k$ since
the pin now takes its former column.

At position $i$ let $A_i$ be the union of the preceding $H_j$ in its
interval, restricted to the rows still present. This set depends only on
costs and the unlabelled pins. Within a retained interval of profile $b$,
Proposition~\ref{prop:eligible} gives
\[
 |A_i|\le U_b=C_Dw\left(\sqrt{nr}+n\bigl(r^{.0001}/(nb)\bigr)^{1/3}\right).
\]
For a small position $B=\min(b,\ell)$ we have
\begin{equation}\label{eq:recent}
                 BU_b/n\le r^{-.00096},\qquad U_b/n\le r^{-.09}.
\end{equation}
Indeed $B/H\le r^{-.001}$ and $B^3/(nb)\le B^2/n\le r^{-1.002}$.
For the second inequality use $1/H\le r^{-2/21}$ and $n\ge r$.

\paragraph{The pin row belongs to $A_i$.}
If this happens at least $d/5$ times among retained small positions,
specify $\ceil{d/5}$ such indices. We use the forward wiring count after
Lemma~\ref{lem:reverse}, since the row itself can have changed on an
earlier split. Fix all costs and round $\max(1,y_i)$ upwards to a dyadic
$z_i$. There are at most $(3+\log_2(2V))^d=r^{o(d)}$ such vectors and
$\sum_i z_i\le2(d+V)$. At a specified index the pin must be an eligible
cell on a row of $A_i$ at threshold $t_i=z_i/(nb)$. We have
$z_i\le2r^{.0001}$. Above $R_0$, the row subset bound times $B/m_i$
gives at most
\[
 C_D'\left(\left(\frac{BU_b}n+\frac B b\frac{U_bz_i}n\right)\log n
                                      +\frac{Br}n\right)\le r^{-.0009}
\]
by~\eqref{eq:recent}, $Br/n\le1/H$ and $\log n\le r^{1/10^{23}}$.
Below $R_0$ use at most $U_b+C_D(n^3t_i^2+r)$ cells, by one extra tight
choice per row and the global chord bound. Here $b>h'$ implies
$n^3t_i^2=nz_i^2/b^2\le4r^{1000.0002}$. Multiplication by $B/m_i=O(H/n)$
makes the chord term smaller than any fixed inverse power of $r$ since
$r$ is polylogarithmic in $n$. This gives the same bound without losing
a factor $\log n$.

At every other position use the total eligible-cell count at
$t_i=z_i/(nb_i)$. Multiplication by $B_i/m_i$ gives at most
\begin{align*}
 C_D''\left(\frac{B_i}{b_i}z_i+\frac{B_i}H+
          \frac{B_i}{b_i^2}z_i^2+\frac{B_i r}n\right)
   &\le C_D''' r^{10^{-9}+.00101\ind_{\{i\text{ moderate}\}}} z_i^2 .
\end{align*}
The eligible-cell tests used here depend only on the current unlabelled
square. Drop a branch failing them and ignore all further restrictions
on unchosen pins. For each sequence the forward count pays for all its
wiring requirements at once. By arithmetic and geometric means,
$\prod_i z_i^2\le(2+2V/d)^{2d}\le r^{3\xi d}$ eventually. The choices
of indices, words, and profiles cost at most
$2^d3^d\binom{P+d}d=r^{o(d)}$. The total expected count in this case is
at most $r^{-.00015d}$, using $.0009/5>.00015+.00101\cdot .001+10^{-9}+3\xi$.

\paragraph{Another row of the planted cycle belongs to $A_i$.}
Suppose this happens at least $d/5$ times among retained small positions.
In the reverse experiment trace only the planted cycles, with no
correction witnesses. The table contains at most $d(h+2)$ pairs. Fix
lengths, increments and positions. At any specified $j$ small steps,
the probability of finding the first column already exposed, jointly
with the rectangular tests there, is at most $r^{-.06j}$. Apply
Lemma~\ref{lem:firstcolumn} before sampling each new row, without
conditioning on later insertions.

For hits when the first column is fresh, instead condition on the entire
unlabelled construction, which fixes every $A_i$. At a specified step
require $|A_i|\le U_b$. Until a collision, every fresh answer is uniform
among unused rows. To meet $A_i$ away from the pin, the trace must return
a row of $A_i$ or encounter a previously exposed column. Count the new
column as a collision as well. At most $d(h+2)+1$ rows lead to such a
column under $\phi$, counting the column currently queried. Thus this
event with a fresh first column costs at most
\[
       3B(U_b+d(h+2)+1)/n\le r^{-.0009},
\]
by~\eqref{eq:recent} and $Bdh/n\le r^{-.001+10^{-9}}$ eventually.
Finish each trace and retain its table even on an early encounter.
The bounds multiply at specified steps without testing unqueried edges.
At least $d/10$ steps must be of one kind. Sum the two estimates over
subsets separately to get at most $2^{d+1}r^{-.00009d}$ before the
multiplier~\eqref{eq:massmain}.

\paragraph{Persistence.}
In the remaining case at least $d/2$ retained small positions have cycles
avoiding $A_i$, since the exclusions total at most $.001d+o(d)+2d/5$.
Each such cycle persisted from the beginning of its interval until its
split. Indeed it survives each earlier insertion backwards by the
definition of $H_j$. Thus the selected cycles in an interval occur in
increasing order of the pair (length, birth priority). Every later one
was available at each earlier selection there.

Fix a subset of these positions. Given the proposed lengths, insertion
positions, costs and wiring, the birth indices on a proposed path are
determined before testing any priority wins. Distinct selected cycles
use distinct entries: a split removes a row of the selected cycle, and
cycles born at the same depth have different least rows. If persistence
or the other required structural conditions fail the contribution is
zero. Otherwise bound it by the order tests alone with independent
continuous priorities. Now average over proposed lengths. Small lengths
within one interval have the same proposal bound and are independent.
The pairs are therefore exchangeable without ties in this upper bound.
The order probability is at most $\prod_u 1/j_u!$ for the selected
counts $j_u$ per interval. We did not condition the length law on
persistence.

For $j=\sum_u j_u\ge d/2$, the multinomial theorem bounds this product
by $(d/w+P+1)^j/j!\le(4e/w)^j$ eventually. Allowing $2^d$ subsets gives
$r^{-(.00001-o(1))d}$ before~\eqref{eq:massmain}.

\subsection{Combining the counts}

\begin{proof}[Proof of Lemma~\ref{lem:mainphase}]
Throughout $d_0\le d\le d_1$ we have
$V^d/d!\le(eV/d)^d\le r^{2\xi d}$ eventually. For $p_{\rm mod}<.001d$ the total
loss in the reverse counts including profiles and words is at most
$r^{(2\xi+.00000101+o(1))d}$. Adding the forward count gives at most
$r^{-.000008d}$ for all such words.

For $p_{\rm mod}\ge.001d$ let $z$ count failed corrections. Fix their positions.
Let $\mathcal G$ contain the proposed construction and birth priority tables,
but not the current-depth priority table. The event $F^\circ$ in
Lemma~\ref{lem:failedlist} is $\mathcal G$-measurable. Neither the
product calculation nor the separate depletion calculation with prices
fixed uses that table. Let $W$ require all type-3 wins. On $F^\circ$,
at each such position $i$ the $a_i\ge K$ eligible cycles have distinct
least rows. Along this proposed path their depths are distinct.
Given $\mathcal G$ the required entries therefore come from disjoint
sets of independent continuous priorities. Consequently
\[
 \PP(F^\circ\cap W)=\E\left[\ind_{F^\circ}
   \prod_{i\text{ of type }3}a_i^{-1}\right]
 \le K^{-(p_{\rm mod}-z)}(r^{-.012z}+e^{-\omega(r)}).
\]
We set the integrand to zero off $F^\circ$. No independence across
branches enters this calculation.
The proposal cost is at most $r^{.00101p_{\rm mod}}$, so the net gain per moderate
position is at least $r^{.008-.00101-o(1)}$ in the first term. After
the simplex, profile and word factors, the count is at most
$r^{-.000006d}$ eventually. The additive error stays $e^{-\omega(r)}$
since $d\log r=O(r)$. Together the estimates give
\begin{equation}\label{eq:depthcount}
                       \E M_d\le r^{-.000005d}.
\end{equation}
At $d_1$ this is at most $e^{-100r}$. Let the exceptional event be the
union of $M_{d_1}>0$ and a failed fresh test anywhere on the tree of
energy at most $V$, restricted to included starts. Its probability is
at most $2e^{-100r}$.

Outside this event suppose an extracted ordinary prefix first crosses
$V$. Every preceding parent passed the tests. At the first use of a
profile level $b$ the parent has girth $s_*>b/2$. Below $R_0$ it also
has $s_*>h'$ by the starting condition and strict increases of levels.
The sum of all increments from this use through the crossing is bounded
by the gap of that parent. Indeed adding the pins to its best residual
tour gives a tour of the starting square, while the crossing key is at
most that square's tour minimum. The contribution at this level is thus
at most $2rL^{60}$ above $R_0$ or $2r\nu^{60}$ below, by the gap tests.
Summing over at most $L+1$ or $O(\nu)$ levels respectively gives less
than $V$. In the first range use $L^{61}\le r^{61/10^{23}}$ and in
the second $\nu^{61}=o(r^\xi)$. This contradicts a crossing.

Thus every extracted ordinary prefix has energy at most $V$, and none
reaches $d_1$. At a split of selected length $s_i\le B_i$ each extracted
child has increment at most $V/(nb_i)\le r^{.002}V/(ns_i)$. By
Lemma~\ref{lem:width} there are at most $r^6\le r^7$ such children.
Once ranking begins, every extraction in that part costs at most its
best residual tour after subtracting the pins, by the same expansion
argument. The first-difference partition never extracts an assignment
twice within that ranking. Lemma~\ref{lem:catalogue} thus gives at most
$1+e^{10^{-10}r}$ extractions including the ordinary prefix. These
conclusions use no further requirements on the earlier queue.
\end{proof}

\section{Exit ranks in the initial phase}\label{sec:ranks}

We prove the second bound of Lemma~\ref{lem:initial} without using the
first. Here $C_0L\le r<R_0$, so every fixed power of $r$ is $n^{o(1)}$.
There can be order $r$ splits. A power of $r$ per split is too expensive,
even for the smallest fixed $c$. Instead we bound the eighth moment of
the rank divided by $1+y_i$. We use a coarser bound only when the planted
cycle reaches an exposed column.

\subsection{Two counts on a fresh square}

Put $P=r^3$ and take $n-r\le m\le n$. Let $a_j(t)$ count eligible cells
in row $j$, and set $z=nt$. Except with probability $e^{-\Omega(P)}$,
the following estimates hold simultaneously:
\begin{align}
 \sum_j a_j(t)^{p_{\rm row}} &\le C\bigl(nz(1+z)^{p_{\rm row}-1}+\sqrt{nP}
                   +r^{35}(1+z)^{p_{\rm row}}\bigr),\label{eq:rankrows}\\
 \sum_{j\in S}a_j\bigl(Y/(ns)\bigr)&\le r^8Y.\label{eq:rankcap}
\end{align}
The first holds for $t\ge n^{-2}$ and integers $1\le p_{\rm row}\le8$.
The second holds for $Y\ge1$ and every cycle $S$ of the optimum of
length $s\le h'$. Also require the rectangular inequalities of
Lemma~\ref{lem:firstcolumn} and Proposition~\ref{prop:eligible},
both with tail parameter $P$. We have $P\le R$ eventually.

For~\eqref{eq:rankrows}, first restrict all heights to $u_i\le1/2$.
Indeed Lemma~\ref{lem:tilt} with no retained cells, Cauchy--Schwarz and
\eqref{eq:potentialtail} give $d_m\le1/4$ except with probability
$e^{-\Omega(n)}$. Every row has a price at most $1/4$ with the same
error bound by independence. Now use $u_i=\min_j(C_{ij}+d_j)$.

Given the uniform structure $\mathcal D$ with these heights, the nontight
costs are independent uniforms on intervals of length at least $1/2$.
Indeed the only remaining constraints are the separate lower bounds
$(u_i-d_j)_+$ and the upper bound one. By~\eqref{eq:slacks} every
eligible cell has slack at most $t$. Couple the nontight counts to
independent upper bounds $W_j\sim\operatorname{Bin}(n,\min(2t,1))$.
There is at most one other tight choice per row, so
\[
       \sum_j a_j(t)^{p_{\rm row}}\le 2^{p_{\rm row}}\left(U_t+\sum_j W_j^{p_{\rm row}}\right).
\]
We use the bound on $U_t$ separately, not as a conditioning event.

The factorial moments of order $q$ are at most $(2z)^q$ by counting
ordered distinct successes. Grouping equal indices gives
$\E W_j^{p_{\rm row}}\le C z(1+z)^{p_{\rm row}-1}$. Also
\[
  \PP\{W_j>r^4(1+z)\}\le \exp\bigl(2(e-1)z-r^4(1+z)\bigr)
\]
by the exponential moment. Put $T=r^{4p_{\rm row}}(1+z)^{p_{\rm row}}$ and $V_j=\min(W_j^{p_{\rm row}},T)$.
Using $e^{V_j/T}\le1+(e-1)V_j/T$ and independence gives
\[
  \PP\left\{\sum_j V_j>(e-1)C nz(1+z)^{p_{\rm row}-1}+PT\right\}\le e^{-P}.
\]
Here $PT\le r^{35}(1+z)^{p_{\rm row}}$. Sum the errors including truncations over
the eight powers and a doubling grid from $n^{-2}$ to one, capped at one.
Rounding up changes only constants. For $t>1$ use $a_j(t)\le n\le z$.

For~\eqref{eq:rankcap} fix the costs and cycle type as in
Lemma~\ref{lem:width}. At $t=Y/(ns)$ the mean number of eligible rows
on $S$ is at most $C(Y+s\sqrt{P/n})=O(Y)$ by the $U_t$ bound.
The same sampling estimate as in that lemma gives at most $r^4Y$ such
rows except with probability $e^{-\Omega(r^4)}$. Call their number $u$.
Since $u\le s$, the subset bound of Proposition~\ref{prop:eligible} gives
\[
    C\bigl(u(1+mt)\log m+P\bigr)
          \le C\bigl((r^4Y+Y)\log n+P\bigr)\le r^8Y/2
\]
as an upper bound on their eligible cells. Sum over all cycles and
powers of two from one through the first above $n^2$. Round $Y$ up
and use the trivial count $n^2$ thereafter.

Every ancestor of a prefix with $X_d\le cr$ satisfies the same price
bound. By~\eqref{eq:rankmult}, the probability of any failed test there
is $e^{-\Omega(P)}$. This uses each tested square as the \emph{last}
square of a prefix, with no claim about its conditional law along a path.

\subsection{One insertion at a time}

Use~\eqref{eq:reverse} with $B_i=\min(b_i,h')$. Fix positions, lengths
and positive prices $y_i$ for a profile with $b_i\le2h'$. We can discard
ties for almost every price vector by the triangular substitution.
Trace only the planted
cycles as in Section~\ref{sec:maincount}. Keep all exposed pairs, at
most $B=d(h'+2)\le\sqrt n\,r$ for $d\le cr$ and $c\le1$.
At step $i$ put $Y=1+y_i$, $s=s_i$, $t=Y/(nb_i)$. On a valid history
every exit counted up to rank $k_i$ forces an assignment within $t$ of
the parent minimum. Each gives a distinct eligible cell on the planted
cycle $S$. Since $s\le b_i$, the following charge dominates
$((1+k_i)/Y)^8$ on histories passing all tests:
\begin{equation}\label{eq:rankcharge}
       \left(\frac{1+\min\{r^8Y,\ \sum_{j\in S}a_j(t)\}}{Y}\right)^8 .
\end{equation}
Stop with zero weight for an unavailable insertion, an invalid corner
or failure of the rectangular test for the new row or of~\eqref{eq:rankrows}
in the parent. Do not test~\eqref{eq:rankcap} during insertion. Its
deterministic cap in~\eqref{eq:rankcharge} uses no undisclosed labels.
We bound the conditional mean charge given all previous disclosures.

\paragraph{Exposed columns.}
After drawing the new column, check the rectangular inequalities before
drawing the new row $x$. By the set bound before the final simplification
in Lemma~\ref{lem:firstcolumn}, the chance that $\phi(x)$ is
exposed is at most
\[
       n^{-5}+C(B\log^2 n+P\log n)/n\le r^{-450}.
\]
Here $\phi$ minimizes with the corner forbidden. For a fresh first
column, fix the new costs. Until a collision each answer is uniform
among unexposed rows. At most $B+1$ answers lead via $\phi$ to an
exposed column or to the new column. Indeed $\phi$ is injective, so no
fresh answer leads back to a column already queried in this trace.
Count even a return at the last answer as a collision. Its probability,
or that of any earlier collision, is at most
$3s(B+1)/n\le r^{-450}$ since $s\le h'$. On either exceptional outcome
finish the trace if possible. The cap bounds the contribution to the
mean by $2r^{-450}(2r^8)^8$.

\paragraph{Old rows.}
For a fresh first column, count the first $s-1$ answers up to a collision,
putting zero at all remaining positions. Given the new costs the counts
$a_j(t)$ are fixed. On~\eqref{eq:rankrows},
\[
       \frac{3s}{n}\sum_j a_j(t)^{p_{\rm row}}\le C Y^{p_{\rm row}},\qquad 1\le p_{\rm row}\le8.
\]
Indeed $t\ge n^{-2}$, $z=Y/b_i$, $sz\le Y$, $s\sqrt{P/n}=o(1)$
and $sr^{35}/n=o(1)$. Expand the eighth power of the sampled sum.
For $q$ distinct positions with multiplicities $p_1,\ldots,p_q$,
the probability of prescribed answers before stopping is at most
$(3/n)^q$ by successive fresh draws. Sum over answers and at most $s^q$
position choices. Each grouping contributes at most
\[
        \prod_{l=1}^q\left(\frac{3s}{n}\sum_j a_j(t)^{p_l}\right)
              \le C'Y^8 .
\]
The number of groupings is absolute. This bounds the moment on traces
without a collision, without conditioning on their completion.

\paragraph{The new row.}
Count the corner separately. For the other columns the scores are the
independent new prices plus the fixed deleted-row minima $D_j$.
The corner loses whenever the insertion proceeds, since $y_i>0$.
Each eligible noncorner score
is within $t$ of the least noncorner score. For any $q\le8$ specified
nonwinners, a column outside the $q$ must win. Fix all outside noncorner
prices. Each specified price must then lie in a fixed interval of length
at most $t$. Thus the number of such near nonwinners has factorial
moment of order $q$ at most $(nt)^q$. Including the winner and corner
gives eighth moment at most $C(1+nt)^8\le C'Y^8$. This upper bound
drops all restrictions on the new row after the rectangular test.

Combining the three estimates by convexity gives an absolute bound
$C_*\ge1$ on the conditional mean charge. The exposed pairs determine
the planted rows, and the costs determine eligibility. We have imposed
no negative test on the remaining wiring. Iteration thus costs at most
$C_*^d$, ignoring priority, profile and stopping requirements of the
search. On $X_d\le cr$, restoring the denominators costs at most
$e^{8cr}$. By the same integration as in~\eqref{eq:rankmult}, the
expected sum of $\prod_i(1+k_i)^8$ over the tested legal prefixes in
this price region is at most
\[
         (r+1)2^{L+cr}e^{2cr}C_*^{cr}e^{8cr}\le e^{.2r}
\]
for sufficiently small $c$ and then sufficiently large $C_0$. A prefix
violating the rank bound contributes more than $e^{2.4r}$. Markov's
inequality and the transferred test errors give a failure probability
at most $e^{-2.2r}+e^{-\Omega(r^3)}\le e^{-2r}$, as required.

\section{Switches for the initial price bound}\label{sec:priceprep}

We turn to the first assertion of Lemma~\ref{lem:initial}. We will
construct tours to bound the price of a whole sequence of splits.
This requires two orders of choice. We need many cheap switches
\emph{before} learning which rows to avoid. We also need a tour bound
\emph{after} choosing a product of switches, even if the choice uses
the wiring. Throughout this section $C_0L\le r<R_0$ and $n/2\le m\le n$.
Use a fresh full $m$-square with a fixed restored row. Identify columns
by their holders in the minimum. A successor follows the tight alternative
towards the root. We count a switch once per designated row, even if
several designations give the same cycle.

\subsection{Switches that survive exclusions}

\begin{lemma}\label{lem:survive}
Except with probability $e^{-r^{12}}$ or less, the following holds for
every $r^{100}/\sqrt n\le z\le1$. Using the costs alone one can designate
at least $c_*nz$ distinct rows and specify a switch through each.
Each switch costs at most $Cz/n$, uses at most $Cr^2/z$ rows and has
at most $C\log n$ chords. No row belongs to more than $r^{21}/z$ switches.

Let $F$ comprise at most $r^8$ successor paths with at most $\sqrt n$
vertices in total, counting repeats, and at most $r^8$ other rows.
For every such $F$, at most a fraction $r^{-50}$ of the specified
switches meet $F$. The constants $c_*,C>0$ are absolute.
\end{lemma}

\begin{proof}
Use the layered walks of Section~\ref{sec:tinygap} in dimension $m$,
with no joining groups. We give the parameter and error checks since
we now need a smaller failure probability. Prepare
$x=z_{\max}2^{-j}$ from $j=0$ through the first $x\le r^{100}/\sqrt n$.
Thus $\sqrt n\,x\ge r^{100}/2$. Write $f=\log(mx^2)$, which tends
uniformly to infinity and is at most $r$. The layers run from $x$ down
by halves to $x/(2f)<w_0\le x/f$. In particular
\[
     R_w=\ceil{mw^2}=\Omega(r^{198}),\qquad
     h_w=\floor{10^{-3}/w}\ge2000.
\]
The same spine test applies, including the central interval. Its
collision loss is at most $.4$ and the four count tests lose less than
$.074$. The reservoir and rectangle errors are $e^{-\Omega(R_w)}$ per
layer or adjacent pair since adjacent sizes have bounded ratio. We use
the same rate-$1/4$ array and the same link thresholds in units of $1/m$.
The potential error is $e^{-\Omega(m)}$. Summing over $O(\log^2 n)$
layer occurrences and paying $5m$ for the tree condition still gives
$e^{-\Omega(r^{198})}$. The comparison of Section~\ref{sec:prepare}
costs a polynomial and a square root. Decreasing slacks preserves all
the walks with their supports. Thus the uniform failure probability is
at most $e^{-r^{12}}$.

Fix a successful preparation at $x$. Each layer has
$k_w=\Theta(mw^2)$ reservoirs. Even after temporarily removing any
$k_w/10$ or fewer per layer, the pruning argument before~\eqref{eq:walkdelete}
gives at least $c_1 nx$ possible top central points. Each has a closed
walk visiting $O(f)$ reservoirs with $O(f)$ links, length $O(f^2/x)$
and price $O(x/m)$. Erasing repetitions keeps the chosen point and
gives a switch. Only links can contribute chords.

Choose $N=\floor{c_1 nx/2}$ such points successively. Count one use
of a reservoir for each chosen walk that visits it, before erasure.
For the next choice remove all reservoirs with
$Q=\ceil{r^{20}/x}$ uses and redo the pruning from scratch.
At every choice the fraction removed in each layer is at most
\[
       O\left(\frac{N f}{Q k_w}\right)
          =O(f^3/r^{20})=o(1),
       \qquad k_w=\Omega(nx^2/f^2).
\]
Thus an undesignated point always remains. A row lies on the spine or
the retained approaches of at most one reservoir per layer. Its total
number of uses is at most $(1+\ceil{\log_2 f})Q$.

Now expose any permitted $F$. In each layer mark the reservoirs where
$F$ meets a retained approach or the spine through the last possible
exit. For the paths alone, \eqref{eq:walkdelete} gives at most
$r^8+\sqrt n/h_w$ marks. Count the other rows separately. In this
layer the reservoirs are disjoint, so each such row marks at most one.
This gives at most $2r^8+\sqrt n/h_w$ marks without adding $r^8/h_w$
for the singleton rows. The unused final $h_w$ positions on each spine are essential
here. Each affected switch charged a marked reservoir. Thus the affected
fraction is at most
\begin{equation}\label{eq:survive}
  \frac QN\sum_w(2r^8+\sqrt n/h_w)
     =O\left(\frac{r^{29}}{nx^2}+\frac{r^{20}}{\sqrt n\,x}\right)
     =o(r^{-50}),
\end{equation}
since there are $O(r)$ layers and $\sum_w1/h_w=O(x)$.

For a requested $z$ use the largest prepared $x\le z$. Then
$x\ge\min(z_{\max},1/2)z$, so the use bound is at most $r^{21}/z$
eventually. The other bounds follow from $f\le\log n$ and $m\ge n/2$.
\end{proof}

\paragraph{Finite descriptions.}
No auxiliary randomness is needed to choose the families. At each
grid value take the first family in a fixed order satisfying the
construction bounds. Include the use limit $(1+\ceil{\log_2 f})Q$
and the simultaneous exclusion bound in this test. One can test all
exclusions by specifying starts, lengths and extra rows in $n^{O(r^8)}$
ways. A nontrivial switch has a chord because the successor tree has
no directed cycle. The ordered endpoint pairs of its chords in cyclic
order specify it: follow successors from each head to the next tail.
Thus one switch here has at most $n^{O(\log n)}$ descriptions to consider.
Its support splits into at most $C\log n$ successor paths, including
singletons. These finite choices ensure measurability. The search never
needs to enumerate them.

\subsection{A tour after prescribed changes}

Write $M$ for the minimum assignment, $\lambda$ for its permutation
under the wiring and $Z_m$ for the tour minimum on this square.
Write $c(\lambda\sigma)$ for the cost of the assignment giving row $v$
the column $M(\sigma(v))$.

\begin{lemma}\label{lem:prescribed}
Except with probability at most $e^{-r^3}$ the following holds
simultaneously for every permutation $\sigma$ moving at most $r^3\sqrt n$
rows and using at most $r^6$ chords among its changes. If $s$ is the
girth of $\lambda\sigma$, then
\begin{equation}\label{eq:prescribed}
        Z_m\le c(\lambda\sigma)+
                 r^{15}\left(n^{-3/2}+\frac1{ns}\right).
\end{equation}
In particular the increment is at most $r^{16}/(nq)$ for
$1\le q\le\min(s,\sqrt n)$.
\end{lemma}

\begin{proof}
The choice of $\sigma$ can use all the prices and the wiring. We fix
only its description, not those data. List the chord endpoints in rank
coordinates with separators between cycles. There are $m^{O(1+r^6)}$
descriptions, including the empty one. For each use
Lemma~\ref{lem:probe} in dimension $m$ with parameters
\[
            r_*=r^9,\qquad H_* =\sqrt{m/r_*},\qquad \eta=\log r_*
\]
in place of $r,H,\nu$. Here $r_*/\log m\to\infty$ and $r_*$ is bounded
by a fixed power of $\log m$. We need error $e^{-\Omega(r_*)}$ per
description.

\paragraph{Decoding and avoidance.}
In the independent successor experiment of Section~\ref{sec:reservoirs},
decode the listed cycles along successor paths. Check simplicity,
disjointness and the support bound, stopping at the first violation.
Do not test whether a listed chord is really nontight. We need no
successor query at its tail. Upon successful decoding all queried
successors belong to rows in $F=\operatorname{supp}(\sigma)$.
Conditional on this transcript, the successors outside $F$ retain
their independent laws for fixed good potentials and root. No price
array or wiring has been queried.

The exclusion ratio is
$|F|/(r_*H_*)\le r^3\sqrt{n/(m r_*)}\le\sqrt{2}\,r^{-3/2}=o(1)$.
For this description $Q=\lambda\sigma$ is uniform given the structure.
Its girth $s$ determines the slot budget
\[
                  s_0=\min\{s,\floor{H_*\eta^{40}/2}\}.
\]
Thus $1\le s_0\le s$ and $s_0<H_*\eta^{40}$ eventually. This verifies
the remaining hypotheses of Lemma~\ref{lem:probe}. Its direct tests
return the column $M(\sigma(v))$ even on targets wholly inside $F$.
Use~\eqref{eq:probeincrement} with $s_0$ and any fixed positive error exponent.
By~\eqref{eq:slacks} each change costs the new slacks minus the removed
ones. We charge only new slacks. Thus the quantile comparison in
Section~\ref{sec:prepare} applies even if the prescribed cells have
large prices: use their actual uniform costs in $c(\lambda\sigma)$.
The total extra cost is at most
\[
    O\left(\frac{r_*^{3/2}\eta^{80}}{m^{3/2}}+\frac{r_*\eta^4}{ms}\right),
\]
using $1/s_0\le 1/s+O(1/(H_*\eta^{40}))$. Since $r_*^{3/2}=r^{13.5}$,
this implies~\eqref{eq:prescribed}. The polynomial times square-root
loss in the comparison leaves error $e^{-\Omega(r_*)}$. Finally
$(1+r^6)\log m=O(r^7)=o(r_*)$, so summing over all descriptions leaves
at most $e^{-r^3}$. This allows the choice after seeing the wiring.
\end{proof}

\section{One exposure table for all assignments}\label{sec:table}

We need information about short cycles at several parents on one path.
Revealing the wiring separately at each parent would count the same
random choices many times. Instead we record each new pair once and
track the columns whose images change. The useful unit of counting will
be a path of known arrows common to all the parents.

\subsection{Changes of state}

Number the states $1,\ldots,d+1$ in forward order. State $i$ has
minimum assignment $M_i$ and wiring $q_i$. Step $i$ pins row $p_i$ to
column $c_i$. Here and below, unlabelled data consist of costs and
specified pins in row and column coordinates, without the wiring.
An unlabelled test uses only these data. Specifying a pin does not
impose the event that the search chose it. Fix these data in
Lemma~\ref{lem:reverse}, so
the following sets are known before tracing the wiring:
\begin{align*}
 H_i&=\{x:\ x\text{ survives step }i,\ M_i(x)\ne M_{i+1}(x)\},\\
 E&=\bigcup_{i=1}^d(\{p_i\}\cup H_i),\qquad O=[n]\setminus E.
\end{align*}
Each $x\in O$ survives with a fixed assigned column $\kappa(x)$.
Call these rows and columns stable. No active row of $E$ holds a
stable column. In particular $c_i$ is not stable: its holder differs
from $p_i$ and belongs to $H_i$.

Start with an empty table in state $d+1$. The insertion at step $i$
\emph{plants} its selected cycle. Query $q_{i+1}$ for $s_i$ steps,
starting at $M_i(p_i)$ and continuing from answer $x$ at $M_i(x)$.
Consider only available insertions. For last column $a_i$ and answer
$v_i$ record
\[
     q_{i+1}(a_i)=v_i,\qquad q_i(a_i)=p_i,\qquad q_i(c_i)=v_i.
\]
Keep every queried pair, including its state. Only $a_i$ changes image
among old columns. Every exposed column stays exposed, and every row
exposed as an image stays exposed. The new column and row are both
exposed.

After planting, undo the recorded changes to read the table in any
state. The unexposed columns and unexposed images are common to all
states. Their pairing is also common: neither an inserted column nor
a rewired column is unexposed. A fresh query in any state thus supplies
one pair for every state. Under the uniform starting wiring the remaining
bijection stays uniform given the queries and answers. At this point
we impose no choice, stopping or absence tests on its completions.

We allow further forward traces of cycles of $q_iM_i$ in any states,
each starting in $E$. For all traces, including planting, we have
\begin{equation}\label{eq:stable}
          x\in O,\quad \kappa(x)\text{ exposed}
                  \quad\Longrightarrow\quad x\text{ exposed as an image}.
\end{equation}
Indeed every trace starts at a nonstable column and can query
$\kappa(x)$ only after reaching $x$. Thus after a fresh answer in $O$
the next query in that trace, if any, is fresh. Even the column just
queried cannot belong to the new answer, since its stable holder, if
any, was already exposed.

\paragraph{Closing a further trace.}
One can read fully exposed cycles without new queries. To find a
partially or wholly unknown cycle of length $t$ through $v\in E$,
first follow known predecessors from $v$ in the specified state.
Use $M_i^{-1}q_i^{-1}$ on the known pairs only. Reject a known cycle
or a walk of at least $t$ arrows. Otherwise let $z$ be the first row
with unknown predecessor and $a<t$ the distance from $z$ to $v$.
In fact $z\in E$: if $a>0$, its known outgoing arrow and unknown
incoming arrow exclude a stable row by~\eqref{eq:stable}.

Trace forward from $v$ for $t-a$ steps. The last call must be fresh
and return $z$. An earlier visit to $z$ closes a shorter cycle via the
known suffix. Thus we can reject an unavailable closure and force the
last return with weight equal to the reciprocal of the number of
unexposed images then left. With at least $N$ such images the total
weight over starts in $E$ and lengths at most $w$ in one state is at
most $|E|w/N$. This is a sum over proposed traces, not a conditional
probability given that the requested cycle exists.

\subsection{Persistence and a common list of paths}

Call a plant bad if $p_i\in\bigcup_{k<i}H_k$, its first column is
already exposed at insertion, or a fresh query in it returns a row of
$E$. Every other plant is good. By~\eqref{eq:stable} all its calls are
fresh and all its answers are distinct stable rows.

If $M_i=M_{i+1}$ on a child cycle $C$, the insertion cannot reach it.
Only columns of $M_{i+1}(C)=M_i(C)$ lead into $C$. The first query
is outside this set, and a later query in it requires a previous visit
to $C$. Thus the cycle persists unchanged in the parent. A good planted
cycle consequently persists back to state one. Its stable rows keep
their assignments, and goodness guarantees the same for its pin row
in all earlier steps.

Every cycle disjoint from $E$ is identical in all states. Indeed it
persists backwards, and an insertion cannot create one: the only
rewired old column points to $p_i$, and $c_i$ is not stable. Neither
planting nor a further trace from $E$ can enter such a cycle. Both its
rows and their assigned columns stay outside the entire table.

In a state call a cycle regular if it is disjoint from $E$ or is a
good planted cycle persisting from that state through its selection.
Call the other cycles exceptional. Write $b_{\rm bad}$ for the number
of bad plants and $j$ for the number of fresh answers in $E$ during
planting. Allow $q$ further traces, and let $j'$ count their fresh
answers in $E$ apart from forced final returns. Put
\[
                         D=b_{\rm bad}+j+q+j'.
\]

\begin{lemma}\label{lem:pieces}
There is a common list of at most $7D$ disjoint paths, including
singletons, such that every fully exposed exceptional cycle in every
state is a union of whole paths from the list. If $D\le r$, at most
$O(D\log r)$ dyadic levels $b$ have such a cycle of length in
$[b/2,br^{30}]$ in any state. Choosing one state per level, even the
number of pairs of a level and such a cycle is $O(D\log r)$.
\end{lemma}

\begin{proof}
Use the final table with all its states, so it also records cycles
exposed partway through the traces. For a good plant $l$ let
$x_1,\ldots,x_s$ be its answers, $s=s_l$, and put $u_l=x_s$.
These lists are disjoint by freshness. The cycle in state $l$ is
$(p_l,x_1,\ldots,x_{s-1})$, just $(p_l)$ if $s=1$. Its final answer
$u_l$ is outside the cycle.

\paragraph{Which endpoints get used again?}
Call a query old if its answer is known before the query. Across all
traces there are at most $D$ maximal runs of old queries. Each starts
a bad plant or a further trace, or follows a fresh answer in $E$
by~\eqref{eq:stable}. A forced final return cannot start another run.
Set aside a good plant $l$ if anyone ever queries $\kappa(u_l)$.
This column was unknown even at the end of plant $l$ by~\eqref{eq:stable}
and freshness. Its first query must follow an old query returning
$u_l$, since no trace starts at a stable column. Each run of old
queries has only one next call. Thus at most $D$ plants are set aside.

For any other good plant, none of its listed rows or its pin can lie
on a fully exposed exceptional cycle. Up to selection the cycle is
regular and $u_l$ has unknown outgoing arrow. After selection $p_l$ is
absent. The remaining list then follows the path
\[
                    x_1\longrightarrow\cdots\longrightarrow u_l
\]
with unknown outgoing arrow at its end. These are the images before
rewiring at $l$. No insertion with larger index touched these columns,
since they were fresh at $l$. For $s=1$ only the unknown endpoint
matters.

\paragraph{Counting the pieces.}
In bad plants and further traces take each maximal run of consecutive
fresh stable answers. There are at most $2D$ runs. Each begins a trace,
follows a fresh answer in $E$, or follows a run of old queries. Add the
lists from the set-aside plants, giving at most $3D$ runs. These cover
every remaining exposed stable row once, at its first exposure.

Between consecutive answers $x,y$ in a run the trace read $y$ at
$\kappa(x)$. Split the run there if any insertion ever rewired that
column. Each bad or set-aside plant splits at most one such arrow.
No other good plant can split one: its last column was fresh in its
own trace and hence not first queried in any retained run. This gives
at most $5D$ paths with identical internal arrows in every state.

Add the remaining exposed rows of $E$ as singletons. There are at most
$j+j'+q$ from fresh answers including forced closures, and at most
$b_{\rm bad}+D$ from inserted pins. This gives the claimed $7D$ bound.
Every counted cycle uses whole paths because the internal arrows have
unique predecessors and successors in its permutation.

If $D=0$ there is nothing to count. Otherwise any qualifying cycle
contains a piece of length $w$ with $b/(14r)\le w\le br^{30}$.
For a fixed piece the possible powers of two lie between $w/r^{30}$
and $14rw$, giving $O(\log r)$ choices. At a given level in a fixed
state two different cycles cannot use the same piece. This proves
both counts.
\end{proof}

\section{The first crossing of the price bound}\label{sec:firstcross}

Continue with $C_0L\le r<R_0$ and $\nu=\log r$. For the analysis only,
replace the initial cutoff $h'$ by $g\le h'$. Keep the same priorities
and the same requirement that the last key be at most $Z$. Let
$\mathcal C(g,c)$ be the event that some such prefix has $X_d>cr$.
For fixed $0<\tau\le1/10$ put
\[
     \rho=r^\tau,\qquad h_0=\floor{\sqrt n\,e^{-\rho}},\qquad
     \kappa_{\rm e}=\ceil{r^{1-\tau/2}},\qquad k=\ceil{100r/\nu}.
\]
Eventually $h_0<h'$ since $\rho/\nu\to\infty$. Our main task is
\begin{equation}\label{eq:shortprice}
                  \PP(\mathcal C(h_0,c))\le e^{-30r}
\end{equation}
for every sufficiently small fixed $c>0$ and then sufficiently large
$C_0$ depending on $c,\tau$. This is automatic if $h_0=0$.
The shorter cutoff makes repeated exposures rare enough to compare
tours at many levels. The remaining levels are few because the profile
uses the running maximum, even if the actual girth falls again.

\subsection{Tests up to the crossing}

Use either positive cutoff $g=h_0,h'$ and $0<c<.01$. First count
prefixes with $X_d\le2cr$. Use Lemma~\ref{lem:reverse} with
$B_i=\min(b_i,g)$, so each prefactor is at most one. As
in~\eqref{eq:rankmult}, integrating $\prod_i(1+y_i)^{-2}$ gives the
following upper bound on the total multiplier over depths and profiles:
\begin{equation}\label{eq:pricetransfer}
                        (r+1)2^{L+r}e^{4cr}\le e^{4r}.
\end{equation}
This allows a test on the last square of every such prefix, including
the empty prefix. Its dimension $m$ is at least $n-r$.

Require Lemmas~\ref{lem:survive} and~\ref{lem:prescribed} with the least
surviving row restored. Require at most $A r$ cycles of the minimum
for a large fixed $A$, using the moment $m+1$ at two. For girth
$s\le h'$ and residual tour gap $G$, require
\[
                              nsG\le C r\nu^{200}.
\]
This follows from~\eqref{eq:tinygap} with dimension $m$, since
$s\le\sqrt{m/r}$ eventually. The parameter range there allows any
fixed exponent above $10^{23}$.

Also require the rectangular bounds of Lemma~\ref{lem:firstcolumn},
Proposition~\ref{prop:eligible} with parameter $r$, and
$|H_i|\le\sqrt n\,r^2$ for every possible next pin. For this last
test restore the pin row. Forcing it to take a specified column merely
changes the hole in the rectangular matching. Orienting the tree to
the new hole changes the other rows only on the path from the new
hole to $\jmath$. Indeed each orientation gives the tight matching
leaving its root free. Apply Lemma~\ref{lem:ancestors} with the same
column rank repeated $r$ times. The exponential probability that its
path exceeds $\sqrt n\,r^2$ is at most
\[
              m(1+\log m)\left(\frac{C\sqrt{mr}}{\sqrt n\,r^2}\right)^{2r}
                     =e^{-\omega(r)}.
\]
Sum over all ranks and restored rows and use Lemma~\ref{lem:tilt} with
Cauchy--Schwarz. Choose the constants for combined fresh error at most
$e^{-120r}$, increasing $C_0$ as needed. By~\eqref{eq:pricetransfer},
failure anywhere on the indicated prefixes costs at most $e^{-100r}$.

Suppose a first crossing occurs at depth $d$. All parents through that
split satisfy the tests outside this error. At the first use of each
level $b$ the parent has girth $s>b/2$. Its gap pays for every increment
from there through the crossing: the parent's best tour expands to a
root tour, and the crossing key is at most $Z$. Hence
\begin{equation}\label{eq:levelgap}
           \sum_{i:b_i=b} y_i\le nbG\le2C r\nu^{200}\le r^2.
\end{equation}
The crossing step adds at most $1+\log(1+r^2)<cr$. Thus the crossing
prefix itself lies in the tested region $X_d\le2cr$. Below we count
only prefixes in this region satisfying the tests. We do not sample
the squares conditional on passing them.

\subsection{Three ways to lose a fresh plant}\label{sec:rare}

Put $\Lambda=\log(\sqrt n/g)\ge500\nu$. In the two cases set
\[
         a_g=\begin{cases} \kappa_{\rm e}&g=h_0,\\ k&g=h'.\end{cases}
\]
We have $\Lambda \kappa_{\rm e}\ge \rho \kappa_{\rm e}=\omega(r\log r)$ at the shorter cutoff
and $\Lambda k\ge50000r$ at the full cutoff. For sufficiently small
$c$, except with probability at most $e^{-50r}$, every tested prefix
has fewer than $a_g$ events of each of the following three kinds.
The error is $e^{-\omega(r)}$ at the shorter cutoff.

\paragraph{A pin row changed earlier.}
Fix all unlabelled costs. On the forward tree, each candidate pin
sequence has wiring mass at most $\prod_i B_i/m_i$ as explained after
Lemma~\ref{lem:reverse}. At one step write $b=b_i$, $B=B_i$, $m=m_i$.
For a nonwinning cell $e$ write $y(e)=nb\delta(e)$ using the increment
on forcing it. Give each cell mass $B/m$. Let $F(x)$ count in this
mass the cells with $y(e)\le x$, and $F_*(x)$ those among them whose
rows changed earlier. Drop subtrees failing the unlabelled tests.
There are at most $\sqrt n\,r^3$ earlier changed rows. Applying the
total and subset bounds of Proposition~\ref{prop:eligible} at $x/(nb)$
gives
\begin{align*}
 F(x)&\le C\bigl(x+B\sqrt{r/n}+Bx^2/b^2+Br/n\bigr)
                                     \le C'(1+x)^2,\\
 F_*(x)&\le C\bigl((Br^3/\sqrt n+r^3x/\sqrt n)\log n+Br/n\bigr)
                                     \le e^{-.95\Lambda}(1+x).
\end{align*}
Here $B\le b$, $B/\sqrt n\le e^{-\Lambda}$ and $1/\sqrt n\le e^{-\Lambda}$.
Weight each cell by $(1+y(e))^{-4}$. Integrate the two bounds against
$4(1+x)^{-5}\,dx$ from zero to infinity. This counts each weight exactly
on the left and gives upper bounds $2C'$ and $(4/3)e^{-.95\Lambda}$
on the right. Thus the weighted mass per step is at most a fixed
$C_5\ge1$, or $e^{-.9\Lambda}$ at a specified hit.

Sum successively down the tree with $a_g$ specified hit positions.
Removing the weights on $X_d\le2cr$ costs at most $e^{8cr}$, so the
bound for one profile and choice of positions is
\begin{equation}\label{eq:weightedpins}
                    e^{8cr}C_5^d e^{-.9\Lambda a_g}.
\end{equation}
This is why we weight even unrestricted positions. A power of $r$ per
position need not be affordable when $d$ is proportional to $r$.
The fresh-test constants are fixed independently of $c$ and of further
increases in $C_0$. Take $2c\log C_5\le1$, so $C_5^d\le e^r$.
The sum over depths, profiles and hit positions costs at most
$(r+1)2^{L+2r}$.

\paragraph{The first column is already exposed.}
Use the reverse experiment at fixed positions, proposed lengths and
$y$. At each insertion draw the new column first. Stop for a failed
rectangular test with the new row deleted. Otherwise at most
$u=r(g+2)$ columns are exposed and the new row is still independent.
By the set estimate in Lemma~\ref{lem:firstcolumn} the probability of
this event is at most
\[
           n^{-5}+C(u\log^2 n+r\log n)/n\le e^{-.9\Lambda}.
\]
Multiply at specified positions without imposing future tests. Use
\eqref{eq:pricetransfer} and at most $2^r$ choices of positions.

\paragraph{A fresh answer belongs to $E$.}
In a separate calculation fix all unlabelled data as well, so
$|E|\le\sqrt n\,r^4$ by the change test. Each fresh query has chance
at most $3|E|/n$ of a hit, since at most $r(g+2)=o(n)$ pairs are
exposed. Specifying hit times among at most $rg$ calls gives
\[
              (3rg|E|/n)^{a_g}\le e^{-.9\Lambda a_g}.
\]
Apply~\eqref{eq:pricetransfer}. The three estimates and the lower
bounds on $\Lambda a_g$ prove the assertion. In particular there are
at most $3a_g$ bad plants. The third count fixes prices which the
second count must leave random.

\subsection{How many pins fit in a set of levels?}

By Section~\ref{sec:table} all good planted cycles persist from the
root through selection. For any specified subset of their positions
the pairs (length, birth priority) must occur in lexicographic order.
Indeed every later member was present at each earlier choice.

For fixed profile let $j$ specified positions occupy $b_*$ levels with
counts $j_b$. The extra factor in the reverse count for requiring these
positions to be good and selected in order is at most
\begin{equation}\label{eq:pinorder}
                 \prod_b\frac1{j_b!}\le\frac{b_*^j}{j!}
                       \le (eb_*/j)^j\qquad(j>0).
\end{equation}
To see this, fix proposals and all data other than priorities. Discard
unavailable histories and require only persistence of the specified
cycles and their order within each level. Their root priority indices
are fixed and distinct: the cycles coexist at the root, and selection
removes the pin row. Thus for given lengths the order probability is
that for independent continuous tie breakers, or zero if persistence
fails. Bound by the former and drop the remaining restrictions. Now
the lengths within a level are independent uniform proposals with the
same bound $B_i$. The resulting pairs have all orders equally likely.
This gives the product. The multinomial theorem gives the first
inequality. No independence of the winning choices was assumed.

At $g=h_0$ we obtain, for every fixed $\epsilon>0$ and sufficiently
large $C_0$, the simultaneous bounds
\begin{align}
        d&\le\epsilon r,\label{eq:shortdepth}\\
        \#\{i:b_i\in\mathcal B\}&\le(10^4/\tau)r/\nu
               \qquad (|\mathcal B|\le r^{1-\tau/4}).\label{eq:occupancy}
\end{align}
Outside the preceding errors, a violation gives respectively at least
$\epsilon r/2$ or $(5000/\tau)r/\nu$ good positions since
$\kappa_{\rm e}=o(r/\nu)$. In the first case $b_*\le L+1\le2r/C_0$, so the exponent
$j\log(eb_*/j)$ can be made less than $-100r$. In the second case
$\log(eb_*/j)\le-(\tau/8)\nu$ eventually. Allow $2^{L+1+r}$ choices
of levels and positions beyond~\eqref{eq:pricetransfer}. Each error is
at most $e^{-50r}$. In particular $\mathcal B$ can depend on later
disclosures. We will choose $\epsilon$ after bounding the prices.

\subsection{Reduction to the shorter cutoff}\label{sec:suffix}

Assume~\eqref{eq:shortprice} for now. Consider a first crossing for
$g=h'$. There are $b_*=O(r^\tau)$ possible profile levels above $h_0$.
Indeed every such power of two is strictly above $\sqrt n e^{-\rho}$
and at most $2h'$, even when $h_0=0$. By~\eqref{eq:pinorder} the
probability of at least $k$ good positions there is bounded by
\[
             e^{4r}2^r(eb_*/k)^k\le e^{-60r},
\]
since $\log(eb_*/k)\le-.8\nu$ eventually. This set of levels depends
only on the fixed profile.

Start the suffix at the first $s_i>h_0$, taking it empty if none exists.
Every suffix position has $b_i>h_0$ regardless of later girths. Thus
there are at most $4k$ positions including bad plants. By~\eqref{eq:levelgap}
their total $y_i$ is at most $C_6 r^{1+\tau}\nu^{200}$, even if the
first suffix level was already in use. Padding with zeros and applying
concavity bounds the suffix contribution to $X_d$ by
\[
         4k\left(1+\log\left(1+\frac{C_6 r^{1+\tau}\nu^{200}}{4k}
                                     \right)\right)\le(400\tau+o(1))r.
\]
Take $\tau=c/2000$ and use~\eqref{eq:shortprice} with coefficient $c/2$.
The preceding portion is legal with the shorter cutoff, including any
pin that first raises the girth above $h_0$. Its last key is at most
$Z$ by monotonicity. Outside the stated errors this yields
$X_d\le cr/2+(400\tau+o(1))r<cr$, a contradiction. The errors sum to
less than $e^{-2r}$. Thus~\eqref{eq:shortprice} alone remains to prove
Lemma~\ref{lem:initial}.

\section{Sharing names across levels}\label{sec:slots}

We now prove~\eqref{eq:shortprice}. Assume $h_0\ge1$ and put
\[
              W=2h_0r^{30}\le\sqrt n\,e^{-.9\rho}.
\]
For each profile level $b>r^{10}$ take the state just before its first
pin as the \emph{benchmark} for $b$. We seek to remove all cycles of
length at most $Q_b=br^{30}\le W$ there. The same cycle can matter
at many benchmarks. Even different cycles can use the same rows.
We first list their positions without seeing the stable names. We then
allocate disjoint positions to the separate tasks.

\subsection{Listing cycles without testing for absence}\label{sec:positive}

In~\eqref{eq:reverse} fix positions, lengths, $y$ and all unlabelled
data. Retain the unlabelled tests and the bounds of Section~\ref{sec:rare}
on bad plants and fresh hits. For upper bounds we can drop the priority,
choice and stopping tests. In particular we never condition on having
found every short cycle.

In the traces of Section~\ref{sec:table}, give each fresh stable answer
a new symbol, called a slot. Its assigned column in every state is
the corresponding symbol under $\kappa$. Record answers in $E$ by name.
Given this record, the slot names form a uniform injection into $O$.
Given those names, the unqueried pairs form a uniform bijection.
Indeed permuting the names in $O$ and simultaneously their columns
under $\kappa$ preserves every $M_i$ as a matching. It fixes all pin
rows, all changed rows and all nonstable columns. The trace rules
commute with this action, including the recorded changes of image.
Keep only trace tests with this symmetry. In particular this argument
concerns the matchings, not a symmetry of the numerical costs.

\paragraph{Cycles meeting $E$.}
After planting, allow further traces of incompletely exposed cycles
meeting $E$ of length at most $W$. For an actual wiring we can keep
adding such traces in any states until none are needed. In the bound
we sum over specified sequences of state, start in $E$ and length,
allowing termination after any number of traces. Through $\kappa_{\rm e}$ traces
the table contains at most $r(h_0+2)+\kappa_{\rm e}W=o(n)$ pairs. Thus the total
weight for one more trace, through this limit, is at most
\[
              3(d+1)|E|W/n\le e^{-.8\rho},
\]
by the closure calculation of Section~\ref{sec:table} and
$|E|\le\sqrt n\,r^4$. The forced final answer belongs to $E$, so it
does not identify any slot. Given the forced pair the remaining law
is uniform. Replacing its weight by $3/n$ therefore bounds every
nonnegative continuation.

The weight of reaching $\kappa_{\rm e}$ traces is at most $e^{-.8\rho \kappa_{\rm e}}$.
For fewer traces the weight with at least $\kappa_{\rm e}$ additional unforced
fresh hits in $E$ is at most
\[
                     2(3\kappa_{\rm e}W|E|/n)^{\kappa_{\rm e}}=e^{-\omega(r)}.
\]
Indeed fix the whole sequence of triples. Force each closure with
weight $3/n$ or reject it if unavailable. Pad unused calls with zeros.
At each specified call the conditional chance of an unforced fresh hit
is at most $3|E|/n$, without imposing any later closure. Specify $\kappa_{\rm e}$
call times among at most $\kappa_{\rm e}W$, then sum the closure weights over the
sequences. The geometric sum is at most two. Both tails remain
$e^{-\omega(r)}$ after~\eqref{eq:pricetransfer}. For all retained
tables $D\le6\kappa_{\rm e}$ in Lemma~\ref{lem:pieces}, hence $D\le r$ eventually.

\paragraph{Cycles disjoint from $E$.}
These cycles are common to all states and disjoint from the table so
far. Add any collection of at most $Ar$ of them of lengths at most $W$.
The cycle count test in the last square permits this limit for the
complete collection. Suppose $o$ stable names and $u$ pairs remain
unexposed. Each of these names has its assigned column available
by~\eqref{eq:stable}. For each $0\le t\le o$, take $t$ new slots.
Give them a uniform permutation $\pi$ and a uniform injection of names
from the $o$ available, independently. Discard permutations exceeding
the length or cycle count limits. Prescribe the pair from the column
of slot $i$ to the name of slot $\pi(i)$ for each $i$. Use weight
\begin{equation}\label{eq:freecycles}
                          \frac{(o)_t}{(u)_t}\le1
\end{equation}
with falling factorials. The unprescribed pairs retain the uniform law,
and the injection law extends to all slots together.

Indeed each named collection on $t$ rows has exactly $t!$ representations,
one per numbering of its rows. Each numbering fixes both the injection
and $\pi$. With~\eqref{eq:freecycles} its mass is
$1/(t!(u)_t)$. Summing gives $1/(u)_t$, the probability of the specified
pairs. The construction below can make different choices for different
numberings. A crossing that survives the tests
must defeat the construction for \emph{every} representation of a
complete list, since a successful tour bound in any one suffices.
Thus averaging still covers each such crossing with weight at least one.
We do not divide by the number of possible sequences of further traces.

Summing~\eqref{eq:freecycles} over $t$ costs at most $o+1\le n+1$.
Including the further traces, the total multiplier is at most
$2(n+1)$ before~\eqref{eq:pricetransfer}.
Call the resulting table the \emph{initial table}. It has at most
\begin{equation}\label{eq:initialtable}
                r(h_0+2)+\kappa_{\rm e}W+ArW\le r^3W
\end{equation}
exposed rows. Keep this designation fixed during subsequent disclosures.

At each benchmark take as targets all fully exposed cycles there of
length at most $Q_b$. Discard tables with more than $Ar$ such cycles
there or one shorter than $b/2$. On a tested history the girth at
first use exceeds $b/2$, and a complete table displays all the targets
needed. We bound failure using only the displayed targets, without any
test distinguishing complete from incomplete tables.

\subsection{Disjoint allocations before revealing the names}

An occurrence is a pair $(b,C)$ of a benchmark level and a target
there. Write $s=|C|$. The regular cycles of Section~\ref{sec:table}
all occur at the root, so distinct ones are disjoint. There are at most
$(A+1)r$ of them, counting the added cycles and the good plants.
Each occurs only for $s/r^{30}\le b\le2s$, giving $O_A(r\nu)$ regular
occurrences. By Lemma~\ref{lem:pieces} there are $O(\kappa_{\rm e}\nu)$ exceptional
occurrences: adding disjoint cycles created no new cycle meeting $E$.
There are at most $r^2$ occurrences in total eventually.

\begin{lemma}\label{lem:allocation}
Using the symbolic table alone, assign to each occurrence a set of
stable slots on its cycle, disjoint across all occurrences. With
$\theta=1/1000$ and $\log^+x=\max(0,\log x)$ we can take the sizes
\begin{equation}\label{eq:quotas}
       N_{b,C}=\begin{cases}
          \floor{\theta s/(1+\log^+(s/b))^2}&\text{regular},\\
          \floor{\theta s/\nu}&\text{exceptional}.
       \end{cases}
\end{equation}
For $\alpha_{b,C}=b/N_{b,C}$ we have
\begin{equation}\label{eq:slotweights}
 \begin{gathered}
      r^9\le N_{b,C}\le W,\qquad \sum_{\rm regular}\alpha_{b,C}=O_A(r),\\
      \alpha_{b,C}=O(1)\text{ on regular occurrences},\qquad
      \alpha_{b,C}=O(\nu)\text{ on exceptional ones}.
 \end{gathered}
\end{equation}
\end{lemma}

\begin{proof}
Take the stable paths of Lemma~\ref{lem:pieces}. Restore the omitted
good lists, splitting each just before its final answer. The internal
arrows of the first part agree before and after selection, by persistence
and the path after selection. Use each added disjoint cycle as one more
piece. This partitions the stable slots into $O_A(r)$ pieces. Every
target uses each piece in full or misses it, by uniqueness of predecessors
and successors. Only $O(r)$ exposed rows belong to $E$, counting pins,
fresh hits and forced closures.

Split every piece into two halves in slot order, rounding within one.
Every target has at least $s/3$ slots of each half since $s\ge r^{10}/2$.
A piece on a regular target can occur on a later exceptional target.
We use opposite halves for these two demands.

For a fixed regular cycle the sum of $(1+\log^+(s/b))^{-2}$ over its
levels is at most
\[
             2+\sum_{j\ge0}(1+j\log 2)^{-2}\le3+1/\log 2<5.
\]
Thus its first halves suffice. For an exceptional occurrence use only
second halves of pieces of length $w\ge s/r^4$. Omitting shorter pieces
loses $O_A(rs/r^4)=o(s)$ slots, leaving at least $s/4$. Each eligible
piece occurs at most once per benchmark and only for
\[
                          w/r^{30}\le b\le2wr^4.
\]
There are at most $2+34\nu/\log 2\le52\nu$ such levels eventually.
Divide each second half equally among its eligible exceptional
occurrences. Rounding down leaves each occurrence at least
$s/(208\nu)-O_A(r)\ge\theta s/\nu$ slots. Take the required numbers
by fixed slot order.

Since $s/b\le r^{30}$ and $s\ge r^{10}/2$, both quotas exceed $r^9$
eventually, and $s\le W$. For regular occurrences the ratio is bounded
by a constant times $(b/s)(1+\log^+(s/b))^2$. Its sum for one cycle
is bounded absolutely by a geometric series with quadratic weights.
For the exceptional ratio use $b\le2s$ in~\eqref{eq:quotas}.
\end{proof}

\section{Paying for rejected switches}\label{sec:paid}

Fix a symbolic initial table from Section~\ref{sec:slots}. We use the
same remaining wiring for every benchmark. Process levels in increasing
order and targets at each level in a fixed slot order. Reset the switches
between benchmarks but keep all observations. These constructions give
tour bounds only. The search need not perform them.

For each target seek a switch meeting the initial table only at one
row of that target, called the pivot. Use disjoint switches within each
benchmark. In the actual construction accept a proposed change only if
every cycle touching it then has length greater than $Q_b$. Untouched
targets keep their cycles. Every new cycle contains a changed row, so
on a complete list success raises the girth above $Q_b$.

We cannot condition on this length test and keep sampling a uniform
wiring. Instead we include an accepting branch with no test at all.
On rejection we exhibit a short cycle. The essential distinction is
between choosing which cycle to exhibit and completing its trace.

\subsection{Which names remain possible?}\label{sec:pairlaw}

Let $P\subseteq O$ be the names still available for the $h$ anonymous
slots, $p_P=|P|$, and let $u$ be the number of unused wiring pairs.
We keep the following law for disclosures without hidden length tests:
there are
\begin{equation}\label{eq:pairlaw}
                              (p_P)_h\,u!
\end{equation}
equally likely completions. First inject the anonymous slots into $P$,
then match the remaining columns to the remaining images. This is the
law from Section~\ref{sec:positive}. We use three operations.

\begin{enumerate}
\item Probe a specified anonymous slot. Its name is uniform in $P$.
Remove that name and slot from the injection problem.
\item Test a specified name for membership in the anonymous slots.
For a name in $P$ the hit probability is $h/p_P$. On a hit reveal the
slot and remove it from future probes. On a miss remove the name from
$P$ but expose no wiring pair. Both answers preserve~\eqref{eq:pairlaw}
by counting injections.
\item Read a wiring pair, using its recorded answer if known. For a
fresh query the answer is uniform over the $u$ unused images given the
injection. Record it by name. It cannot belong to an anonymous slot.
For a specified answer still in $P$ the number of completions becomes
$(p_P-1)_h(u-1)!$. For an available answer outside $P$ it becomes
$(p_P)_h(u-1)!$. In either case the conditional law again has the stated
form, excluding the answer from $P$.
\end{enumerate}

Here and below a trace can pass through an anonymous slot. It queries
the corresponding symbolic column under $\kappa$. Its physical identity
can vary with the injection, but its status as known or fresh cannot.
Indeed no switch used in a trace acts on any still anonymous slot.
Every other row reached has a specified name outside the anonymous
slots. Its current column is held in the original optimum by such a
row as well. A stable holder in this case is already excluded from $P$.
Thus a new physical column query cannot coincide with a hidden symbolic
one for some injections but not others. Naming a slot resolves all its
recorded occurrences at once. Together with the common unused pairing
of Section~\ref{sec:table}, this proves the induction across states.
For these new queries we use exclusions, not~\eqref{eq:stable}: a
membership miss need not have exposed the incoming arrow.

\subsection{A positive witness for rejection}

For a proposal $T$ with pivot a revealed probe, reject a collision with
a named initial row other than the pivot or with a previous accepted
support at this benchmark. Test the other rows for hidden membership.
A hit spoils the proposal. Require also that all nonpivot rows be
unexposed as images, including in subsequent traces made since the
initial table. Call a proposal passing these checks clean. In particular
each nonpivot is then outside $P$, even if not yet paired.

Let $\pi$ be the current permutation, and also use $T$ for the cyclic
permutation on its support. If $\pi T$ has a touched cycle of length
at most $Q_b$, some such cycle contains a nonpivot $v\in T$. Otherwise
it touches only the pivot $x$. The new arrow there leads to $\pi(T(x))$,
followed by old arrows back to $x$. This puts $T(x)\ne x$ in the old
target of $x$, contrary to the table intersection test.

For each nonpivot $v$ and $1\le t\le Q_b$ allow a rejection branch.
Trace $\pi T$ from $v$ for $t$ steps, requiring first return at step $t$.
The last query must be fresh since $v$ was unexposed as an image and
no earlier step returned it. Kill the branch if this fails. Otherwise
force the final answer $v$. Since $v$ is outside $P$, its ordinary
probability at that step is exactly $1/u$ by~\eqref{eq:pairlaw}.
Forcing it does not bias the injection. Discard the proposed switch
but retain every disclosed pair.

\subsection{Deterministic limits on disclosures}\label{sec:probelimits}

For one occurrence abbreviate $a=N_{b,C}$ and put
\[
  j_*=\ceil{\log_2(r^2)},\qquad N=\floor{a/3},\qquad
  N_j=\floor{a/(10(j+1)^2)}\quad(0\le j\le j_*).
\]
Allow $N$ probes in one main batch and $N_j$ in retry round $j$.
The total leaves at least $a/3$ spare positions since
$\sum_{j\ge0}(j+1)^{-2}<2$. Use only scales $z=2^j/N$ or $2^j/N_j$.
By~\eqref{eq:slotweights},
\[
       1/W\le z\le O(r^2\nu^2/r^9)<1,\qquad
                         \sqrt n\,z\ge e^{.9\rho}.
\]
Thus Lemma~\ref{lem:survive} supplies candidates of size at most
$Cr^2 W$. With no occurrences no probes are needed.

Cap proposals at $r^6$, including spoiled proposals, and count any
attempt to exceed the cap as an error before starting that proposal.
Through the last allowed trace there are at most $r^2W$ probes,
$Cr^8W$ membership tests and $r^6W$ wiring queries. Including
\eqref{eq:initialtable}, the total is less than
\[
                U=\sqrt n\,e^{-.6\rho}.
\]
Thus $p_P\ge n-|E|-U\ge n/3$ and $u\ge n/3$ throughout, even while
finishing a rejection. With $\beta=e^{-.6\rho}$ we also have
\begin{equation}\label{eq:rejectionbudget}
         3(|T|-1)Q_b/n\le 3Cr^2 W^2/n\le\beta .
\end{equation}
These bounds are deterministic. They do not assume that a random
error test will pass.

\subsection{Comparison at completed records}\label{sec:completed}

Use the following auxiliary experiment. Make ordinary disclosures by
\eqref{eq:pairlaw}. At a clean proposal choose the unrestricted acceptance
with probability $1/(1+\beta)$ and each rejection pair $(v,t)$ with
probability $(3/n)/(1+\beta)$. Kill unused mass, which is nonnegative
by~\eqref{eq:rejectionbudget}. On a chosen rejection trace use ordinary
draws until the forced last query. Spoiled proposals need no branch
choice. All decisions apart from the actual hidden length test use only
the record. In particular the auxiliary experiment never asks whether
its acceptance is correct.

\begin{lemma}\label{lem:completed}
Stop at records with no unfinished rejection trace. Let $\omega$ have
mass $\mu(\omega)>0$ under~\eqref{eq:pairlaw}. Let $H(\omega)$ be its
truthful stopped record, choosing the first valid certificate in a fixed
order at each clean rejection. Then
\[
 \mu(\omega)\le 2\PP_{\rm aux}(H(\omega),\omega).
\]
Thus any auxiliary event containing all these pairs for an adverse
actual event has at least half its probability. We can drop further
tests on the completions for an upper bound.
\end{lemma}

\begin{proof}
Take an initial completion $\omega$ of positive mass $\mu(\omega)$
under~\eqref{eq:pairlaw}. In the actual construction choose one
certifying pair by fixed order whenever a clean proposal fails.
This gives a unique truthful history for $\omega$. Its certificate
cannot be killed. In the auxiliary experiment complete the unused
injection and pairing uniformly at the stop.

For a live stopped record $H$ and a compatible completion $\omega$,
let $l$ count clean branch choices and $u_i$ count unused pairs just
before forced return $i$. Then
\begin{equation}\label{eq:terminalmass}
    \frac{\PP_{\rm aux}(H,\omega)}{\mu(\omega)}
           =(1+\beta)^{-l}\prod_{i\text{ forced}}\frac{3u_i}{n}.
\end{equation}
Indeed each ordinary answer has probability the ratio of the new and
old completion counts. With uniform completion at the end these ratios
telescope to $\mu(\omega)$. Forcing a return replaces a factor $1/u_i$
by one. Its branch choice supplies $3/n$ in addition to the common
normalization. This calculation keeps the record and the completion
together, so it needs no independence conditional on truthful decisions.

Each factor $3u_i/n$ is at least one. Also
$(1+\beta)^l\le\exp(r^6\beta)\le2$ eventually. Sum over the truthful
record for each adverse completion and then enlarge the sum as stated.
The argument allows records of different lengths.
\end{proof}

\paragraph{Where to stop.}
Before the final query the factor $3/n$ lacks its compensating $u_i$.
If an error threshold is crossed during a trace, remember the crossing
and finish the trace before stopping. Do not prepare another family or
start another proposal during this delay. An invalid certificate dies
and contributes nothing. In particular charge entry into the $\kappa_{\rm e}$th
retry only after completing the rejection that requires it. Charge a
miss in the final retry round only after the round and its last trace
have finished. For auxiliary upper bounds one can count the larger
event of a first crossing, including paths subsequently killed. This
does not apply Lemma~\ref{lem:completed} to an unfinished record.

From now on we bound auxiliary probabilities. A new membership test
hits a hidden slot with probability at most $3r^3W/n$. By specifying
hit times among at most $U$ tests, losing more than $r^3$ slots costs
at most $(3Ur^3W/n)^{r^3}=e^{-\omega(r)}$. Count this as an error.
Otherwise the spare positions suffice even if all losses affect one
occurrence, since $a\ge r^9$.

\subsection{Keeping enough pivots}\label{sec:pivots}

For each benchmark and required scale $z$ use the fixed family of
Lemma~\ref{lem:survive}. We need switches avoiding previously named
images, with designated pivots still in $P$. Separate the exclusions
according to how we learned the names.

\paragraph{Exclusions by paths.}
At each preparation exclude all earlier accepted supports at this
benchmark. Also exclude the initially exposed rows of $E$, names learned
by membership hits and forced answers in rejection traces. The latter
three lists contain $O(r)+r^3+r^6$ names. The at most $Ar$ supports use
$O_A(r\log n)$ successor paths of total size $O_A(r^3 W)<\sqrt n$.
These exclusions meet the budgets of Lemma~\ref{lem:survive}, so they
remove at most a fraction $r^{-50}$. We need not exclude all of $E$
from switch supports.

\paragraph{Exclusions by random draws.}
Also exclude names from all earlier slot probes and all unforced fresh
answers in rejection traces, including answers in $E$. These lists can
be much longer. For a fixed family let $w(x)$ be the fraction of its
switches containing row $x$, zero for absent rows. Before any deletions,
Lemma~\ref{lem:survive} gives
\[
        \max_x w(x)\le B_z=\frac{Cr^{21}}{nz^2},\qquad
        \sum_x w(x)\le Cr^2/z .
\]
Each indicated draw has conditional probability at most $3/n$ of
returning a specified row by~\eqref{eq:pairlaw}. This includes the
draws preceding a forced return. Pad unused draws with zeros after a
stop. For the sum $Y$ of the drawn weights, the conditional means sum
to at most $\mu=3UCr^2/(nz)=o(1)$, since $1/z\le W$. Thus
\[
       \E e^{Y/B_z}\le\exp((e-1)\mu/B_z),\qquad
       \PP(Y>1/4)\le e^{-1/(8B_z)}.
\]
Use $e^x\le1+(e-1)x$ on $[0,1]$ and successive conditioning. The
weights are nonnegative, so we can record the first excess and finish
any selected trace as in Section~\ref{sec:completed}. Sum over at most
$2r^2(j_*+1)$ occurrence and scale pairs. Since $nz^2\ge e^{1.8\rho}$,
the total error is $e^{-\omega(r)}$. This argument uses the original
families, not those selected after seeing the draws.

\paragraph{Trimming.}
Finally discard designations outside $P$. There are at most
$|E|+U=o(nz)$ unavailable names since $|E|\le\sqrt n\,r^4$ and
$\sqrt n\,z\ge e^{.9\rho}$. Designated rows are distinct. This last
restriction on pivots suffices for negative membership tests. Thus we
can keep exactly $\floor{\gamma nz}$ eligible pivots in fixed order
for an absolute $\gamma>0$. Their switches avoid all currently named
exposed images and all earlier accepted supports at this benchmark.
We check the supply before the next batch or single probe. We estimate
each draw before testing its effect on later supplies.

\subsection{Batches and retries}\label{sec:retries}

For each occurrence prepare all main pools at $z=2^j/N$ before drawing
the $N$ probes. Choose the least $j$ for which a probe hits its pool,
breaking ties by slot order, and propose that switch. Count a miss at
all levels as an error. For each given level the chance of missing it
in the batch is at most
\[
            (1-\gamma z/2)^N\le e^{-\gamma 2^j/2}.
\]
Indeed the probes sample without replacement, $p_P\le n$ and $nz\to\infty$.
We do not condition on missing cheaper levels. For a batch interrupted
by a separate stop we can bound a completed miss by drawing the full
batch without that stop.

If the main proposal is spoiled or rejected, enter a retry. Given the
history before the batch, entry without a separate stop has probability
at most $e^{-.4\rho}$. There are three causes.
\begin{enumerate}
\item A second probe in the same batch lies on the proposed switch.
For an ordered pair of probes and fixed $j$, the first hits the pool
with probability at most $3\gamma z$. Given that probe, the other lies
on its switch with probability at most $Cr^2/(nz)$, by sampling without
replacement. Sum over pairs and levels before selecting the cheapest
hit. This costs $O(r^2(j_*+1)W^2/n)$.
\item A nonpivot lies in a hidden slot. After the batch, testing the
at most $Cr^2W$ other rows costs at most $3Cr^5W^2/n$ in hit probability.
\item A rejection trace is chosen. Its total auxiliary probability is
at most $\beta$ by~\eqref{eq:rejectionbudget}.
\end{enumerate}
The three bounds give the assertion since $W^2/n\le e^{-1.8\rho}$.
The probability of reaching retries at $\kappa_{\rm e}$ occurrences is at most
$(r^2 e^{-.4\rho})^{\kappa_{\rm e}}=e^{-\omega(r)}$ by specifying their indices.
Stop before starting the $\kappa_{\rm e}$th retry, but only after completing the
trace that required it.

In a retry use rounds $j=0,\ldots,j_*$ with at most $N_j$ probes each.
Prepare a new pool at $z=2^j/N_j$ before each individual probe. A hit
proposes its switch. It cannot collide with another probe in its batch.
Given a hit, the hidden-slot test costs at most $3Cr^5W^2/n$. A clean
proposal has auxiliary acceptance probability $1/(1+\beta)$. Thus
the probability of continuing without success or a separate stop is
at most $1-\gamma z/4$, since the hit probability is at least
$\gamma z/2$. Finish the occurrence on acceptance. Given entry into
round $j$, the chance of completing it still needing success is at most
\[
                  (1-\gamma z/4)^{N_j}\le e^{-\gamma 2^j/4}.
\]
Test a final miss only after the last round, including its last rejection
trace. Since $2^{j_*}\ge r^2$, final misses in both procedures together
cost $e^{-\omega(r)}$ over all occurrences.

There are at most $r^2$ main proposals. A retry probe proposes with
conditional probability at most $3\gamma z$. These upper bounds sum
to at most $3\gamma r^2\sum_{j\le j_*}2^j=O(r^4)$ over all potential
retry probes. For the retry proposal count $N'$ through the cap, pad
unused indicators by zeros. Successive conditioning gives
$\E e^{N'}\le\exp(O(r^4))$. Reaching the cap requires $N'\ge r^6-r^2$,
so costs $e^{-\omega(r)}$. This does not require any supply bound
beyond the cap.

\subsection{Total cost across benchmarks}

For occurrence $i$ let $Y_i=2^j$ at its chosen main level, even if the
proposal fails. Let $Y_i'=2^j$ at its successful retry level. Use zero
for missing values and pad after any stop. For $1\le j\le j_*$ the
conditional tail at $2^j$ of either variable is at most
$e^{-\gamma 2^{j-1}/4}$: the preceding level must have missed or failed.
For the main variable condition before the batch. For the retry variable
we can even condition at entry into the retry. Thus each has conditional
exponential moment at most $C_1$ at some absolute $\lambda>0$, by
summing $e^{\lambda 2^j-\gamma 2^{j-1}/4}$ for $\lambda<\gamma/8$
and allowing the first level.

Write $\alpha_i=\alpha_{b,C}$ for occurrence $i$. With error at most
$e^{-100r}$, for a sufficiently large constant $C_2$,
\begin{equation}\label{eq:jointprice}
   \sum_{\rm regular}\alpha_iY_i\le C_2 r,\qquad
   \sum_{\rm exceptional}Y_i\le C_2 r,\qquad
   \sum_i Y_i'\le C_2 r .
\end{equation}
Indeed choose $B_0\ge1$ bounding all regular weights. Convexity gives
a conditional moment at $\lambda/B_0$ for $\alpha_iY_i$ of at most
$1+(C_1-1)\alpha_i/B_0$. Multiply and use~\eqref{eq:slotweights}.
The exceptional sum has $O(\kappa_{\rm e}\nu)=o(r)$ terms. For retries multiply
by $e^{\lambda Y_i'}/C_1$ on each entry and by one on skips. Each
factor has conditional expectation at most one by conditioning first
on the record at the retry decision. At most $\kappa_{\rm e}$ factors require the
denominator, so the moment of the retry sum is at most $C_1^{\kappa_{\rm e}}$.
Exponential Markov and a union bound give~\eqref{eq:jointprice}.

\begin{proof}[Conclusion of the initial price bound]
The auxiliary errors just estimated sum to at most $e^{-90r}$ uniformly
over the initial symbolic table. Use a factor two for completed records
by Lemma~\ref{lem:completed}, $2(n+1)$ for the lists in
Section~\ref{sec:positive}, and $e^{4r}$ by~\eqref{eq:pricetransfer}.
Including the discarded list tails, this costs at most $e^{-70r}$.
More explicitly, take a tested prefix and a complete list in each of
its numberings. Follow truthful branches, completing every selected
certificate. Unless an error occurs, the accepted switches give the
following bounds. A prefix violating them therefore contributes to
the error sum for every numbering. We use the fresh-square tests on
the actual prefix, never as conditions on the auxiliary draws.

Each benchmark uses at most $Ar$ disjoint switches of size at most
$Cr^2W$ with at most $C\log n$ chords each, in the same chart.
Their excesses add, and their total support and chord count satisfy
Lemma~\ref{lem:prescribed}. The resulting girth exceeds $Q_b\le\sqrt n$.
Thus the extra cost to reach a tour, multiplied by $nb$, is at most
$r^{16}b/Q_b=r^{-14}$. By Lemma~\ref{lem:survive} the switch cost
in these units is at most $Cbz$. The definitions of $N,N_j$ therefore
bound it by $C'\alpha_iY_i$ for a main success and by
$C'\alpha_i(1+j_*)^2Y_i'$ for a retry success.

Let $\mathcal B$ contain levels $b\le r^{10}$, levels with exceptional
occurrences and levels with retries. Its size is
$O_A(\nu+\kappa_{\rm e}\nu+\kappa_{\rm e})\le r^{1-\tau/4}$ eventually. The gap at first use
pays for all increments on a level by~\eqref{eq:levelgap}. Apply the
tour bounds above for $b>r^{10}$. Equations~\eqref{eq:slotweights}
and~\eqref{eq:jointprice} give total scaled costs $O(r)$ for regular
main successes, $O(r\nu)$ for exceptional main successes and
$O(r\nu^3)$ for retries. The residual $r^{-14}$ terms sum to $o(1)$.
For the $O(\nu)$ lowest levels use~\eqref{eq:levelgap} directly. Thus
\begin{equation}\label{eq:twoprices}
         \sum_{i:b_i\notin\mathcal B}y_i\le C_3 r,\qquad
         \sum_{i:b_i\in\mathcal B}y_i\le C_3 r\nu^{202}.
\end{equation}
Here $C_3$ is independent of $\epsilon,c,C_0$ once $C_0$ is sufficiently
large. The constants in the supply and moment bounds are absolute or
depend on the fixed cycle count constant $A$. The choice of $\tau$
affects how large $n$ must be, not the smallness required of $c$.

For $u$ terms with sum at most $S$, concavity bounds the sum of
$\log(1+y_i)$ by $u\log(1+S/u)$, increasing in $u$ and zero at zero.
By~\eqref{eq:occupancy} the second sum in~\eqref{eq:twoprices} thus
contributes $O_\tau(r\log\nu/\nu)=o(r)$ to the logarithms. By
\eqref{eq:shortdepth} the remaining terms, including depth, give
\[
          X_d\le\epsilon r\bigl(1+\log(1+C_3/\epsilon)\bigr)+o(r).
\]
Choose $\epsilon$ so the leading coefficient is below $c/2$, then
increase $C_0$ as required. This contradicts a first crossing. The
errors here and in Section~\ref{sec:firstcross} sum to less than
$e^{-30r}$ for large $n$, proving~\eqref{eq:shortprice}. The reduction
in Section~\ref{sec:suffix} and the rank bound in Section~\ref{sec:ranks}
complete Lemma~\ref{lem:initial}.
\end{proof}

\section{The last search}\label{sec:fallback}

\begin{center}\small
\begin{tabular}{ll}
\multicolumn{2}{l}{\textbf{Last search notation}}\\
$\kappa_{\rm l}$ & peel count cutoff for the probability bound\\
$p_{\rm l},2p_{\rm l}$ & growth and connection price thresholds\\
$g,w$ & short cycle cutoff and epoch length\\
\end{tabular}
\end{center}

We prove Proposition~\ref{prop:last}. We can now afford a list of
subexponential size. In return we need a much smaller probability of
reaching the subset table. We keep one guide for many pins. Its cycles
merge in order of increasing shortest length, even though the assignment
used for the key can change completely at every pin.

\subsection{The rule}\label{sec:lastrule}

Use local parameters
\[
 \kappa_{\rm l}=\ceil{n^{8/11}},\quad p_{\rm l}=L^3/\kappa_{\rm l},\quad g=\ceil{n^{3/11}},\quad
 w=\floor{n^{5/11}/L^2},\quad u=\floor{n/4},\quad z=\floor{n/100}.
\]
Use the table directly for $n<1000$, $2p_{\rm l}\ge1$ or $w<1$. Otherwise
start a new minimum queue at the root. Keep the assignments, keys and
tour test of Section~\ref{sec:search}. After the tour test use the table
on the original input at depth $u$ in pins or on extraction $2^n$.

An \emph{epoch} lasts $w$ pins along a branch. At the start take the
minimizing assignment $P_0$ as the persistent guide $G$, with no marks.
Write $P=G$ for a guide update. After pinning $(i,j)$,
restrict $P$ if $P(i)=j$. Otherwise give $k=P^{-1}(j)$ the column $P(i)$
and mark this new entry. Keep old marks only on unchanged entries.
This operation uses no wiring. On $qP$ it exchanges two successors
and bypasses $i$, or just bypasses $i$ in the restriction case.

An ordinary split uses a shortest cycle of $qP$ of length $s<g$.
Choose the least priority in a tie. Index priorities by epoch number
along the branch, length and least original row of the cycle. Reuse
one priority table throughout the search. The split merges the chosen cycle
and another of length $t\ge s$ into one of length $s+t-1$. No other
cycle changes. An arbitrary pin can create at most two cycles, since
exchanging successors either joins two cycles or cuts one in two.

An exceptional split, called a \emph{peel}, specifies several rows or
several columns, possibly just one. In fixed order branch on all matches
for the next specified line, omitting pins that close proper cycles.
Use one pin per extraction, carrying the list of remaining lines.
Always finish a peel before any new test of the guide. Forget the guide
after $w$ pins even within a peel. Finish any such peel before starting
the next epoch.

\paragraph{Expansion.}
For a bijection $P$ draw an arrow $x\to y$ when $C_{x,P(y)}\le p_{\rm l}$.
Start with one reached vertex. From the current set $S$, add new
neighbors until the size reaches $\min(2|S|,z)$. Use only parents in
the old set. For backward expansion reverse the arrows. Keep one path
per vertex, extending the parent's path, and respect the exclusions
given below for each parent. Use fixed orders and only the arrow
indicators, not the prices. Repeat to size $z$. Paths have length at
most $L$.

On failure use $S$ from \emph{before} the failed step. Peel the rows
$S$ for forward expansion or the columns $P(S)$ for backward expansion.
Apart from exclusions, all cheap cells of these lines lie in fewer
than $2|S|$ opposite lines, including the neighbors just added.

\paragraph{Starting and continuing an epoch.}
Before starting, use $P=P_0$ to expand from every vertex in both directions without
exclusions. On failure peel outside the epoch and try a new start.
Otherwise require an arrow from each forward set to each backward set.
If any connection fails, use the table. Success gives directed paths
of length at most $2L+1$ between all ordered pairs.

Within an epoch split ordinarily whenever the girth is below $g$.
Otherwise try the following repair, even for a guide with only one
cycle. Work on a copy $B$ of $G$. On expansion failure freeze the
physical rows $S$ or physical columns $B(S)$ before discarding $B$.
Peel that list in fixed order. Update $G$ at each pin while the epoch
remains active. Carry the frozen list across an epoch boundary without
recomputing its columns. On connection failure use the
table. On success start permanent ranking from the true minimum.

\paragraph{Repair.}
Write $P=B$ during repair. The neighborhood of a vertex consists of
itself and the vertices fewer than $g$ steps away in either direction
on its cycle of $qP$. For a marked row $a$ expand forward from $a$.
Exclude the neighborhoods of all vertices on the path to the parent.
For every reached $x\ne a$, expand separately backward from $a$.
For new vertices exclude neighborhoods along both the forward path to
$x$ and the backward search path to the parent. Each parent excludes
at most $4g(L+1)$ vertices.

Require a connection $C_{x,P(y)}\le2p_{\rm l}$ for some such $x$ and some
$y\ne a$ in its backward set. This closes a simple directed cycle
through $a$ of length at most $2L+1$. Give each row on it the old
column of its successor on it. Erase the marks on these rows. Cuts
on the same old cycle are at least $g$ steps apart. A single cut
gives the whole old cycle as a segment. Thus the new cycles concatenate
segments of size at least $g$. Repeat in fixed order until no marks
remain. At most $w$ repairs suffice, since each pin introduces at most
one mark.

All these procedures use polynomial work per extraction. Integer powers
determine the cutoffs, and repeated addition implements comparisons to
$p_{\rm l},2p_{\rm l}$. Every extending tour exits the chosen proper cycle or specifies
a match for the next line of a peel. Lemma~\ref{lem:coverage} thus
applies unchanged, regardless of priorities and auxiliary diagonals.
In particular the search is exact, with worst case time $n^{O(1)}2^n$.

\subsection{Completing all inexpensive covers with few cycles}

For now use independent uniform costs in the full square and independent
continuous uniform priorities. We need a completion estimate both at the
root and after repair. The following construction only proves existence.
The algorithm never searches for these completions.

\begin{lemma}\label{lem:fewcycles}
Fix $B_0,D>0$, $n/2\le m\le n$ and any wiring of a fresh $m$-square.
Except with probability at most $e^{-Dn}$ for large $n$, the following
holds simultaneously for all covers of cost at most $B_0$ with
$b\le12n/\log n$ cycles. Put $h=\min(g,\text{girth})$. There is a tour
of cost at most the cover cost plus
\[
                 O_{B_0,D}\bigl(bL/n+1/h\bigr).
\]
\end{lemma}
\begin{proof}
Use city coordinates under the fixed wiring. We will sum errors over
possible covers and intermediate cycles. For a fixed partial matching
of size $j$, the probability of cost at most $B$ is at most $B^j/j!$
by simplex volume. Thus the total weight of all such choices is at most
\begin{equation}\label{eq:partialbudget}
 \sum_{j=0}^n\binom nj^2 j!\frac{B^j}{j!}\le (1+\sqrt B)^{2n},
\end{equation}
by squaring the binomial sum. This pays for a union bound whenever the
error estimate for a fixed choice conditions only on its own prices.
Put $\rho=d/n$ for a sufficiently large constant $d$. The positive
constants $c$ in the exponential bounds below are absolute and can
decrease from one use to the next.

\paragraph{One large cycle.}
Fix a cover $P$ and its prices. If a cycle has size at least $m/8$,
keep it. Otherwise reserve whole cycles until the reserved set $R$ has
size between $m/4$ and $3m/8$. In the complement $W$ color vertices by
their cycles, with color weight equal to cycle length. Use arrows
$i\to j$ between distinct colors when $C_{i,P(j)}\le\rho$.

Put $a=\ceil{g^2 L}=o(n)$. Even after excluding any $2a$ or fewer
vertices of $W$, we seek a directed path of distinct colors with total
weight at least $m/8$, using the full weights. Start a stack at an unseen
vertex whenever empty. Mark each vertex seen on pushing it. From the top
push an unseen neighbor of a color absent from the stack if possible.
Otherwise pop the top permanently. Stop on reaching the target weight.

On failure consider the forest of discoveries at the first
$k=\floor{m/8}$ pops. It has at most $k+m/8$ vertices since the stack
has weight below $m/8$. At each pop the stack was the path from the
root to that vertex. Every eligible arrow from it to a vertex outside
the forest and exclusions, of a color off that path, was absent.
There are at least $m/5$ such positions per pop for large $n$, since
$|W|\ge5m/8$ and the path colors weigh less than $m/8$.

Choose the exclusion, forest and popped sets in at most $8^m$ ways.
Each forest vertex has either no parent or at most $m$ possible parents,
each requiring one arrow. Sum only over valid forests. The absent cells
are distinct by tail and target, and disjoint from the forest arrows.
Thus the failure probability is at most
\[
              8^m(1+m\rho)^m e^{-\rho km/5}\le e^{-cdn},
\]
since $m\ge n/2$ and $\log(1+d)=o(d)$ as $d\to\infty$.

Find $a$ such paths using only cells internal to $W$, excluding all
previous endpoints each time. Each path uses at least two vertices.
For endpoints $i,j$ in order, try closing through each $v\in R$ with
both $C_{j,P(v)}$ and $C_{v,P(i)}$ at most $1/g$. These pairs use
disjoint cells by the distinct endpoints and opposite directions.
Conditional on the paths the miss probability is at most
$\exp(-a|R|/g^2)=e^{-\omega(n)}$. On success give each selected vertex
the successor of the next one in the closed path. There is one cut per
represented cycle, so following the links joins them all. The cost
increase is at most $b\rho+2/g=o(1)$. Call the resulting cover $P_0$,
also using this notation if we kept a large cycle initially.

\paragraph{Many ways to open the large cycle.}
Fix any cycle $H$ on $M\ge m/8$ vertices and condition just on its
prices. Use links $v\to H(z)$ of price at most $\rho$ outside $H$,
excluding loops. Open $H$ at $y$ into a path from $H(y)$ to $y$.
We claim that at least $M/2$ cuts each permit $M/1000$ or more distinct
endpoints with the same start, using at most $4L$ new links per path.
The probability of failure is at most $e^{-cdn}$.

For a path ending at $v$, choose $z$ in its first $\floor{M/3}$ positions
and $w'\ne v$ in its last $\floor{M/3}$ positions. Both must still use
their successors in $H$. With links $v\to H(z)$ and $z\to H(w')$,
traverse the path up to $z$, then from $H(w')$ to $v$, then from
$H(z)$ to $w'$. This changes the endpoint to $w'$.

Suppose more than half the cuts fail. Grow trees from failing cuts,
never using a vertex twice in the forest. A root is the initial endpoint
$y$. From a layer of size $k$ seek $2k$ new vertices in total. Even
layers consist of endpoints $v$ and seek children $z$ by the first
link. Odd layers consist of these $z$ and seek children $w'$ by the
second link on the corresponding path. Add children until the target
is met or no choice remains. Every unused vertex still has its original
successor on the path, since only ancestors and the endpoint can lack it.
Ancestry alone determines each path.

An even layer of size at least $M/1000$ proves success within
$\ceil{\log_2 M}+2\le4L$ layers, one link per layer. Each tree must
therefore stall. If its last complete layer has size $k$, then
$k<2M/1000$ and the whole tree has fewer than $4k$ vertices, including
the partial layer. Start at unused failing cuts until the forest first
has at least $M/20$ vertices. It has fewer than $M/10$, and at least
$M/80$ vertices are parents in stalled layers. Each lacks links to at
least $M/5$ target positions: take the appropriate third, excluding the
forest and at most two disallowed positions. These cells are distinct
and disjoint from tree links. Counting the forest set, stalled parents
and parent choices as before gives
\[
             4^M(1+M\rho)^M e^{-\rho M^2/400}\le e^{-cdn}.
\]

\paragraph{Adding the other cycles.}
Fix $P_0$, its prices and a designated large cycle, without conditioning
on how we found them. Process the remaining cycles in order of least
vertex. They have length at least $h$ since they are unchanged.
For the current large cycle $H$ use only internal costs to find the
cuts and paths above, one path for each possible pair of start and end.
Stop if the counts fail. We will bound all such failures together.

For the next cycle $S$ of size $s$, cut it at $x$. The links
$x\to H(y)$ and $v\to P_0(x)$ join it to a path from $H(y)$ to $v$.
This works also for $s=1$. Minimize the sum $X$ of the two prices
over $x$ and the available pairs. These cross cells are fresh even
given the past in this fixed-$P_0$ procedure. All earlier tests used
only vertices now in $H$, and $P_0$ uses no such cross cell.

For fixed $x$ choose the cheapest first link among at least $M/2$
choices, then the cheapest second among at least $M/1000$ choices.
The two directions use disjoint cells. Testing against $t/2$ in each
direction gives probability at most $2e^{-c_0nt}$ of exceeding $t$,
for an absolute $c_0>0$, since $M\ge n/16$. For $t>2$ the probability
is zero. Distinct $x$ use disjoint cells by their distinct tails and
distinct heads $P_0(x)$. With $a_0=(\log 2)/c_0$ this gives
\[
       \PP(X>a_0/n+t\mid\text{past})\le e^{-c_0nst}\qquad(t\ge0).
\]
Use zero for unreached steps. At $\theta=c_0nh/2$ the conditional
moment of $\exp(\theta(X-a_0/n)_+)$ is at most two, by integrating
the tail against $\theta e^{\theta t}$ and adding one. Iterate over
at most $b$ steps. The probability that the sum of cross prices exceeds
$a_0 b/n+d/h$ is at most $2^b e^{-c_0nd/2}$. Here one can use the
cycle count and truncated girth of $P_0$ in place of $b,h$. Joining
cannot increase the count or lower the minimum length.

\paragraph{The cost cutoff.}
Outside this cross-price error, every intermediate cycle costs at most
\[
      B_0+b\rho+2/g+4Lb\rho+a_0 b/n+d/h.
\]
Indeed this counts even the links later removed. Fix
$B=B_0+100(1+a_0+d)$, larger than this bound for large $n$.
Use~\eqref{eq:partialbudget} separately for the initial covers at
$B_0$, the possible $P_0$ at $B_0+1$ with at most $n$ designations,
and all large cycles at $B$. The combined error is at most
$\exp\{[O_{B_0}(1+\log(1+d))-c d]n\}$ for sufficiently large $n$.
Choose $d$ to make this at most $e^{-Dn}$. On the complement no first
stop can occur, since the cycle at such a stop still costs at most $B$.
The increase over the original cost is bounded by the terms after $B_0$
in the display. Since $h\le g$, this proves the bound.
\end{proof}

\subsection{When does ranking start close to a tour?}

\paragraph{A constant bound at the root.}
We first show that for a constant $C$,
\begin{equation}\label{eq:rootconstant}
                         \PP(Z>C)\le e^{-3n}.
\end{equation}
Round the optimal assignment potentials multiplied by $n$ down to
integers $a_i,b_j$. Translate the two vectors by opposite integers so
that $0\le\sum b_j<n$. If the minimum exceeds $B_0>2$, then
$H=\sum_{i,j}(a_i+b_j)_+>n^2(B_0-2)$. The sum of the absolute pair
sums is at most $2H$, since the signed total is positive. Averaging
first over $j$ gives $\sum|a_i|\le2H/n+n$. The triangle inequality
then gives $\sum|b_j|\le4H/n+n$.

For $k=\floor{H/n^2}$, distributing the absolute values with one slack
variable and choosing signs gives at most
\[
          2^{2n}\binom{(6k+10)n}{2n}\le[e(6k+10)]^{2n}
\]
candidates. Feasibility requires $n C_{ij}\ge a_i+b_j$ for all cells,
with probability at most $e^{-H/n}\le e^{-kn}$ for each candidate.
For large $k$ the count is at most $e^{kn/2}$. Choose $B_0$ so large
that summing from $\floor{B_0-2}$ gives at most $e^{-5n}$.

By column symmetry and uniqueness the root optimum is uniform. Its
cycle count $b$ satisfies $\E t^b=\prod_{j=1}^n(1+(t-1)/j)$: insert
$j$ as a singleton or after an earlier vertex, with equal probabilities.
Deleting $j$ recovers the previous permutation. At $t=\sqrt n$ the log
moment is at most $\sqrt n(1+\log n)$, so
$\PP(b>12n/\log n)\le e^{-5n}$ eventually. Apply
Lemma~\ref{lem:fewcycles} with $D=5$ to get~\eqref{eq:rootconstant}.
Its simultaneous conclusion avoids conditioning on optimality.

\paragraph{Connections and peels.}
The chance of any failed connection at an epoch start is at most
$4^n e^{-p_{\rm l} z^2}$, by considering all rectangles of $z$ rows and $z$
columns. For repair fix the residual row and column sets, $q$, the
copy $P$ and the row $a$. Expose the indicators of prices at most $p_{\rm l}$.
These determine both expansions for this specification. If they succeed,
the $(z-1)^2$ connection cells are distinct. If none is already cheap,
each has independent conditional probability $p_{\rm l}/(1-p_{\rm l})\ge p_{\rm l}$ of costing
at most $2p_{\rm l}$. Thus a miss costs at most $e^{-p_{\rm l}(z-1)^2}$. There are
$\exp(O(n\log n))$ specifications, since the other marks do not affect
the test. As $p_{\rm l}z^2\gg n\log n$ with diverging ratio, the total error
is $e^{-\omega(n)}$.

The same error bound excludes any path of at most $u$ pins with $\kappa_{\rm l}$
peel pins. Stop at the $\kappa_{\rm l}$th such pin. At least $\ceil{\kappa_{\rm l}/2}$ distinct
designated lines lie on one side. For a peel of $s$ lines their cheap
cells at designation lie in at most $2s$ opposite lines, apart from
at most $4g(L+1)$ exceptions per line. This uses the tested copy, even
when the algorithm discards it. For a backward test the physical columns
are $B(S)$ at failure, not $G(S)$. A failed start uses $P_0(S)$.
Later guide updates cannot change this witness. Only the last peel can be incomplete,
so the union of those opposite sets has size at most $2\kappa_{\rm l}+2z$.
At least $n-u$ opposite lines survive throughout. Thus we can choose
$\floor{n/2}$ survivors outside the union for large $n$.

In this rectangle the number of cheap cells is $O(\kappa_{\rm l}gL)=O(nL)$.
For fixed sides the count $Y$ is binomial of mean
$\mu=\Omega(\kappa_{\rm l}n p_{\rm l})=\Omega(nL^3)$. Since
$\E e^{-Y}\le e^{-(1-1/e)\mu}$, the probability of $Y\le\mu/2$ is
$e^{-\Omega(\mu)}$. Sum over at most $2\cdot4^n$ rectangles.

\paragraph{The price of a repaired guide.}
At an epoch start write $A_0$ for the minimum and $y_i,v_j$ for
optimal feasible potentials. Tightness gives
$v_{P(j)}-v_{P(i)}\le p_{\rm l}$ along each cheap arrow $i\to j$, by
nonnegativity. The paths of length at most $2L+1$ bound the range of
the column potentials by $(2L+1)p_{\rm l}$. Each row has a cheap cell, hence
$y_i+v_j\le(2L+2)p_{\rm l}$ for every pair. After at most $w$ pins the remaining
potentials are feasible. Their sum gives the first inequality below,
where $A'$ is the current minimum and $P'$ is any successful repair:
\[
             A_0\le A'+(2L+2)wp_{\rm l},\qquad
             C(P')\le A'+(6L+4)wp_{\rm l}.
\]
Indeed unchanged unmarked cells come from the initial minimum.
All other final cells come from at most $w$ repairs costing at most
$(2L+1)2p_{\rm l}$ each. No price bound on a marked cell is necessary.

On $Z\le C$ the pins and $A'$ each cost at most $C$ at extraction,
so $C(P')\le C+1$ eventually. For each fixed path forest of at most
$u$ pins its residual square is independent of its pin costs, with
fixed wiring. Apply Lemma~\ref{lem:fewcycles} there with $B_0=C+1$.
Take $D>3+2\log(1+\sqrt C)$. By~\eqref{eq:partialbudget}, the chance
of any failure for a forest of cost at most $C$ is at most $e^{-3n}$.
A repaired cover has at most $n/g$ cycles and girth at least $g$.
Thus at each ranking start a tour extends the pins at residual cost
at most $A'+t$, where, for a fixed $C_1$,
\begin{equation}\label{eq:lastgap}
              t=C_1(wp_{\rm l}L+L/g)=O(n^{-3/11}L^2).
\end{equation}
Since all extracted keys are at most $Z$, the same residual bound
holds for every extraction in that ranking.

\subsection{Counting pin sequences}

Let $G$ exclude the errors above, including $Z>C$. Then
$\PP(G^c)\le e^{-2n}$ for large $n$. At depth $d\le u$ count extracted
nodes before permanent ranking, including the extraction that starts
each ranking. Weight each by any nonnegative function $J$ of its
residual matrix in unlabelled coordinates. Let $W_d(J)$ be this sum
and $B_m$ a fresh full uniform square. We show that for a constant $C_2$,
\begin{equation}\label{eq:lastcount}
 \E[\ind_G W_d(J)]\le
 e^{O((\kappa_{\rm l}+w)\log n)}\frac{(C_2 n g/w)^d}{d!}\,\E J(B_{n-d}).
\end{equation}

Give the columns a uniform independent wiring before starting. By
symmetry this gives the same law in city coordinates. In each epoch
distinguish the initial string of ordinary pins before the guide first
has girth at least $g$. From that instant the number of short cycles
starts at zero. Each arbitrary pin adds at most two, and each ordinary
pin removes at least one, by the merger formula. Thus after the initial
strings there are at most two ordinary pins per peel pin in total.
Between epochs all pins are peel pins. On $G$ at most $3\kappa_{\rm l}$ positions
lie outside the strings.

Record the pin types, epoch membership, boundaries and string positions
in a bounded number of bits per pin. There are at most $C_3^d$ records.
Fix also the ordered rows and columns of the pins, in at most $n^{2d}$
ways, with no repetition on either side. A given pin sequence yields
at most one such extraction for a fixed input and priorities. At each
parent only one child can have a given next pin.

Fix all prices. Almost surely all submatrix minima are unique. The
record and pins determine the unlabelled guides by the epoch minima
and splices, without knowing the wiring. A repair either leaves the
guide unchanged or ends the pin sequence. Ignore all tests except the
following necessary ones.

Specify the selected lengths in the strings. For a string pin $(i,j)$
of length $s$, write $P^*$ for the splice, $q'$ for the child wiring,
$k=P^{-1}(j)$ and $\sigma=q'P^*$. Necessarily $P(i)\ne j$ and
\[
                           q(j)=\sigma^s(k).
\]
Indeed after $k$ the merged cycle visits the other $s-1$ vertices of
the cycle of $i$, then $q(j)$. This includes $s=1$. The value determines
the parent by undoing the contraction. Outside the strings allow all
at most $n$ inverse choices per pin. Counting from the $(n-d)!$ final
wirings and dividing by $n!$ gives a factor at most
$n^{3\kappa_{\rm l}}(2/n)^d$.

Lengths within a string are nondecreasing. While selecting length $s$,
a merge creates no new cycle of length $s$ except when $s=t'=1$,
where $t'$ is the other length. Then the other singleton survives on
the same row with the same priority. Thus all selected cycles of a
given length were present at its first selection and have distinct
indices. They must appear in increasing priority order. For each fixed
reconstruction the pin rows already specify these cycles. Use separate
indices for distinct lengths and epochs. Without conditioning on any
previous comparison, the summed probability bound at string size $b$ is
\[
         \sum_{j_1+\cdots+j_{g-1}=b}\prod_{s=1}^{g-1}\frac1{j_s!}
                        =\frac{(g-1)^b}{b!}.
\]
For a full epoch $0\le b\le w$. Since $w!/b!\le w^{w-b}$ and
$w!\ge(w/e)^w$, we have
\[
 \frac{(g-1)^b}{b!}\le\frac{g^w}{w!}\frac{w!}{b!}g^{b-w}
        \le (eg/w)^w(w/g)^{w-b}.
\]
Use $g^w$ for the only possible partial epoch.
Missing string positions in full epochs and pins between epochs total
at most $3\kappa_{\rm l}$. Each factor $w/g$ costs at most a polynomial.
Inserting or deleting a factor $eg/w$ costs at most
a polynomial per position. The resulting product is at most
$(eg/w)^d e^{O((\kappa_{\rm l}+w)\log n)}$.

All bounds so far hold pointwise in the prices. Now retain just $J$
and the necessary condition that the pins cost at most $C$.
For fixed names these use disjoint entries, and the latter condition
costs at most $C^d/d!$. Multiplication proves~\eqref{eq:lastcount},
including $d=0$. We never treat selected pins as independent given the
choice of the guide.

\subsection{The fractional moment}\label{sec:lastmoment}
\begin{proof}[Proof of Proposition~\ref{prop:last}]
At depth $u$ use $J=1$ in~\eqref{eq:lastcount}. Since
$ng/w=O(n^{9/11}L^2)$ and $u!\ge(u/e)^u$, the probability of reaching
this depth on $G$ is $e^{-\Omega(n\log n)}$ or less. Discard this event
and $G^c$. Their combined contribution to the moment is negligible by
the worst case time bound and $(1+\gamma)\log 2<2$.

For each pin sequence at depth $d$ let $X=1+N_{\varnothing}(t)$ on
its residual square if counted on the retained events, and zero otherwise.
Here $t$ is from~\eqref{eq:lastgap}. By disjointness within each ranking,
$\sum X$ covers all extractions on those events. If the extraction cap
triggers the table, these extractions already pay for it up to a
polynomial factor. Convexity first over depths and then over at most
$n^{2d}$ sequences at depth $d$ gives
\[
 \left(\sum X\right)^{1+\gamma}
    \le (u+1)^\gamma\sum_{d\le u} n^{2d\gamma}
                        \sum_{\text{sequences at }d}X^2,
\]
since $X=0$ or $X\ge1$. Apply~\eqref{eq:lastcount} to
$J=(1+N_{\varnothing}(t))^2$. Proposition~\ref{prop:list} at order two
and the exponential series bound the log moment, including polynomial
overheads, by
\[
 O\bigl((\kappa_{\rm l}+w)\log n+n^{2\gamma}ng/w+nt^{2/3}\bigr)
             =O\bigl(n^{9/11+2\gamma}L^2\bigr).
\]

For the deterministic implementation generate auxiliary data anew from
the original input by the rule in Section~\ref{sec:mean}. Use the single
priority table of at most $n^3$ indices specified here instead of the stage tables.
There are at most $n$ epochs along a branch, since each completed one
uses at least one pin. Prefix ties now cost at most $n^6 2^{-n^3}$.
The two additional thresholds $p_{\rm l},2p_{\rm l}$ cost at most $4n^2 2^{-n^3}$ by
the uniform density. All remaining cost comparisons are covered by the
same linear forms. Off the coupling error the extraction counts agree.
On the error of probability $\exp(O(n^2))2^{-n^3}$ the worst case time
still gives a negligible moment contribution. This proves the proposition
without conditioning on any previous failure. This is a marginal
coupling for the last search. The ordinary stages use the same input
bits. The final charge does not assume independence of the two couplings.
\end{proof}

\section{Why the earlier search has exponential mean}\label{sec:old}

Four cities can cost more to leave than it costs to change a positive
fraction of the assignment elsewhere. The earlier search can rule out
at most two of the six ways to cycle through these four cities.

\begin{proposition}\label{prop:old}
For independent uniform nonloop costs the search of~\cite[Section~2]{prior}
has expected number of ranked extractions at least $\exp(\Omega(n))$.
\end{proposition}

This compares the mean with a $1-o(1)$ guarantee, not with the full
tail family in Corollary~2. Indeed, for a count $X\le B_n$ with
$B_n\ge n^C$, that family at every $n$ gives
$\PP(X>t)\le n^C/t$ for every $t>n^C$, by choosing $a=\log_n t-C$.
Integration gives $\E X\le n^C(1+\log(B_n/n^C))$.
Here each batch has at most $n$ clauses. Ordinary branches permanently
satisfy a new clause and have at most $n$ children. Each ranked subtree
extracts at most $n!$ assignments. Thus $\log B_n=O(n\log n)$ suffices
for the extraction count. If the threshold in $n$ depends on $a$, this
choice of $a$ is not justified. The earlier bound supplies only $1-o(1)$.

Here is the rule in question. In each row take the first nonloop cost
$x>1/2$ in column order and give the loop cost $2x-1$, or 1 if none
exists. A clause for a cycle requires omitting at least one of its arcs.
Put
\[
        s_0=\max(2,\floor{\sqrt n/L^{12}}),\qquad
        s_1=\max(2,\floor{\sqrt n/L^{1.23}}).
\]
Take clauses for the cycles shorter than $s_0$ in the unrestricted
minimum. Find a cheapest assignment satisfying them. Append clauses
for its cycles of lengths in $[s_0,s_1)$ disjoint from the first batch
of cycles. Restart from the unrestricted root.

Both searches extract by least assignment cost. At the first violated
clause branch by forbidding each of its arcs separately. Order cycles
within each batch by length and then least vertex. The first search
returns on satisfying the list. The second enters permanent ranking at
such an extraction, using the partition of Section~\ref{sec:search}.
It returns a tour on extraction. Count the first ranked split as well
as those in its descendants, which stay ranked regardless of clauses.

\begin{proof}
We first find exponentially many assignments in a small fixed price
window $t$. The exponential rate must exceed the cost in probability
of isolating four cities. For this reason we keep the constants in
the next two scales independent of the path length $H$.

\paragraph{A visible list.}
Use a fresh full uniform $m$-square. Fix an integer $H\ge2000$ and put
\[
        R=\floor{10^{-6}m/H^2},\qquad a=D/(mH),\qquad
        t=10^{-6}D/H^3.
\]
We choose $D$ large and then $H$ large, both fixed as $m\to\infty$.
Call a cell visible if its cost is at most $t$. We claim that with
probability $1-o(1)$ there is a visible assignment of cost $A$ with
tight feasible potentials $u_i,-d_j$ on the visible cells, where
$0\le u_i,d_j\le t$. Moreover at least $Q=\ceil{\exp(\kappa R)}$
visible assignments cost at most $A+t$, for an absolute $\kappa>0$.
Here tightness means equality on the assignment. These conditions
depend only on the visible cells and their costs. Indeed for each
assignment feasibility uses closed inequalities on a compact box of
witnesses, so projection to visible costs is closed for fixed visibility.
The hidden costs exceed $t$, so the inequalities extend to them and $A$
is the full minimum.

Apply Lemma~\ref{lem:reservoirs} with dimension $m$, $R_*=R$, $h_*=H$
and no exclusions. The scale product tends to $10^{-6}$. In the
exponential law the potential conditions, including $d_m\le t/4$ for
$t<1/5$, fail with probability $e^{-\Omega(m)}$ by
Section~\ref{sec:exponential}. The failure probability for the reservoirs
after imposing the tree is at most $5m e^{-\Omega(R)}$ on these
potentials, by~\eqref{eq:treecost} and the bound following it.
Existence depends only on the tree and ranks. Thus in the uniform law
the reservoirs exist and $d_m\le t/4$ with probability $1-o(1)$ by
Lemma~\ref{lem:tilt} with $f=k=0$ and Cauchy--Schwarz. Also every row
minimum is at most $t/4$ except with probability at most $me^{-mt/4}$.
Hence $u_i=\min_j(C_{ij}+d_j)\le t/2$ for all rows with high probability.

Condition on the structure $\mathcal D$ with these reservoirs and
potential bounds, not on the row minima. Choose $M=\floor{cR}$
reservoirs by a fixed rule. For each ordered pair of distinct reservoirs
there are at least $\eta Hm/R$ nontight cells from exits of the first
to entries of the second, for absolute $c,\eta>0$. Their shifts vanish.
Their slacks are conditionally independent uniforms on intervals starting
at zero of length at most one. Draw an arrow for a pair if some such
slack is at most $a$, retaining one cell. The arrows are independent
and each has probability at least
\[
          1-\exp(-\eta D/R)\ge\eta D/(2R)\ge10^6/M
\]
for large $m$, taking $D\ge4\cdot10^6/(c\eta)$.

For $b=\floor{M/100}$, the chance of disjoint $b$-sets with no arrow
from the first to the second is at most $4^M e^{-10^6 b^2/M}=o(1)$.
Otherwise every subset of at least $M/2$ vertices contains a directed
cycle of length at least $M/4$. Within the subset push an unseen
out-neighbor onto a path stack whenever possible. Otherwise pop the
top permanently. Restart at an unseen vertex when empty. After $b$
pops fewer than $b$ vertices remain unseen, since no popped vertex
has an arrow to any of them. The stack has at least $M/2-2b$ vertices.
An arrow from its last $b$ to its first $b$ closes a cycle on at least
$M/2-4b$ vertices.

At least $2^{M-1}$ subsets qualify by complementation, and one such
cycle belongs to at most $2^{3M/4}$ subsets. Thus there are at least
$2^{M/4-1}\ge Q$ different cycles for $\kappa=c(\log 2)/8$ and large
$m$. For each, follow tight paths from incoming entries to outgoing
exits and use the retained cells between reservoirs. Disjointness gives
one simple switch. Its inter-reservoir cells recover the directed
cycle, so the assignments differ. Their excess is at most $Ma\le Ra\le t$
(take $c\le1$), and every used cost is at most $t/2+a\le t$ eventually.
This proves the claim.

\paragraph{Many cycles on the complement.}
On the visible event select $Q$ qualifying assignments in fixed order.
Relabel the columns by a uniform permutation independently. Each selected
assignment becomes a single cycle with probability $1/m$. Given the
original matrix the number $Y$ that do so satisfies
\[
            Q/m=\E Y\le Q/(2m)+Q\PP(Y\ge Q/(2m)).
\]
The matrix law and the visible event are invariant under relabelling.
Thus with probability at least $(1-o(1))/(2m)$ the visible event holds
and the whole visible list contains at least $Q/(2m)$ single cycles.
We did not assume independence among these cycles.

Fix four cities $S$ and put $m=n-4$. Require this last event on the
complement, all 16 costs inside $S$ below $n^{-2}$ and all $8m$ crossing
costs above $2t$. In the full uniform square the probability is at least
\[
      \frac{1-o(1)}{2m}\,n^{-32}(1-2t)^{8m}
               \ge \frac{n^{-32}}{4m}\,e^{-32tm},
\]
by independence and $\log(1-x)\ge-2x$ for $0\le x\le1/2$.

All requirements depend only on cells censored above $1/2$. Condition
on the nonloop locations above $1/2$ and all other nonloop values.
If each row has a high location, the first high values are independent
uniforms on $(1/2,1]$. The earlier rule therefore gives the required
independent uniform loop law under this conditioning. A missing high
location in some row costs at most $n2^{-(n-1)}$. Choose $H$ large
enough that
\[
          32t<\min\{(\log 2)/2,\;\kappa 10^{-6}/(4H^2)\},
\]
which is possible since $t$ decays as $H^{-3}$. The probability for
the actual input is then at least $n^{-32}e^{-32tm}/(8m)$ eventually.

\paragraph{What the queue must extract.}
Every tour crosses the cut $j\ge1$ times each way. In the complement
it misses $j$ rows and $j$ columns. Summing the dual inequalities there
gives at least $A-jt$, since omitted column potentials are nonpositive.
Thus the tour costs more than $A+3jt$. In contrast, pairing any cycle
through $S$ with any qualifying single cycle on the complement costs at
most $A+t+4/n^2<A+3t$ eventually.

Such an assignment contains no directed cycles except its two whole
cycles. Each batch comes from one permutation, so it excludes at most
one choice on each side. Of the six cycles through $S$ at least four
survive both batches. Fix one. At least $Q/(2m)-2\ge Q/(4m)$ choices
on the complement survive as well.

Each surviving assignment remains covered until extracted. At an
ordinary split it omits some arc of the violated clause. At a ranked
split the partition keeps it unless the search extracts it. Its covering
key is strictly below every tour cost, so it must undergo a ranked split
before return. The expected count is therefore at least
\[
             \frac{\exp(\kappa R-32tm)}{32m^2 n^{32}}
                       =\exp(\Omega(n))
\]
by the choice of $H$.
\end{proof}

\paragraph{Research-system disclosure.}
Ian D'Ambrosio is the sole author and accepts full responsibility for this work. The research system \textbf{Beyond}, operated by Nth Research Collective, assisted with proof exploration, manuscript drafting and construction of the finite checks. This manuscript has not undergone peer review.

\end{document}